\documentclass[a4paper, amsfonts, amssymb, amsmath, reprint, nofootinbib, twoside]{revtex4-1}
\usepackage[english]{babel}
\usepackage[utf8]{inputenc}
\usepackage{amsthm}
\usepackage{mathtools}
\usepackage{physics}
\usepackage{xcolor}
\usepackage{graphicx}
\usepackage[left=23mm,right=13mm,top=35mm,columnsep=15pt]{geometry} 
\usepackage{adjustbox}
\usepackage{placeins}
\usepackage[T1]{fontenc}
\usepackage{lipsum}
\usepackage{csquotes}

\usepackage{algorithm}
\usepackage{algorithmic}

\usepackage{xcolor}
\usepackage{amsmath}
\usepackage[normalem]{ulem}

\newcommand{\stkout}[1]{\ifmmode\text{\sout{\ensuremath{#1}}}\else\sout{#1}\fi}

\usepackage{booktabs}

\usepackage[pdftex,
            pdftitle={Decoding of visual image categories with time-domain fNIRS},
            pdfauthor={BW-fNIRS group}]{hyperref}
\begin{document}
\renewcommand{\thetable}{\arabic{table}}%
\newwrite\geomout\immediate\openout\geomout=geometry.txt
\immediate\write\geomout{textwidth_pt=\the\textwidth}
\immediate\write\geomout{columnwidth_pt=\the\columnwidth}
\immediate\closeout\geomout

\title{Decoding of visual image categories with time-domain fNIRS}

\author{Gao Wang$^{1}$, Yingying Huang$^{1,2}$, Oliver D. Neill$^{1}$, Kristoffer Scott$^{1}$, Musa Talati$^{1}$,
    Lucy S. Petro$^{2}$, Lars F. Muckli$^{2}$, Daniele Faccio$^{1}$}
    \email[Correspondence: ]{daniele.faccio@glasgow.ac.uk}
    \affiliation{$^{1}$School of Physics \& Astronomy, University of Glasgow,
    Glasgow, G12 8QQ, UK.\\
    $^{2}$School of Psychology and Neuroscience, University of Glasgow,
    Glasgow, G12 8QQ, UK.}

\date{\today}

\begin{abstract}

Decoding what a person sees from their brain activity is well established with functional magnetic resonance imaging, but is confined to dedicated imaging facilities. Practical brain–computer interfaces need the same brain-reading capability from sensors that can be worn in everyday settings, where decoding visual content remains largely unexplored. Here we show that a wearable, high-density time-domain functional near-infrared spectroscopy headset records brain responses that distinguish which category of image a person is viewing. In sixteen participants viewing photographs from five categories, category-specific response patterns recurred across repeated measurements. A simple linear decoder identified the viewed category above chance both in individuals it had been calibrated on (up to 34\%, against 20\% chance) and, more weakly, in people it had never seen (up to 30\%) and with some specific classes achieving accuracies of $\sim 42$\%. Overall, accuracy also rose log-linearly with the amount of calibration data and with the number of people used for training. These results establish wearable optical neuroimaging as a route to decoding visual content outside fMRI, paving the way towards the reliability required for practical interfaces. They also indicate that progress will come from more calibration data, alignment between individuals and richer depth-resolved optical measurements.

\end{abstract}


\maketitle

\section{Introduction}

Reading the content of visual experience from brain activity is relatively well established
with e.g. functional magnetic resonance imaging (fMRI). Haxby and colleagues showed
that responses to faces and objects in the ventral temporal cortex are distributed
and overlapping, and that the viewed category can be recovered from the
haemodynamic response pattern across voxels~\cite{haxbyDistributedOverlapping2001}.
Decoding has since extended to subjective
percepts~\cite{kamitaniDecodingVisualSubjective2005}, natural
images~\cite{kayIdentifyingNaturalImages2008}, categories the decoder has never
seen~\cite{horikawaGenericDecoding2017} and, with densely sampled
data~\cite{allenMassive7TFMRI2022}, reconstruction of the viewed
image~\cite{shenDeepImageReconstruction2019,takagiHighResolutionImage2023}.
Current fMRI technology, however, confines this work to dedicated imaging facilities.

Magnetoencephalography has also been applied to similar tasks~\cite{cichyResolvingObjectRecognition2014,vandenieuwenhuijzenMEGVisualCategory2013};
with thousands of images per participant~\cite{hebartTHINGSdata2023}, decoders
retrieve and partly reconstruct viewed images~\cite{benchetritBrainDecoding2024}. The method still requires a magnetically shielded
room and, in wearable form, active cancellation of the remaining
field~\cite{botoMovingMagnetoencephalography2018}. Some success has been achieved with electroencephalography (EEG) that is
wearable, classifies single trials~\cite{lawhernEEGNetCompact2018}, decodes
viewed
images~\cite{guentherImageClassificationReconstruction2024,ferranteDecodingVisualRepresentations2024,songDecodingNaturalImages2024} and, with diffusion models, reconstructs them~\cite{liVisualDecodingReconstruction2024,baiDreamDiffusion2024,qianNeuroDM2024}; models of its
responses improve with more data and generalise to new
participants~\cite{giffordLargeRichEEG2022}. It is, however, sensitive to muscle and movement artefacts.

Practical brain--computer interfaces need the same brain-reading capability from sensors that can be worn in everyday settings, and a wearable measurement of the haemodynamic response on which fMRI decoding relies would complement EEG.
Functional near-infrared spectroscopy (fNIRS) measures haemoglobin
concentration changes in superficial cortex through the scalp. Recorded
together with fMRI in visual cortex, its oxygenated and deoxygenated
haemoglobin signals follow the time course of the fMRI responses, including
blood flow~\cite{roccoComparisonContinuousWave2026}. It is portable,
silent and relatively tolerant of movement, and is therefore a promising candidate for practical brain--computer
interfaces~\cite{naseerFNIRSbasedBraincomputerInterfaces2015,uchitelWearableIntegrated2021}.
High-density diffuse optical tomography maps task responses and
resting-state networks that agree with fMRI acquired in the same
participants~\cite{eggebrechtMappingDistributedBrain2014} 
and recovers
retinotopic maps consistent with fMRI~\cite{zeffRetinotopicMapping2007}.
It also decodes visual field
position~\cite{tripathyDecodingVisualInformation2021} and identifies
naturalistic movies~\cite{markowIdentifyingNaturalistic2023} and multisensory
stimuli~\cite{tripathyMultisensoryNaturalisticDecoding2025}. Narrative content
also produces consistent optical correlates~\cite{kolisnykAssessingConsistency2024}.
Object and semantic decoding with fNIRS is, however, less well
established~\cite{hosseiniDecodingWhatOne2011,rybarDecodingSemanticCategories2021,caoBrainDecodingUsing2021,chaiFeasibilityStudyFunctional2024}.
Moreover, superficial and systemic physiology can produce task-correlated signals from outside the
targeted cortex~\cite{tachtsidisFalsePositives2016}.
\begin{figure*}[!t]
\centering
\includegraphics[width=\linewidth]{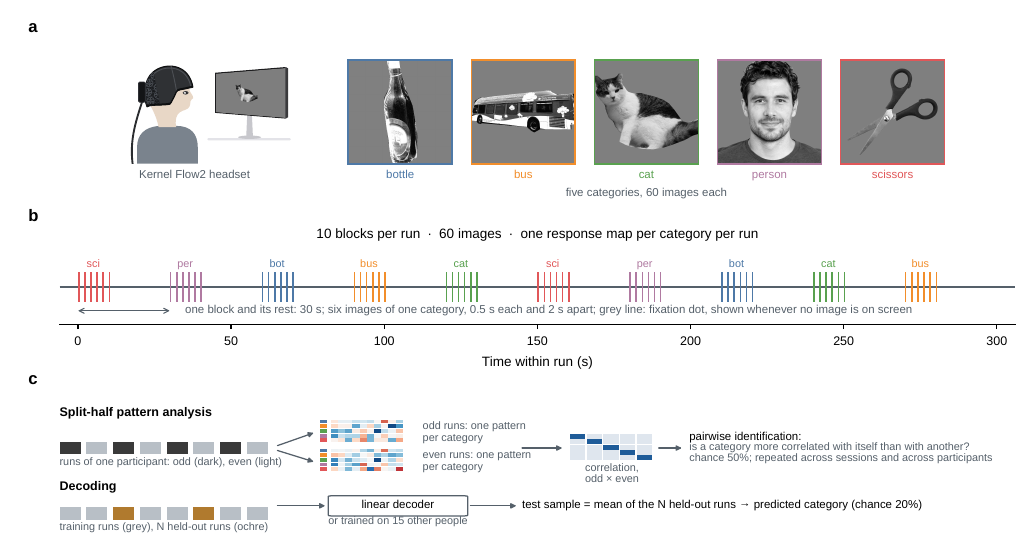}
\caption{\label{fig:design}\textbf{Measurement protocol and outline of data analysis.}
\textbf{a}, The Kernel Flow2 system was used to collect data from participants placed about 57\,cm away from a screen that shows each square image occupying about $17^\circ$ of visual angle. Images are taken from public collections, including the COCO
dataset~\cite{linMicrosoftCOCO2014} (Methods), segmented, placed on a uniform background and converted to greyscale. The example images are shown for illustrative purposes (see SM). The person image is a fictional portrait generated with an AI image generator (Codex, OpenAI).
\textbf{b}, Data profile for one run: each image category is displayed across two blocks, i.e. each run consists of 10 randomised blocks total. Each block shows 6 images of one category (5 unique images, one of which is repeated). Each image is shown for
0.5 s, one every 2 s (12 s total). Each block is separated from the next block by an 18-s rest period (30 s total images+rest time; 20 s and 32 s in six runs). Each run gives one
coefficient map per category.
\textbf{c}, Split-half: patterns of the odd and the even runs are
correlated, and pairwise identification counts how often a pattern correlates
more with its own category than with another (chance $50\%$). Decoding: a
linear decoder is trained on the participant's other runs or on other
participants and then classifies each test sample that is obtained as the mean
brain activation pattern of $N$ held-out runs.}
\end{figure*}
It therefore remains to be established whether a wearable haemodynamic sensor
accurately and reliably records category-specific response patterns, and how much data a decoder needs to identify a category from them.
\begin{figure*}[!t]
\centering
\includegraphics[width=\linewidth]{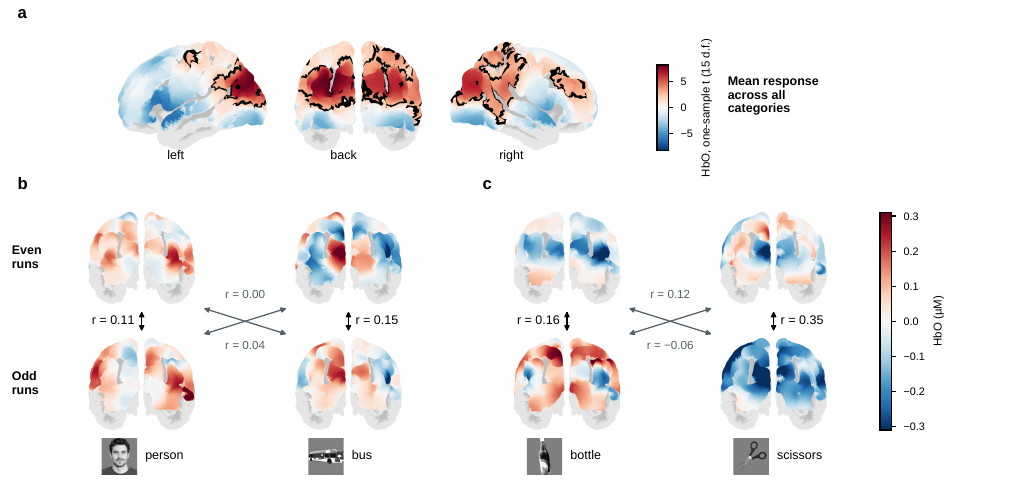}
\caption{\label{fig:patterns}\textbf{Visual cortex response across image categories.}
\textbf{a}, Mean response to all categories against rest.
Voxel time series were reconstructed from the photon time-of-flight data with
the HoloHub BCI visualisation pipeline~\cite{holohubKernelFlowBCI2026} at its default settings (Methods). We show the  one-sample $t$-test map of oxygenated haemoglobin (HbO) on a standard cortical surface template (fsaverage5). %
The black lines enclose significant increases ($q < 0.05$, false-discovery rate). 
\textbf{b}, \textbf{c}, Occipital view of the group-mean patterns of oxygenated haemoglobin in the
even and the odd runs, centred on the mean over categories, for two
example pairs.  
Arrows indicate correlations within
a category (vertical) and between categories (crossed); in both pairs,
each category's pattern correlates more with its own pattern 
than with the other categories.}
\end{figure*}
Here we apply time-domain fNIRS to a protocol initially introduced by Haxby et al. for fMRI image decoding~\cite{haxbyDistributedOverlapping2001}. %
Their split-half test  asks whether the pattern a category
evokes in one half of the data matches the same category in the other half
better than the other categories. We first ask whether the pattern each category evokes recurs in independent runs,
in another recording session and in another person, and which cortical regions contribute to that category-specific decoding. We then ask what the signal can offer in terms of a generalised brain--computer interface, i.e. how
accurately a decoder identifies the category of an unseen sample, from a known participant and from a new one without retraining for the new individual. We also ask how accuracy grows with test data, training data and the number of people who provide them. We take care to avoid some known potential pitfalls: splits that ignore data grouping structure can give optimistic error
estimates in neuroimaging and machine
learning~\cite{varoquauxAssessingTuning2017,littleUsingUnderstanding2017,varmaBiasError2006,snoekControlConfounds2019,liPerilsBlockDesign2021},
and coefficients estimated from the same data acquisition run may not be independent of each other~\cite{mumfordImpactStudyDesign2014}. Therefore, data are acquired over multiple sessions/days and the estimates used for inference here purposely hold out whole runs, sessions or participants. %
We find that we can classify seen images significantly above chance and that classification accuracies are scaling log-linearly with training dataset size, hinting that the technology is not limited by the hardware or methods themselves but rather, at least for now, only by dataset size, that is, the number of runs and of people.

\section{Results}\label{sec:results}
Sixteen participants were shown greyscale photographs from five categories (bottle, bus,
cat, person, scissors; sources in Methods) while wearing a high-density time-domain fNIRS headset (Kernel Flow2)~\cite{banKernelFlowHigh2022,duboisReliabilityBrain2024}
(Fig.~\ref{fig:design}a). Images were presented in ``category blocks'', following the protocol described in Fig.~\ref{fig:design} (see also Methods).

We used \emph{split-half analyses}~\cite{haxbyDistributedOverlapping2001} to assess the reproducibility and topography of category-specific fNIRS response patterns, and a linear decoder to quantify how accurately the category is predicted from individual samples, both within participants and for a new participant.

\begin{figure*}[htbp]
\centering
\includegraphics[width=\linewidth]{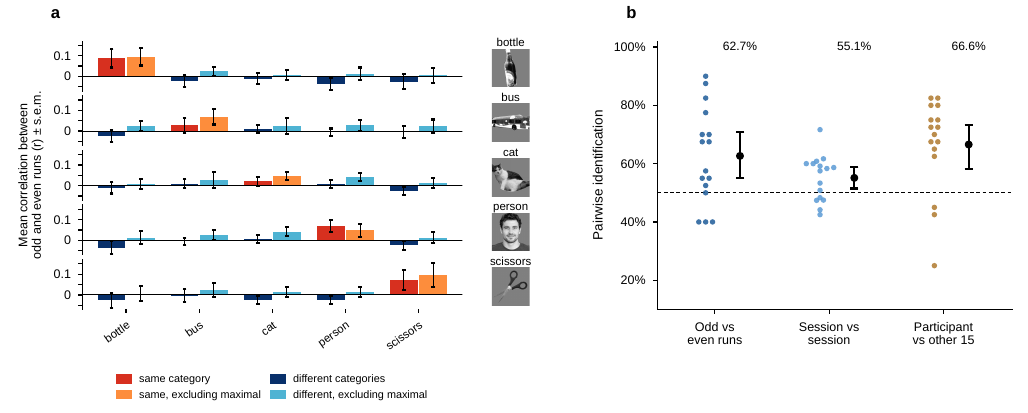}
\caption{\label{fig:haxby}\textbf{Category brain activation patterns recur across runs and
participants, and weakly across sessions.}
\textbf{a}, Correlations between the category patterns of the odd and the even
runs: same-category values
(red, orange) fall on the diagonal, and are compared to different-category values (dark and
light blue). Red and dark blue use all channels;
orange and light blue exclude, for each pair, the channels that responded most
to either category. %
\textbf{b}, Pairwise identification (chance $50\%$, dashed) between odd and
even runs, between sessions and  between a participant and the mean of the
other fifteen (coloured circles show individual data points; in black, the mean and 95\% CI).
$n = 16$ participants.} %
\end{figure*}

\textbf{Split-half analysis}.
\label{sec:results:haxby} In the tomographic reconstruction of the HoloHub BCI visualisation
pipeline~\cite{holohubKernelFlowBCI2026}, oxygenated haemoglobin increased during image presentation relative to rest 
(all categories against rest) in 1{,}803 of 7{,}116 grey-matter voxels
(false-discovery rate $q < 0.05$), most strongly on both sides over occipital
and parietal cortex (Fig.~\ref{fig:patterns}a). %

In the split-half
test~\cite{haxbyDistributedOverlapping2001}, we correlated each participant's
category patterns, centred on their mean, between odd- and even-numbered runs
and scored pairwise identification (Fig.~\ref{fig:design}c), i.e. chance classification is $50\%$. Fig.~\ref{fig:patterns}b,c shows the group-mean patterns of two
pairs. Pairwise identification reached $62.7\%$ ($95\%$ confidence interval (CI)
$55.0$--$70.8\%$). A permutation test, where we repeat the analysis 1{,}000 times with shuffled labels, shows that only a very small fraction of these tests, $P = 0.003$, deliver the same score as the true-labelled data (Methods).
Averaged over participants, every same-category correlation exceeded the mean of its
different-category correlations, but all were small (at most $r = 0.09$; Fig.~\ref{fig:haxby}a); correlations between the group-mean patterns of Fig.~\ref{fig:patterns}b,c are larger. 
When testing across different sessions, pairwise identification is lower than between odd and even runs (pairwise identification $55.1\%$, $P = 0.016$, against $62.7\%$), partly because each session's pattern averages one to five runs, whereas each half of the odd--even split averages about eight (Supplementary Note~\ref{sm:haxby:sessions}). %

However, the brain activation patterns are seen to recur across participants. The original fMRI study did not compare patterns across participants, because anatomical alignment of individual brains was inadequate at that level of detail~\cite{haxbyDistributedOverlapping2001}. Later fMRI work classified viewed objects from other participants' data~\cite{shinkarevaUsingFMRIBrain2008} and aligned individual response patterns functionally (hyperalignment)~\cite{haxbyCommonHighDimensional2011}. Here, every channel has the same
nominal position in every session, which allows a channel-by-channel comparison, although it does not by itself make the channels correspond anatomically. A held-out participant's patterns
matched the mean patterns of the other fifteen with $66.6\%$ pairwise identification
(CI $58.3$--$73.3\%$; $P = 0.001$), see Fig.~\ref{fig:haxby}b. More details are provided in Supplementary Note~\ref{sm:haxby:cross}.

\textbf{Split-half regional analysis}
\label{sec:results:where}
\begin{figure*}[htbp]
\centering
\includegraphics[width=\linewidth]{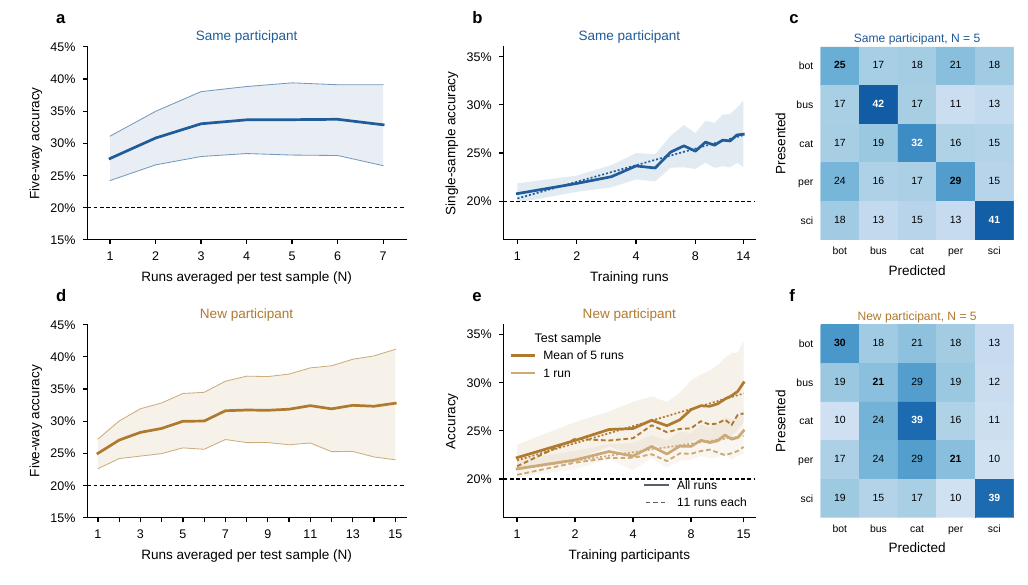}
\caption{\label{fig:decoding}\textbf{Decoding within a participant and for a
new participant.}
Top row (blue), decoder trained on the participant's other runs; bottom row
(ochre), on the other fifteen participants.
\textbf{a}, \textbf{d}, Accuracy against the number $N$ of held-out 5-min runs
averaged per test sample (every point in Supplementary Table~\ref{tab:ncurves}).
\textbf{b}, \textbf{e}, Accuracy against the number of training runs
(\textbf{b}, single test runs) and of training participants (\textbf{e}; light,
single test runs; dark, the mean of five; dashed, 11 runs per training
participant), on logarithmic axes with straight-line fits (dotted).
\textbf{a}, \textbf{b}, \textbf{d}, \textbf{e}, Lines, group means; bands,
participant-bootstrap $95\%$ confidence intervals; dashed lines, chance ($20\%$).
\textbf{c}, \textbf{f}, Confusion matrices with five test runs averaged (rows,
presented; columns, predicted); the bold diagonal is the recall. Source data
are provided.}
\end{figure*}
In order to examine the regional distribution of the category information, we repeated the split-half test with
the channels restricted to brain areas (Supplementary Note~\ref{sm:haxby:lobes}), with Holm-corrected $P$ values (a stricter test that raises each $P$ to allow for several areas being tested at once). Pairwise identification was above chance
over the occipital ($65.5\%$, Holm $P = 0.004$) and parietal cortex ($60.2\%$, Holm
$P = 0.036$), but not over frontal ($55.0\%$) or temporal cortex ($53.4\%$;
Holm $P = 0.274$ for both; Supplementary Table~\ref{tab:regions}).
These analyses provided evidence of category-related information in channels assigned to occipital and parietal regions. Identification accuracy in the frontal and temporal channel groups did not reach statistical significance after Holm correction.

Although the short channels measure
mostly superficial signals~\cite{gagnonShortSeparation2012}, they may carry
part of the information. We verified that the short channels on their own perform worse, close to chance level, and that regressing them out of the other channels changes the split-half results only marginally (Supplementary Note~\ref{sm:review:scalp}).

\textbf{Brain decoding within a participant.}
\label{sec:results:within}
A linear
decoder, which suits small and noisy data
sets~\cite{mullerLinearNonlinearMethods2003,schulzMeasurementNoiseLimits2026},
was trained on a selection of runs from a single participant and tested on unseen runs
(see Methods). This identifies the category of one sample from a held-out run with
$27.6\%$ accuracy (CI $24.2$--$31.1\%$; first point of
Fig.~\ref{fig:decoding}a). %
Accuracy was only slightly lower, $26.0\%$, when the held-out run came from a session the decoder had not seen, which also leaves fewer runs for training (Supplementary Note~\ref{sm:decoding:sessions}). Both same-session and unseen-session tests exceeded their permutation nulls (Holm $P \le 0.042$). %

Accuracy rose when both test and training data increased. Averaging the test data over two held-out runs, accuracy reached $30.8\%$ and levelled off at $32.9$--$33.7\%$ for three
to seven runs (Fig.~\ref{fig:decoding}a).\\
A decoder trained on one of a
participant's runs identified a single sample of a held-out run with $20.8\%$ accuracy, against $27.6\%$ when trained on all other runs. Fig.~\ref{fig:decoding}b shows a log-linear increase of accuracy with training dataset size, i.e. each doubling of
the training data increases accuracy by $1.7$ percentage points.  %
Figure~\ref{fig:decoding}c shows the confusion matrix for the case in which we average across five test runs, with classification accuracies that range from $25.1\%$ for bottles
to $41.6\%$ for buses. %

\textbf{Brain decoding across participants}
\label{sec:results:new}
We also tested the decoder when trained on $M$ participants and tested on a new, unseen
participant. Trained on the other fifteen
participants, with no data from the person tested, the decoder identified the
category of one sample with $25.0\%$ accuracy (CI $22.6$--$27.2\%$; Holm
$P = 0.007$; Fig.~\ref{fig:decoding}d). %

Accuracy rose with the number of participants the decoder was trained on
(Fig.~\ref{fig:decoding}e): from $21.1\%$ with one training participant to
$25.0\%$ with fifteen for single test runs, and from $22.2\%$ to $30.0\%$ with
five test runs averaged. Each doubling of the training participants added
$0.9$ percentage points ($95\%$ CI $0.4$--$1.3$) for single test runs and
$1.8$ ($0.8$--$2.8$) for the mean of five, therefore again showing a log-linear dependence of accuracy on dataset size. %
A similar but slower trend is seen when each training participant contributes only
11 runs (rather than all of their 11 to 30 runs; $0.6$ and $1.1$ percentage
points per doubling, dashed lines in Fig.~\ref{fig:decoding}e), so adding participants helps even at equal data per participant (Supplementary Note~\ref{sm:decoding:logfit}). %
Figure~\ref{fig:decoding}f shows the confusion matrix for the case in which we test on new participants and average across five test runs, with classification accuracies that range from $21\%$ for bus/person
to $39\%$ for cat/scissors.

\section{Discussion and conclusions}\label{sec:discussion}

Wearable neurotechnologies could take the decoding of visual content out of dedicated imaging facilities and into brain--computer interfaces for everyday use. We found that a wearable high-density time-domain fNIRS headset, used in 16 participants viewing images from five categories, records brain response patterns that distinguish the categories. These patterns recurred across runs and participants, and weakly across sessions. This repeats, in weaker form, the split-half result of Haxby et al.~\cite{haxbyDistributedOverlapping2001}: pairwise identification was 62.7\% within participants and 55.1\% between sessions. That study is a historical reference point for the method rather than a current fMRI benchmark. With voxels in ventral temporal cortex selected by an omnibus category test, it identified the viewed category in 96\% of pairwise comparisons, against 62.7\% here with all channels and no selection (selection of that kind is biased on these data; Supplementary Note~\ref{sm:haxby:secondary}).
A linear decoder that never saw its test data identified the category of a single sample with 27.6\% accuracy within participants. We also tested with a decoder trained on 15 participants and tested on an unseen, new participant with accuracies up to 25.0\% when testing on a single run. These results can be increased by averaging over multiple runs, e.g.  averaging five test runs raised these to 33.7\% (within a participant) and 30.0\% (across participants).
These results demonstrate weaker information when compared with fMRI, which may be expected. Near-infrared sensitivity falls steeply with depth, so if the information that survives short-channel regression is cortical, it most plausibly comes from the superficial occipital and parietal cortex rather than ventral temporal cortex. 
We also note that the categories best decoded within participants, buses and scissors, also correspond to images that lie at the extremes of image contrast and object area within the field of view and it is possible that this has contributed to the better classification of these categories. \\
These results have three implications for time-domain fNIRS as a brain--computer interface. \\
\textit{Training over testing} - our data support the conclusion that calibration, i.e. the size of the training dataset matters more than averaging test data. Indeed, accuracy rose by 1.7 percentage points with each doubling of a participant’s own training runs. Conversely, averaging test runs helped only up to about three runs and then levelled off, partly because each run added to the test average is one run fewer for training (Supplementary Note~\ref{sm:methods:decoding}). A practical system should therefore invest in calibration data from its user rather than in longer read-outs.\\
\textit{Calibration-free operation} - this appears to be possible but requires more investigation. A decoder trained on about 20 h of recordings from fifteen other people reached 25.0\% on a single sample from a new person. It gained only 0.9 percentage points per doubling of training participants. We might expect that functional alignment of brain patterns between people, or pooled training followed by user fine-tuning, is likely to help, possibly more so  than simply adding participants.\\
\textit{Scaling with larger datasets} -  Our results show a clear log-linear trend within the measured ranges, i.e. 1 to 14 runs and 1 to 15 participants, all with significantly fewer training samples than features (about 70 within a participant, about 1,200 across participants, versus 5,446 features, i.e. the combined oxygenated (HbO) and deoxygenated (HbR) haemoglobin channels). We should expect the accuracy to eventually saturate, at a level set by how much category information the features carry. The decoder’s regularisation, tuned here at small sample sizes, would also need re-tuning as data grows. Taken at face value, the same-participant accuracy scaling would need about ten-thousand-fold more calibration data to reach 50\%, i.e. about 13{,}000 hours of one person's recordings at 5\,min per run. We are currently seeing investment in larger and larger datasets, e.g. in fMRI, where the most extensively scanned participants now have about 200 hours of data each~\cite{stlaurentCNeuroModTHINGS2026}, and a recent study pooled over 1{,}000 hours of fMRI from 720 people~\cite{dascoliFoundationModelVision2026}. However, we might speculate that gains on the scale needed here are more likely to come from better features than from more data alone, thus calling for studies that examine routes to high signal-to-noise ratios and purposely designed sensor placement strategies.

In conclusion, wearable time-domain fNIRS carries category information about seen images that can be decoded above chance from single samples, both within participants and, more weakly, in people the decoder has never seen. Present accuracies are far from what a practical brain–computer interface needs. However, accuracy improved steadily with more calibration data and with more training participants. This identifies a clear path forward where more calibration data from each user, alignment of brain patterns between people, and richer depth-resolved time-domain features hold the promise for efficient light-based brain--computer interfaces.

\section{Methods}\label{sec:methods}

\subsection{Participants, stimuli and acquisition}\label{sec:methods:data}

Sixteen participants (aged 20--40 years)  took part in 56 recording
sessions. All reported normal or corrected-to-normal vision, gave written
informed consent and completed an analysable session; no other exclusion
criteria were set in advance. All data from all participants and recording sessions were included in the analysis, except for one run that was truncated due to a technical recording glitch. 
The study was approved by the College of Science and Engineering Ethics
Committee of the University of Glasgow (approval no.\ 300240113).\\
The participants were shown greyscale photographs from five categories (bottle, bus, cat, person, scissors; sources below) while wearing a high-density time-domain fNIRS headset (Kernel Flow2). Images were presented in “category
blocks”,  each comprising six image presentations from the same category: five distinct images and one immediate repetition, in randomised order. To encourage participants to maintain attention, they were asked to perform a one-back repetition-detection task, pressing a key whenever an image was identical to the immediately preceding image. Each image was displayed for 0.5\,s, with a 1.5-s interval between consecutive images.
We divide sessions into  runs that contain ten blocks, i.e. two blocks for each of the 5 categories (Fig.~\ref{fig:design}b). Across a total of 56 sessions the
participants completed 252 runs, between 11 and 30 each. One general linear
model per run gave one coefficient map, one sample per category: 1{,}260 samples in all.
The 300
greyscale images, 60 per category (two of the person files hold the same
image), come from the COCO dataset~\cite{linMicrosoftCOCO2014} and from image
collections on images.cv~\cite{imagescvDatasets2026} and
Kaggle~\cite{guptaHumanFaces2020} (Supplementary Note~\ref{sm:methods:stimuli}).\\
The one-back task kept attention on the images. Participants detected $97.0\%$ of the repeats ($88.7$ to
$100\%$ per participant), with no detectable difference between categories.

The channel analyses use the concentration changes of oxygenated
and deoxygenated haemoglobin (HbO and HbR) that the manufacturer's
software~\cite{duboisReliabilityBrain2024} derives from the recordings, at
3.76\,Hz. Channels are source--detector pairs at the nominal positions of the
headset, the same in every session and not digitised per participant
(template coordinates; Supplementary Note~\ref{sm:haxby:lobes}). Because the software retained
different channels in different sessions, decoding uses the union of all 2{,}723 channels,
with channels missing from a session set to zero (5{,}446 features), and the
split-half analysis uses the channels recorded in all of a participant's runs.
The five categories are equally frequent, so accuracy equals balanced accuracy.

\subsection{Coefficient model}\label{sec:methods:glm}

Each run was summarised by a general linear model, as proposed for fNIRS
classification~\cite{vonluhmannUsingGeneralLinear2020}, fitted separately for
every run, channel and chromophore so that no information passes between runs
or participants. The twelve presentations of a category in a run were
convolved with a double-gamma haemodynamic response
function~\cite{shanModelingHemodynamicResponses2014} and averaged into one
regressor $x_c(t)$ (Supplementary Note~\ref{sm:methods:earlier}).
Each signal $y(t)$ was then fitted by
ordinary least squares with the five categories in one model,
\begin{equation}
y(t) = \sum_{c=1}^{5} \beta_c\, x_c(t) + \sum_{m=0}^{4} \gamma_m \cos\!\left(\frac{\pi m t}{T}\right) + \varepsilon(t),
\label{eq:glm}
\end{equation}
where $\beta_c$ is the amplitude of the response to category $c$, $\gamma_m$
are the drift coefficients, $\varepsilon(t)$ is the residual and $T$ is the
duration of the run. The cosine terms with periods longer than $128$\,s
($m = 0$ to $4$ in a 5-min run, including the constant) remove slow drift. The
sample of category $c$ in a run is the vector of its coefficients $\beta_c$ over
the channels of both chromophores; a positive deoxygenated coefficient marks a
decrease. %

\subsection{Brain activity reconstruction}\label{sec:methods:map}

The brain activity reconstruction was used only to locate the visual response (Fig.~\ref{fig:patterns}a).
Voxel time series were reconstructed from the time-of-flight data of each
session with the open real-time HoloHub BCI visualisation
pipeline~\cite{holohubKernelFlowBCI2026}, released by NVIDIA and Kernel, unchanged and at
its default settings, for all 56 sessions. We ran it offline on our own computers, with the sensitivity matrix of the headset that Kernel provides for its average head model. The category regressors and drift terms of the channel model were fitted to each grey-matter voxel. %

\subsection{Split-half pattern analysis}\label{sec:methods:haxby}

To test whether a category's pattern recurs in independent data, the
complete runs of each participant were assigned alternately to two
halves~\cite{haxbyDistributedOverlapping2001}. A category's
pattern in a half is the mean of its coefficients over that half's runs, on
both chromophores; each feature is centred on its mean over the five
categories, and patterns are compared by Pearson correlation. Pairwise
identification, the primary measure, scores for each pair of categories how
often a category's pattern correlates more with its own pattern in the other
half than with the other category's (chance $50\%$).
The same comparison was made between recording sessions, and
between a held-out participant's patterns and the mean patterns of the other
fifteen (Supplementary Notes~\ref{sm:haxby:sessions} and~\ref{sm:haxby:cross}).

\subsection{Brain decoding}\label{sec:methods:decoding}
Each sample is the vector of category coefficients $\beta_c$ of one run [Eq.~(\ref{eq:glm})] over all channels of both chromophores, giving $p = 5{,}446$ features. Training samples are stacked into a matrix $\mathbf{X} \in \mathbb{R}^{n \times p}$, with $n = 5 \times$ (number of training runs), and their categories into a one-hot label matrix $\mathbf{Y} \in \mathbb{R}^{n \times 5}$. Within a participant, the decoder is trained on all of the participant's other runs. For a new participant, it is trained on every run of the other fifteen participants. No run contributes to both training and test data. Because $n \ll p$ ($n \approx 70$ within a participant and $n \approx 1{,}200$ across participants), the least-squares problem $\min_{\mathbf{W}} \lVert \mathbf{X}\mathbf{W} - \mathbf{Y} \rVert^{2}$ is underdetermined, and we use its minimum-norm closed-form solution, 
\begin{equation} 
\mathbf{W} = \mathbf{X}^{\top} \left( \mathbf{X}\mathbf{X}^{\top} \right)^{+} \mathbf{Y} \in \mathbb{R}^{p \times 5}, \label{eq:decoder} 
\end{equation} 
where $^{+}$ denotes the Moore--Penrose pseudo-inverse of the $n \times n$ Gram matrix, which discards singular values below a fixed fraction (rcond) of the largest. This truncation is the decoder's only regularisation. For testing, the category-$c$ samples of $N$ held-out runs are averaged to give one sample per category, forming $\mathbf{X}_{\mathrm{test}} \in \mathbb{R}^{5 \times p}$. The scores 
\begin{equation} 
\mathbf{S} = \mathbf{X}_{\mathrm{test}} \mathbf{W} \in \mathbb{R}^{5 \times 5} \label{eq:scores} 
\end{equation} 
assign each test sample to the category with the largest score, and accuracy is computed over the five test samples. Within participants, features are standardised with the mean and population standard deviation of the training samples, and rcond $= 0.001$. Across participants, features are left unstandardised, and rcond $= 0.00398$.

\subsection{Statistics and reproducibility}\label{sec:methods:stats}

The participant is the unit of inference~\cite{varoquauxAssessingTuning2017}.
Group values are means over participants, with percentile $95\%$ confidence
intervals (CI) from $5{,}000$ bootstrap resamples of participants. Significance was
assessed with permutation tests. This deliberately breaks any real link between brain pattern and category, while keeping everything else the same: the same data, the same number of samples per class, the same noise. 
For decoding, the null distribution was obtained by randomly permuting the category labels of the training samples, fully retraining the decoder and testing it on the held-out data, and then repeated 1,000 times (i.e. over 1,000 different permutations). For the split-half analysis, the five category labels were permuted within every run and every later step was repeated, also 1,000 times.
 One-sided permutation $P$ values were computed as $(k + 1)/(B + 1)$, where $k$ is the number of the $B = 1{,}000$ permutations with accuracy at least that observed. The smallest attainable value, with $k = 0$, is therefore $P = 1/1{,}001 \approx 0.001$.
Multiple comparisons were
corrected by Holm's procedure~\cite{holmSimpleSequentiallyRejective1979}
within each family of tests; $P$ values marked `Holm' are corrected within their
family, and all others are from single permutation tests and are uncorrected.
The held-out-session test, the learning curves, the assignment of channels to
lobes and the one-sample $t$-test map of Fig.~\ref{fig:patterns}a are described
in Supplementary Notes~\ref{sm:decoding:sessions}, \ref{sm:decoding:logfit}, \ref{sm:haxby:lobes} and~\ref{sm:map:recon}.

\section*{Declaration of the use of AI}

AI-assisted tools (Claude Code, Anthropic) were used to draft and debug analysis code, search the literature and edit initial drafts of the text. The authors designed the study and the analyses, made all analytical decisions, reviewed all code and wrote the final version of the text. The person image of Fig.~\ref{fig:design}a is a fictional portrait generated from a text description alone (OpenAI, codex-cli 0.174.0).

\section*{Acknowledgements}\label{sec:acknowledgements}

G.W. and Y.H. acknowledge support from the
China Scholarship Council. 
D.F. acknowledges support from the Royal Academy of Engineering Chair in
Emerging Technologies programme and the UK Engineering and Physical Sciences
Research Council (grants EP/T00097X/1, EP/Y029097/1 and EP/Z533166/1).

\section*{Author contributions}
G.W. contributed to methodology, data analysis, visualisation, and manuscript
drafting and revision.
Y.H. contributed to the experimental design and acquired the data and edited and revised the manuscript.
O.D.N. and K.S. contributed to the experimental design and data acquisition, and to
the original analysis code.
M.T. contributed to the experimental protocol.
L.S.P. oversaw the project and contributed to manuscript preparation.
L.F.M. revised the manuscript.
D.F. contributed to conceptualisation, manuscript revision, project
administration and funding acquisition.
All authors read and approved the final manuscript.

\section*{Competing interests}

The authors declare no competing interests.

\nocite{benjaminiControllingFalseDiscovery1995,tzourioMazoyerAutomatedAnatomical2002}
\clearpage
\bibliography{ref}

\begin{thebibliography}{58}%
\makeatletter
\providecommand \@ifxundefined [1]{%
 \@ifx{#1\undefined}
}%
\providecommand \@ifnum [1]{%
 \ifnum #1\expandafter \@firstoftwo
 \else \expandafter \@secondoftwo
 \fi
}%
\providecommand \@ifx [1]{%
 \ifx #1\expandafter \@firstoftwo
 \else \expandafter \@secondoftwo
 \fi
}%
\providecommand \natexlab [1]{#1}%
\providecommand \enquote  [1]{``#1''}%
\providecommand \bibnamefont  [1]{#1}%
\providecommand \bibfnamefont [1]{#1}%
\providecommand \citenamefont [1]{#1}%
\providecommand \href@noop [0]{\@secondoftwo}%
\providecommand \href [0]{\begingroup \@sanitize@url \@href}%
\providecommand \@href[1]{\@@startlink{#1}\@@href}%
\providecommand \@@href[1]{\endgroup#1\@@endlink}%
\providecommand \@sanitize@url [0]{\catcode `\\12\catcode `\$12\catcode
  `\&12\catcode `\#12\catcode `\^12\catcode `\_12\catcode `\%12\relax}%
\providecommand \@@startlink[1]{}%
\providecommand \@@endlink[0]{}%
\providecommand \url  [0]{\begingroup\@sanitize@url \@url }%
\providecommand \@url [1]{\endgroup\@href {#1}{\urlprefix }}%
\providecommand \urlprefix  [0]{URL }%
\providecommand \Eprint [0]{\href }%
\providecommand \doibase [0]{http://dx.doi.org/}%
\providecommand \selectlanguage [0]{\@gobble}%
\providecommand \bibinfo  [0]{\@secondoftwo}%
\providecommand \bibfield  [0]{\@secondoftwo}%
\providecommand \translation [1]{[#1]}%
\providecommand \BibitemOpen [0]{}%
\providecommand \bibitemStop [0]{}%
\providecommand \bibitemNoStop [0]{.\EOS\space}%
\providecommand \EOS [0]{\spacefactor3000\relax}%
\providecommand \BibitemShut  [1]{\csname bibitem#1\endcsname}%
\let\auto@bib@innerbib\@empty
\bibitem [{\citenamefont {Haxby}\ \emph {et~al.}(2001)\citenamefont {Haxby},
  \citenamefont {Gobbini}, \citenamefont {Furey}, \citenamefont {Ishai},
  \citenamefont {Schouten},\ and\ \citenamefont
  {Pietrini}}]{haxbyDistributedOverlapping2001}%
  \BibitemOpen
  \bibfield  {author} {\bibinfo {author} {\bibfnamefont {J.~V.}\ \bibnamefont
  {Haxby}}, \bibinfo {author} {\bibfnamefont {M.~I.}\ \bibnamefont {Gobbini}},
  \bibinfo {author} {\bibfnamefont {M.~L.}\ \bibnamefont {Furey}}, \bibinfo
  {author} {\bibfnamefont {A.}~\bibnamefont {Ishai}}, \bibinfo {author}
  {\bibfnamefont {J.~L.}\ \bibnamefont {Schouten}}, \ and\ \bibinfo {author}
  {\bibfnamefont {P.}~\bibnamefont {Pietrini}},\ }\href {\doibase
  10.1126/science.1063736} {\bibfield  {journal} {\bibinfo  {journal}
  {Science}\ }\textbf {\bibinfo {volume} {293}},\ \bibinfo {pages} {2425}
  (\bibinfo {year} {2001})}\BibitemShut {NoStop}%
\bibitem [{\citenamefont {Kamitani}\ and\ \citenamefont
  {Tong}(2005)}]{kamitaniDecodingVisualSubjective2005}%
  \BibitemOpen
  \bibfield  {author} {\bibinfo {author} {\bibfnamefont {Y.}~\bibnamefont
  {Kamitani}}\ and\ \bibinfo {author} {\bibfnamefont {F.}~\bibnamefont
  {Tong}},\ }\href {\doibase 10.1038/nn1444} {\bibfield  {journal} {\bibinfo
  {journal} {Nature Neuroscience}\ }\textbf {\bibinfo {volume} {8}},\ \bibinfo
  {pages} {679} (\bibinfo {year} {2005})}\BibitemShut {NoStop}%
\bibitem [{\citenamefont {Kay}\ \emph {et~al.}(2008)\citenamefont {Kay},
  \citenamefont {Naselaris}, \citenamefont {Prenger},\ and\ \citenamefont
  {Gallant}}]{kayIdentifyingNaturalImages2008}%
  \BibitemOpen
  \bibfield  {author} {\bibinfo {author} {\bibfnamefont {K.~N.}\ \bibnamefont
  {Kay}}, \bibinfo {author} {\bibfnamefont {T.}~\bibnamefont {Naselaris}},
  \bibinfo {author} {\bibfnamefont {R.~J.}\ \bibnamefont {Prenger}}, \ and\
  \bibinfo {author} {\bibfnamefont {J.~L.}\ \bibnamefont {Gallant}},\ }\href
  {\doibase 10.1038/nature06713} {\bibfield  {journal} {\bibinfo  {journal}
  {Nature}\ }\textbf {\bibinfo {volume} {452}},\ \bibinfo {pages} {352}
  (\bibinfo {year} {2008})}\BibitemShut {NoStop}%
\bibitem [{\citenamefont {Horikawa}\ and\ \citenamefont
  {Kamitani}(2017)}]{horikawaGenericDecoding2017}%
  \BibitemOpen
  \bibfield  {author} {\bibinfo {author} {\bibfnamefont {T.}~\bibnamefont
  {Horikawa}}\ and\ \bibinfo {author} {\bibfnamefont {Y.}~\bibnamefont
  {Kamitani}},\ }\href {\doibase 10.1038/ncomms15037} {\bibfield  {journal}
  {\bibinfo  {journal} {Nature Communications}\ }\textbf {\bibinfo {volume}
  {8}},\ \bibinfo {pages} {15037} (\bibinfo {year} {2017})}\BibitemShut
  {NoStop}%
\bibitem [{\citenamefont {Allen}\ \emph {et~al.}(2022)\citenamefont {Allen},
  \citenamefont {St-Yves}, \citenamefont {Wu}, \citenamefont {Breedlove},
  \citenamefont {Prince}, \citenamefont {Dowdle}, \citenamefont {Nau},
  \citenamefont {Caron}, \citenamefont {Pestilli}, \citenamefont {Charest},
  \citenamefont {Hutchinson}, \citenamefont {Naselaris},\ and\ \citenamefont
  {Kay}}]{allenMassive7TFMRI2022}%
  \BibitemOpen
  \bibfield  {author} {\bibinfo {author} {\bibfnamefont {E.~J.}\ \bibnamefont
  {Allen}}, \bibinfo {author} {\bibfnamefont {G.}~\bibnamefont {St-Yves}},
  \bibinfo {author} {\bibfnamefont {Y.}~\bibnamefont {Wu}}, \bibinfo {author}
  {\bibfnamefont {J.~L.}\ \bibnamefont {Breedlove}}, \bibinfo {author}
  {\bibfnamefont {J.~S.}\ \bibnamefont {Prince}}, \bibinfo {author}
  {\bibfnamefont {L.~T.}\ \bibnamefont {Dowdle}}, \bibinfo {author}
  {\bibfnamefont {M.}~\bibnamefont {Nau}}, \bibinfo {author} {\bibfnamefont
  {B.}~\bibnamefont {Caron}}, \bibinfo {author} {\bibfnamefont
  {F.}~\bibnamefont {Pestilli}}, \bibinfo {author} {\bibfnamefont
  {I.}~\bibnamefont {Charest}}, \bibinfo {author} {\bibfnamefont {J.~B.}\
  \bibnamefont {Hutchinson}}, \bibinfo {author} {\bibfnamefont
  {T.}~\bibnamefont {Naselaris}}, \ and\ \bibinfo {author} {\bibfnamefont
  {K.}~\bibnamefont {Kay}},\ }\href {\doibase 10.1038/s41593-021-00962-x}
  {\bibfield  {journal} {\bibinfo  {journal} {Nature Neuroscience}\ }\textbf
  {\bibinfo {volume} {25}},\ \bibinfo {pages} {116} (\bibinfo {year}
  {2022})}\BibitemShut {NoStop}%
\bibitem [{\citenamefont {Shen}\ \emph {et~al.}(2019)\citenamefont {Shen},
  \citenamefont {Horikawa}, \citenamefont {Majima},\ and\ \citenamefont
  {Kamitani}}]{shenDeepImageReconstruction2019}%
  \BibitemOpen
  \bibfield  {author} {\bibinfo {author} {\bibfnamefont {G.}~\bibnamefont
  {Shen}}, \bibinfo {author} {\bibfnamefont {T.}~\bibnamefont {Horikawa}},
  \bibinfo {author} {\bibfnamefont {K.}~\bibnamefont {Majima}}, \ and\ \bibinfo
  {author} {\bibfnamefont {Y.}~\bibnamefont {Kamitani}},\ }\href {\doibase
  10.1371/journal.pcbi.1006633} {\bibfield  {journal} {\bibinfo  {journal}
  {PLOS Computational Biology}\ }\textbf {\bibinfo {volume} {15}},\ \bibinfo
  {pages} {e1006633} (\bibinfo {year} {2019})}\BibitemShut {NoStop}%
\bibitem [{\citenamefont {Takagi}\ and\ \citenamefont
  {Nishimoto}(2023)}]{takagiHighResolutionImage2023}%
  \BibitemOpen
  \bibfield  {author} {\bibinfo {author} {\bibfnamefont {Y.}~\bibnamefont
  {Takagi}}\ and\ \bibinfo {author} {\bibfnamefont {S.}~\bibnamefont
  {Nishimoto}},\ }in\ \href {\doibase 10.1109/CVPR52729.2023.01389} {\emph
  {\bibinfo {booktitle} {Proceedings of the IEEE/CVF Conference on Computer
  Vision and Pattern Recognition}}}\ (\bibinfo {year} {2023})\ pp.\ \bibinfo
  {pages} {14453--14463}\BibitemShut {NoStop}%
\bibitem [{\citenamefont {Cichy}\ \emph {et~al.}(2014)\citenamefont {Cichy},
  \citenamefont {Pantazis},\ and\ \citenamefont
  {Oliva}}]{cichyResolvingObjectRecognition2014}%
  \BibitemOpen
  \bibfield  {author} {\bibinfo {author} {\bibfnamefont {R.~M.}\ \bibnamefont
  {Cichy}}, \bibinfo {author} {\bibfnamefont {D.}~\bibnamefont {Pantazis}}, \
  and\ \bibinfo {author} {\bibfnamefont {A.}~\bibnamefont {Oliva}},\ }\href
  {\doibase 10.1038/nn.3635} {\bibfield  {journal} {\bibinfo  {journal} {Nature
  Neuroscience}\ }\textbf {\bibinfo {volume} {17}},\ \bibinfo {pages} {455}
  (\bibinfo {year} {2014})}\BibitemShut {NoStop}%
\bibitem [{\citenamefont {van~de Nieuwenhuijzen}\ \emph
  {et~al.}(2013)\citenamefont {van~de Nieuwenhuijzen}, \citenamefont {Backus},
  \citenamefont {Bahramisharif}, \citenamefont {Doeller}, \citenamefont
  {Jensen},\ and\ \citenamefont {van
  Gerven}}]{vandenieuwenhuijzenMEGVisualCategory2013}%
  \BibitemOpen
  \bibfield  {author} {\bibinfo {author} {\bibfnamefont {M.~E.}\ \bibnamefont
  {van~de Nieuwenhuijzen}}, \bibinfo {author} {\bibfnamefont {A.~R.}\
  \bibnamefont {Backus}}, \bibinfo {author} {\bibfnamefont {A.}~\bibnamefont
  {Bahramisharif}}, \bibinfo {author} {\bibfnamefont {C.~F.}\ \bibnamefont
  {Doeller}}, \bibinfo {author} {\bibfnamefont {O.}~\bibnamefont {Jensen}}, \
  and\ \bibinfo {author} {\bibfnamefont {M.~A.~J.}\ \bibnamefont {van
  Gerven}},\ }\href {\doibase 10.1016/j.neuroimage.2013.07.075} {\bibfield
  {journal} {\bibinfo  {journal} {NeuroImage}\ }\textbf {\bibinfo {volume}
  {83}},\ \bibinfo {pages} {1063} (\bibinfo {year} {2013})}\BibitemShut
  {NoStop}%
\bibitem [{\citenamefont {Hebart}\ \emph {et~al.}(2023)\citenamefont {Hebart},
  \citenamefont {Contier}, \citenamefont {Teichmann}, \citenamefont {Rockter},
  \citenamefont {Zheng}, \citenamefont {Kidder}, \citenamefont {Corriveau},
  \citenamefont {Vaziri-Pashkam},\ and\ \citenamefont
  {Baker}}]{hebartTHINGSdata2023}%
  \BibitemOpen
  \bibfield  {author} {\bibinfo {author} {\bibfnamefont {M.~N.}\ \bibnamefont
  {Hebart}}, \bibinfo {author} {\bibfnamefont {O.}~\bibnamefont {Contier}},
  \bibinfo {author} {\bibfnamefont {L.}~\bibnamefont {Teichmann}}, \bibinfo
  {author} {\bibfnamefont {A.~H.}\ \bibnamefont {Rockter}}, \bibinfo {author}
  {\bibfnamefont {C.~Y.}\ \bibnamefont {Zheng}}, \bibinfo {author}
  {\bibfnamefont {A.}~\bibnamefont {Kidder}}, \bibinfo {author} {\bibfnamefont
  {A.}~\bibnamefont {Corriveau}}, \bibinfo {author} {\bibfnamefont
  {M.}~\bibnamefont {Vaziri-Pashkam}}, \ and\ \bibinfo {author} {\bibfnamefont
  {C.~I.}\ \bibnamefont {Baker}},\ }\href {\doibase 10.7554/eLife.82580}
  {\bibfield  {journal} {\bibinfo  {journal} {eLife}\ }\textbf {\bibinfo
  {volume} {12}},\ \bibinfo {pages} {e82580} (\bibinfo {year}
  {2023})}\BibitemShut {NoStop}%
\bibitem [{\citenamefont {Benchetrit}\ \emph {et~al.}(2024)\citenamefont
  {Benchetrit}, \citenamefont {Banville},\ and\ \citenamefont
  {King}}]{benchetritBrainDecoding2024}%
  \BibitemOpen
  \bibfield  {author} {\bibinfo {author} {\bibfnamefont {Y.}~\bibnamefont
  {Benchetrit}}, \bibinfo {author} {\bibfnamefont {H.}~\bibnamefont
  {Banville}}, \ and\ \bibinfo {author} {\bibfnamefont {J.-R.}\ \bibnamefont
  {King}},\ }in\ \href {https://openreview.net/forum?id=3y1K6buO8c} {\emph
  {\bibinfo {booktitle} {The Twelfth International Conference on Learning
  Representations}}}\ (\bibinfo {year} {2024})\BibitemShut {NoStop}%
\bibitem [{\citenamefont {Boto}\ \emph {et~al.}(2018)\citenamefont {Boto},
  \citenamefont {Holmes}, \citenamefont {Leggett}, \citenamefont {Roberts},
  \citenamefont {Shah}, \citenamefont {Meyer}, \citenamefont {Mu{\~n}oz},
  \citenamefont {Mullinger}, \citenamefont {Tierney}, \citenamefont {Bestmann},
  \citenamefont {Barnes}, \citenamefont {Bowtell},\ and\ \citenamefont
  {Brookes}}]{botoMovingMagnetoencephalography2018}%
  \BibitemOpen
  \bibfield  {author} {\bibinfo {author} {\bibfnamefont {E.}~\bibnamefont
  {Boto}}, \bibinfo {author} {\bibfnamefont {N.}~\bibnamefont {Holmes}},
  \bibinfo {author} {\bibfnamefont {J.}~\bibnamefont {Leggett}}, \bibinfo
  {author} {\bibfnamefont {G.}~\bibnamefont {Roberts}}, \bibinfo {author}
  {\bibfnamefont {V.}~\bibnamefont {Shah}}, \bibinfo {author} {\bibfnamefont
  {S.~S.}\ \bibnamefont {Meyer}}, \bibinfo {author} {\bibfnamefont {L.~D.}\
  \bibnamefont {Mu{\~n}oz}}, \bibinfo {author} {\bibfnamefont {K.~J.}\
  \bibnamefont {Mullinger}}, \bibinfo {author} {\bibfnamefont {T.~M.}\
  \bibnamefont {Tierney}}, \bibinfo {author} {\bibfnamefont {S.}~\bibnamefont
  {Bestmann}}, \bibinfo {author} {\bibfnamefont {G.~R.}\ \bibnamefont
  {Barnes}}, \bibinfo {author} {\bibfnamefont {R.}~\bibnamefont {Bowtell}}, \
  and\ \bibinfo {author} {\bibfnamefont {M.~J.}\ \bibnamefont {Brookes}},\
  }\href {\doibase 10.1038/nature26147} {\bibfield  {journal} {\bibinfo
  {journal} {Nature}\ }\textbf {\bibinfo {volume} {555}},\ \bibinfo {pages}
  {657} (\bibinfo {year} {2018})}\BibitemShut {NoStop}%
\bibitem [{\citenamefont {Lawhern}\ \emph {et~al.}(2018)\citenamefont
  {Lawhern}, \citenamefont {Solon}, \citenamefont {Waytowich}, \citenamefont
  {Gordon}, \citenamefont {Hung},\ and\ \citenamefont
  {Lance}}]{lawhernEEGNetCompact2018}%
  \BibitemOpen
  \bibfield  {author} {\bibinfo {author} {\bibfnamefont {V.~J.}\ \bibnamefont
  {Lawhern}}, \bibinfo {author} {\bibfnamefont {A.~J.}\ \bibnamefont {Solon}},
  \bibinfo {author} {\bibfnamefont {N.~R.}\ \bibnamefont {Waytowich}}, \bibinfo
  {author} {\bibfnamefont {S.~M.}\ \bibnamefont {Gordon}}, \bibinfo {author}
  {\bibfnamefont {C.~P.}\ \bibnamefont {Hung}}, \ and\ \bibinfo {author}
  {\bibfnamefont {B.~J.}\ \bibnamefont {Lance}},\ }\href {\doibase
  10.1088/1741-2552/aace8c} {\bibfield  {journal} {\bibinfo  {journal} {Journal
  of Neural Engineering}\ }\textbf {\bibinfo {volume} {15}},\ \bibinfo {pages}
  {056013} (\bibinfo {year} {2018})}\BibitemShut {NoStop}%
\bibitem [{\citenamefont {Guenther}\ \emph {et~al.}(2024)\citenamefont
  {Guenther}, \citenamefont {Kosmyna},\ and\ \citenamefont
  {Maes}}]{guentherImageClassificationReconstruction2024}%
  \BibitemOpen
  \bibfield  {author} {\bibinfo {author} {\bibfnamefont {S.}~\bibnamefont
  {Guenther}}, \bibinfo {author} {\bibfnamefont {N.}~\bibnamefont {Kosmyna}}, \
  and\ \bibinfo {author} {\bibfnamefont {P.}~\bibnamefont {Maes}},\ }\href
  {\doibase 10.1038/s41598-024-66228-1} {\bibfield  {journal} {\bibinfo
  {journal} {Scientific Reports}\ }\textbf {\bibinfo {volume} {14}},\ \bibinfo
  {pages} {16436} (\bibinfo {year} {2024})}\BibitemShut {NoStop}%
\bibitem [{\citenamefont {Ferrante}\ \emph {et~al.}(2024)\citenamefont
  {Ferrante}, \citenamefont {Boccato}, \citenamefont {Bargione},\ and\
  \citenamefont {Toschi}}]{ferranteDecodingVisualRepresentations2024}%
  \BibitemOpen
  \bibfield  {author} {\bibinfo {author} {\bibfnamefont {M.}~\bibnamefont
  {Ferrante}}, \bibinfo {author} {\bibfnamefont {T.}~\bibnamefont {Boccato}},
  \bibinfo {author} {\bibfnamefont {S.}~\bibnamefont {Bargione}}, \ and\
  \bibinfo {author} {\bibfnamefont {N.}~\bibnamefont {Toschi}},\ }\href
  {\doibase 10.1016/j.compbiomed.2024.108701} {\bibfield  {journal} {\bibinfo
  {journal} {Computers in Biology and Medicine}\ }\textbf {\bibinfo {volume}
  {178}},\ \bibinfo {pages} {108701} (\bibinfo {year} {2024})}\BibitemShut
  {NoStop}%
\bibitem [{\citenamefont {Song}\ \emph {et~al.}(2024)\citenamefont {Song},
  \citenamefont {Liu}, \citenamefont {Li}, \citenamefont {Shi}, \citenamefont
  {Wang},\ and\ \citenamefont {Gao}}]{songDecodingNaturalImages2024}%
  \BibitemOpen
  \bibfield  {author} {\bibinfo {author} {\bibfnamefont {Y.}~\bibnamefont
  {Song}}, \bibinfo {author} {\bibfnamefont {B.}~\bibnamefont {Liu}}, \bibinfo
  {author} {\bibfnamefont {X.}~\bibnamefont {Li}}, \bibinfo {author}
  {\bibfnamefont {N.}~\bibnamefont {Shi}}, \bibinfo {author} {\bibfnamefont
  {Y.}~\bibnamefont {Wang}}, \ and\ \bibinfo {author} {\bibfnamefont
  {X.}~\bibnamefont {Gao}},\ }in\ \href {https://arxiv.org/abs/2308.13234}
  {\emph {\bibinfo {booktitle} {International Conference on Learning
  Representations (ICLR)}}}\ (\bibinfo {year} {2024})\BibitemShut {NoStop}%
\bibitem [{\citenamefont {Li}\ \emph {et~al.}(2024)\citenamefont {Li},
  \citenamefont {Wei}, \citenamefont {Li}, \citenamefont {Zou},\ and\
  \citenamefont {Liu}}]{liVisualDecodingReconstruction2024}%
  \BibitemOpen
  \bibfield  {author} {\bibinfo {author} {\bibfnamefont {D.}~\bibnamefont
  {Li}}, \bibinfo {author} {\bibfnamefont {C.}~\bibnamefont {Wei}}, \bibinfo
  {author} {\bibfnamefont {S.}~\bibnamefont {Li}}, \bibinfo {author}
  {\bibfnamefont {J.}~\bibnamefont {Zou}}, \ and\ \bibinfo {author}
  {\bibfnamefont {Q.}~\bibnamefont {Liu}},\ }in\ \href {\doibase
  10.52202/079017-3266} {\emph {\bibinfo {booktitle} {Advances in Neural
  Information Processing Systems}}},\ Vol.~\bibinfo {volume} {37}\ (\bibinfo
  {year} {2024})\ pp.\ \bibinfo {pages} {102822--102864}\BibitemShut {NoStop}%
\bibitem [{\citenamefont {Bai}\ \emph {et~al.}(2024)\citenamefont {Bai},
  \citenamefont {Wang}, \citenamefont {Cao}, \citenamefont {Ge}, \citenamefont
  {Yuan},\ and\ \citenamefont {Shan}}]{baiDreamDiffusion2024}%
  \BibitemOpen
  \bibfield  {author} {\bibinfo {author} {\bibfnamefont {Y.}~\bibnamefont
  {Bai}}, \bibinfo {author} {\bibfnamefont {X.}~\bibnamefont {Wang}}, \bibinfo
  {author} {\bibfnamefont {Y.-P.}\ \bibnamefont {Cao}}, \bibinfo {author}
  {\bibfnamefont {Y.}~\bibnamefont {Ge}}, \bibinfo {author} {\bibfnamefont
  {C.}~\bibnamefont {Yuan}}, \ and\ \bibinfo {author} {\bibfnamefont
  {Y.}~\bibnamefont {Shan}},\ }in\ \href {\doibase
  10.1007/978-3-031-72751-1_27} {\emph {\bibinfo {booktitle} {Computer Vision
  -- ECCV 2024}}}\ (\bibinfo  {publisher} {Springer Nature Switzerland},\
  \bibinfo {year} {2024})\ pp.\ \bibinfo {pages} {472--488}\BibitemShut
  {NoStop}%
\bibitem [{\citenamefont {Qian}\ \emph {et~al.}(2024)\citenamefont {Qian},
  \citenamefont {Zeng}, \citenamefont {Cheng}, \citenamefont {Liu},
  \citenamefont {Bikki},\ and\ \citenamefont {Pan}}]{qianNeuroDM2024}%
  \BibitemOpen
  \bibfield  {author} {\bibinfo {author} {\bibfnamefont {D.}~\bibnamefont
  {Qian}}, \bibinfo {author} {\bibfnamefont {H.}~\bibnamefont {Zeng}}, \bibinfo
  {author} {\bibfnamefont {W.}~\bibnamefont {Cheng}}, \bibinfo {author}
  {\bibfnamefont {Y.}~\bibnamefont {Liu}}, \bibinfo {author} {\bibfnamefont
  {T.}~\bibnamefont {Bikki}}, \ and\ \bibinfo {author} {\bibfnamefont
  {J.}~\bibnamefont {Pan}},\ }\href {\doibase 10.1016/j.cmpb.2024.108213}
  {\bibfield  {journal} {\bibinfo  {journal} {Computer Methods and Programs in
  Biomedicine}\ }\textbf {\bibinfo {volume} {251}},\ \bibinfo {pages} {108213}
  (\bibinfo {year} {2024})}\BibitemShut {NoStop}%
\bibitem [{\citenamefont {Gifford}\ \emph {et~al.}(2022)\citenamefont
  {Gifford}, \citenamefont {Dwivedi}, \citenamefont {Roig},\ and\ \citenamefont
  {Cichy}}]{giffordLargeRichEEG2022}%
  \BibitemOpen
  \bibfield  {author} {\bibinfo {author} {\bibfnamefont {A.~T.}\ \bibnamefont
  {Gifford}}, \bibinfo {author} {\bibfnamefont {K.}~\bibnamefont {Dwivedi}},
  \bibinfo {author} {\bibfnamefont {G.}~\bibnamefont {Roig}}, \ and\ \bibinfo
  {author} {\bibfnamefont {R.~M.}\ \bibnamefont {Cichy}},\ }\href {\doibase
  10.1016/j.neuroimage.2022.119754} {\bibfield  {journal} {\bibinfo  {journal}
  {NeuroImage}\ }\textbf {\bibinfo {volume} {264}},\ \bibinfo {pages} {119754}
  (\bibinfo {year} {2022})}\BibitemShut {NoStop}%
\bibitem [{\citenamefont {Rocco}\ \emph {et~al.}(2026)\citenamefont {Rocco},
  \citenamefont {Chalet}, \citenamefont {Fear}, \citenamefont {Pomante},
  \citenamefont {Graziano}, \citenamefont {Di~Censo}, \citenamefont {Carriero},
  \citenamefont {Delaire}, \citenamefont {Esposito}, \citenamefont {Perrucci},
  \citenamefont {Del~Gratta}, \citenamefont {Perpetuini}, \citenamefont
  {Wise},\ and\ \citenamefont {Chiarelli}}]{roccoComparisonContinuousWave2026}%
  \BibitemOpen
  \bibfield  {author} {\bibinfo {author} {\bibfnamefont {G.}~\bibnamefont
  {Rocco}}, \bibinfo {author} {\bibfnamefont {L.}~\bibnamefont {Chalet}},
  \bibinfo {author} {\bibfnamefont {E.~J.}\ \bibnamefont {Fear}}, \bibinfo
  {author} {\bibfnamefont {S.}~\bibnamefont {Pomante}}, \bibinfo {author}
  {\bibfnamefont {F.}~\bibnamefont {Graziano}}, \bibinfo {author}
  {\bibfnamefont {D.}~\bibnamefont {Di~Censo}}, \bibinfo {author}
  {\bibfnamefont {M.}~\bibnamefont {Carriero}}, \bibinfo {author}
  {\bibfnamefont {{\'E}.}~\bibnamefont {Delaire}}, \bibinfo {author}
  {\bibfnamefont {F.}~\bibnamefont {Esposito}}, \bibinfo {author}
  {\bibfnamefont {M.~G.}\ \bibnamefont {Perrucci}}, \bibinfo {author}
  {\bibfnamefont {C.}~\bibnamefont {Del~Gratta}}, \bibinfo {author}
  {\bibfnamefont {D.}~\bibnamefont {Perpetuini}}, \bibinfo {author}
  {\bibfnamefont {R.~G.}\ \bibnamefont {Wise}}, \ and\ \bibinfo {author}
  {\bibfnamefont {A.~M.}\ \bibnamefont {Chiarelli}},\ }\href {\doibase
  10.1016/j.neuroimage.2026.122290} {\bibfield  {journal} {\bibinfo  {journal}
  {NeuroImage}\ }\textbf {\bibinfo {volume} {342}},\ \bibinfo {pages} {122290}
  (\bibinfo {year} {2026})}\BibitemShut {NoStop}%
\bibitem [{\citenamefont {Naseer}\ and\ \citenamefont
  {Hong}(2015)}]{naseerFNIRSbasedBraincomputerInterfaces2015}%
  \BibitemOpen
  \bibfield  {author} {\bibinfo {author} {\bibfnamefont {N.}~\bibnamefont
  {Naseer}}\ and\ \bibinfo {author} {\bibfnamefont {K.-S.}\ \bibnamefont
  {Hong}},\ }\href {\doibase 10.3389/fnhum.2015.00003} {\bibfield  {journal}
  {\bibinfo  {journal} {Frontiers in Human Neuroscience}\ }\textbf {\bibinfo
  {volume} {9}} (\bibinfo {year} {2015}),\
  10.3389/fnhum.2015.00003}\BibitemShut {NoStop}%
\bibitem [{\citenamefont {Uchitel}\ \emph {et~al.}(2021)\citenamefont
  {Uchitel}, \citenamefont {Vidal-Rosas}, \citenamefont {Cooper},\ and\
  \citenamefont {Zhao}}]{uchitelWearableIntegrated2021}%
  \BibitemOpen
  \bibfield  {author} {\bibinfo {author} {\bibfnamefont {J.}~\bibnamefont
  {Uchitel}}, \bibinfo {author} {\bibfnamefont {E.~E.}\ \bibnamefont
  {Vidal-Rosas}}, \bibinfo {author} {\bibfnamefont {R.~J.}\ \bibnamefont
  {Cooper}}, \ and\ \bibinfo {author} {\bibfnamefont {H.}~\bibnamefont
  {Zhao}},\ }\href {\doibase 10.3390/s21186106} {\bibfield  {journal} {\bibinfo
   {journal} {Sensors}\ }\textbf {\bibinfo {volume} {21}},\ \bibinfo {pages}
  {6106} (\bibinfo {year} {2021})}\BibitemShut {NoStop}%
\bibitem [{\citenamefont {Eggebrecht}\ \emph {et~al.}(2014)\citenamefont
  {Eggebrecht}, \citenamefont {Ferradal}, \citenamefont
  {{Robichaux-Viehoever}}, \citenamefont {Hassanpour}, \citenamefont
  {Dehghani}, \citenamefont {Snyder}, \citenamefont {Hershey},\ and\
  \citenamefont {Culver}}]{eggebrechtMappingDistributedBrain2014}%
  \BibitemOpen
  \bibfield  {author} {\bibinfo {author} {\bibfnamefont {A.~T.}\ \bibnamefont
  {Eggebrecht}}, \bibinfo {author} {\bibfnamefont {S.~L.}\ \bibnamefont
  {Ferradal}}, \bibinfo {author} {\bibfnamefont {A.}~\bibnamefont
  {{Robichaux-Viehoever}}}, \bibinfo {author} {\bibfnamefont {M.~S.}\
  \bibnamefont {Hassanpour}}, \bibinfo {author} {\bibfnamefont
  {H.}~\bibnamefont {Dehghani}}, \bibinfo {author} {\bibfnamefont {A.~Z.}\
  \bibnamefont {Snyder}}, \bibinfo {author} {\bibfnamefont {T.}~\bibnamefont
  {Hershey}}, \ and\ \bibinfo {author} {\bibfnamefont {J.~P.}\ \bibnamefont
  {Culver}},\ }\href {\doibase 10.1038/nphoton.2014.107} {\bibfield  {journal}
  {\bibinfo  {journal} {Nature Photonics}\ }\textbf {\bibinfo {volume} {8}},\
  \bibinfo {pages} {448} (\bibinfo {year} {2014})}\BibitemShut {NoStop}%
\bibitem [{\citenamefont {Zeff}\ \emph {et~al.}(2007)\citenamefont {Zeff},
  \citenamefont {White}, \citenamefont {Dehghani}, \citenamefont {Schlaggar},\
  and\ \citenamefont {Culver}}]{zeffRetinotopicMapping2007}%
  \BibitemOpen
  \bibfield  {author} {\bibinfo {author} {\bibfnamefont {B.~W.}\ \bibnamefont
  {Zeff}}, \bibinfo {author} {\bibfnamefont {B.~R.}\ \bibnamefont {White}},
  \bibinfo {author} {\bibfnamefont {H.}~\bibnamefont {Dehghani}}, \bibinfo
  {author} {\bibfnamefont {B.~L.}\ \bibnamefont {Schlaggar}}, \ and\ \bibinfo
  {author} {\bibfnamefont {J.~P.}\ \bibnamefont {Culver}},\ }\href {\doibase
  10.1073/pnas.0611266104} {\bibfield  {journal} {\bibinfo  {journal}
  {Proceedings of the National Academy of Sciences}\ }\textbf {\bibinfo
  {volume} {104}},\ \bibinfo {pages} {12169} (\bibinfo {year}
  {2007})}\BibitemShut {NoStop}%
\bibitem [{\citenamefont {Tripathy}\ \emph {et~al.}(2021)\citenamefont
  {Tripathy}, \citenamefont {Markow}, \citenamefont {Fishell}, \citenamefont
  {Sherafati}, \citenamefont {Burns-Yocum}, \citenamefont {Schroeder},
  \citenamefont {Svoboda}, \citenamefont {Eggebrecht}, \citenamefont
  {Anastasio}, \citenamefont {Schlaggar},\ and\ \citenamefont
  {Culver}}]{tripathyDecodingVisualInformation2021}%
  \BibitemOpen
  \bibfield  {author} {\bibinfo {author} {\bibfnamefont {K.}~\bibnamefont
  {Tripathy}}, \bibinfo {author} {\bibfnamefont {Z.~E.}\ \bibnamefont
  {Markow}}, \bibinfo {author} {\bibfnamefont {A.~K.}\ \bibnamefont {Fishell}},
  \bibinfo {author} {\bibfnamefont {A.}~\bibnamefont {Sherafati}}, \bibinfo
  {author} {\bibfnamefont {T.~M.}\ \bibnamefont {Burns-Yocum}}, \bibinfo
  {author} {\bibfnamefont {M.~L.}\ \bibnamefont {Schroeder}}, \bibinfo {author}
  {\bibfnamefont {A.~M.}\ \bibnamefont {Svoboda}}, \bibinfo {author}
  {\bibfnamefont {A.~T.}\ \bibnamefont {Eggebrecht}}, \bibinfo {author}
  {\bibfnamefont {M.~A.}\ \bibnamefont {Anastasio}}, \bibinfo {author}
  {\bibfnamefont {B.~L.}\ \bibnamefont {Schlaggar}}, \ and\ \bibinfo {author}
  {\bibfnamefont {J.~P.}\ \bibnamefont {Culver}},\ }\href {\doibase
  10.1016/j.neuroimage.2020.117516} {\bibfield  {journal} {\bibinfo  {journal}
  {NeuroImage}\ }\textbf {\bibinfo {volume} {226}},\ \bibinfo {pages} {117516}
  (\bibinfo {year} {2021})}\BibitemShut {NoStop}%
\bibitem [{\citenamefont {Markow}\ \emph {et~al.}(2023)\citenamefont {Markow},
  \citenamefont {Tripathy}, \citenamefont {Svoboda}, \citenamefont {Schroeder},
  \citenamefont {Rafferty}, \citenamefont {Richter}, \citenamefont
  {Eggebrecht}, \citenamefont {Anastasio}, \citenamefont {Chevillet},
  \citenamefont {Mugler}, \citenamefont {Naufel},\ and\ \citenamefont
  {Culver}}]{markowIdentifyingNaturalistic2023}%
  \BibitemOpen
  \bibfield  {author} {\bibinfo {author} {\bibfnamefont {Z.~E.}\ \bibnamefont
  {Markow}}, \bibinfo {author} {\bibfnamefont {K.}~\bibnamefont {Tripathy}},
  \bibinfo {author} {\bibfnamefont {A.~M.}\ \bibnamefont {Svoboda}}, \bibinfo
  {author} {\bibfnamefont {M.~L.}\ \bibnamefont {Schroeder}}, \bibinfo {author}
  {\bibfnamefont {S.~M.}\ \bibnamefont {Rafferty}}, \bibinfo {author}
  {\bibfnamefont {E.~J.}\ \bibnamefont {Richter}}, \bibinfo {author}
  {\bibfnamefont {A.~T.}\ \bibnamefont {Eggebrecht}}, \bibinfo {author}
  {\bibfnamefont {M.~A.}\ \bibnamefont {Anastasio}}, \bibinfo {author}
  {\bibfnamefont {M.~A.}\ \bibnamefont {Chevillet}}, \bibinfo {author}
  {\bibfnamefont {E.~M.}\ \bibnamefont {Mugler}}, \bibinfo {author}
  {\bibfnamefont {S.~N.}\ \bibnamefont {Naufel}}, \ and\ \bibinfo {author}
  {\bibfnamefont {J.~P.}\ \bibnamefont {Culver}},\ }\href {\doibase
  10.1101/2023.11.27.566650} {\bibfield  {journal} {\bibinfo  {journal}
  {bioRxiv}\ } (\bibinfo {year} {2023}),\ 10.1101/2023.11.27.566650},\ \bibinfo
  {note} {preprint}\BibitemShut {NoStop}%
\bibitem [{\citenamefont {Tripathy}\ \emph {et~al.}(2025)\citenamefont
  {Tripathy}, \citenamefont {Markow}, \citenamefont {Fogarty}, \citenamefont
  {Schroeder}, \citenamefont {Svoboda}, \citenamefont {Eggebrecht},
  \citenamefont {Schlaggar}, \citenamefont {Trobaugh},\ and\ \citenamefont
  {Culver}}]{tripathyMultisensoryNaturalisticDecoding2025}%
  \BibitemOpen
  \bibfield  {author} {\bibinfo {author} {\bibfnamefont {K.}~\bibnamefont
  {Tripathy}}, \bibinfo {author} {\bibfnamefont {Z.~E.}\ \bibnamefont
  {Markow}}, \bibinfo {author} {\bibfnamefont {M.}~\bibnamefont {Fogarty}},
  \bibinfo {author} {\bibfnamefont {M.~L.}\ \bibnamefont {Schroeder}}, \bibinfo
  {author} {\bibfnamefont {A.~M.}\ \bibnamefont {Svoboda}}, \bibinfo {author}
  {\bibfnamefont {A.~T.}\ \bibnamefont {Eggebrecht}}, \bibinfo {author}
  {\bibfnamefont {B.~L.}\ \bibnamefont {Schlaggar}}, \bibinfo {author}
  {\bibfnamefont {J.~W.}\ \bibnamefont {Trobaugh}}, \ and\ \bibinfo {author}
  {\bibfnamefont {J.~P.}\ \bibnamefont {Culver}},\ }\href {\doibase
  10.1117/1.NPh.12.1.015002} {\bibfield  {journal} {\bibinfo  {journal}
  {Neurophotonics}\ }\textbf {\bibinfo {volume} {12}},\ \bibinfo {pages}
  {015002} (\bibinfo {year} {2025})}\BibitemShut {NoStop}%
\bibitem [{\citenamefont {Kolisnyk}\ \emph {et~al.}(2024)\citenamefont
  {Kolisnyk}, \citenamefont {Novi}, \citenamefont {Abdalmalak}, \citenamefont
  {Moulavi~Ardakani}, \citenamefont {Kazazian}, \citenamefont {Laforge},
  \citenamefont {Debicki},\ and\ \citenamefont
  {Owen}}]{kolisnykAssessingConsistency2024}%
  \BibitemOpen
  \bibfield  {author} {\bibinfo {author} {\bibfnamefont {M.}~\bibnamefont
  {Kolisnyk}}, \bibinfo {author} {\bibfnamefont {S.}~\bibnamefont {Novi}},
  \bibinfo {author} {\bibfnamefont {A.}~\bibnamefont {Abdalmalak}}, \bibinfo
  {author} {\bibfnamefont {R.}~\bibnamefont {Moulavi~Ardakani}}, \bibinfo
  {author} {\bibfnamefont {K.}~\bibnamefont {Kazazian}}, \bibinfo {author}
  {\bibfnamefont {G.}~\bibnamefont {Laforge}}, \bibinfo {author} {\bibfnamefont
  {D.~B.}\ \bibnamefont {Debicki}}, \ and\ \bibinfo {author} {\bibfnamefont
  {A.~M.}\ \bibnamefont {Owen}},\ }\href {\doibase 10.1162/imag_a_00331}
  {\bibfield  {journal} {\bibinfo  {journal} {Imaging Neuroscience}\ }\textbf
  {\bibinfo {volume} {2}},\ \bibinfo {pages} {imag–2–00331} (\bibinfo
  {year} {2024})}\BibitemShut {NoStop}%
\bibitem [{\citenamefont {Hosseini}\ \emph {et~al.}(2011)\citenamefont
  {Hosseini}, \citenamefont {Mano}, \citenamefont {Rostami}, \citenamefont
  {Takahashi}, \citenamefont {Sugiura},\ and\ \citenamefont
  {Kawashima}}]{hosseiniDecodingWhatOne2011}%
  \BibitemOpen
  \bibfield  {author} {\bibinfo {author} {\bibfnamefont {S.~M.~H.}\
  \bibnamefont {Hosseini}}, \bibinfo {author} {\bibfnamefont {Y.}~\bibnamefont
  {Mano}}, \bibinfo {author} {\bibfnamefont {M.}~\bibnamefont {Rostami}},
  \bibinfo {author} {\bibfnamefont {M.}~\bibnamefont {Takahashi}}, \bibinfo
  {author} {\bibfnamefont {M.}~\bibnamefont {Sugiura}}, \ and\ \bibinfo
  {author} {\bibfnamefont {R.}~\bibnamefont {Kawashima}},\ }\href {\doibase
  10.1097/WNR.0b013e3283451f8f} {\bibfield  {journal} {\bibinfo  {journal}
  {NeuroReport}\ }\textbf {\bibinfo {volume} {22}},\ \bibinfo {pages} {269}
  (\bibinfo {year} {2011})}\BibitemShut {NoStop}%
\bibitem [{\citenamefont {Ryb{\'a}\v{r}}\ \emph {et~al.}(2021)\citenamefont
  {Ryb{\'a}\v{r}}, \citenamefont {Poli},\ and\ \citenamefont
  {Daly}}]{rybarDecodingSemanticCategories2021}%
  \BibitemOpen
  \bibfield  {author} {\bibinfo {author} {\bibfnamefont {M.}~\bibnamefont
  {Ryb{\'a}\v{r}}}, \bibinfo {author} {\bibfnamefont {R.}~\bibnamefont {Poli}},
  \ and\ \bibinfo {author} {\bibfnamefont {I.}~\bibnamefont {Daly}},\ }\href
  {\doibase 10.1088/1741-2552/abf2e5} {\bibfield  {journal} {\bibinfo
  {journal} {Journal of Neural Engineering}\ }\textbf {\bibinfo {volume}
  {18}},\ \bibinfo {pages} {046035} (\bibinfo {year} {2021})}\BibitemShut
  {NoStop}%
\bibitem [{\citenamefont {Cao}\ \emph {et~al.}(2021)\citenamefont {Cao},
  \citenamefont {Huang}, \citenamefont {Zhang}, \citenamefont {Jiang},\ and\
  \citenamefont {Chen}}]{caoBrainDecodingUsing2021}%
  \BibitemOpen
  \bibfield  {author} {\bibinfo {author} {\bibfnamefont {L.}~\bibnamefont
  {Cao}}, \bibinfo {author} {\bibfnamefont {D.}~\bibnamefont {Huang}}, \bibinfo
  {author} {\bibfnamefont {Y.}~\bibnamefont {Zhang}}, \bibinfo {author}
  {\bibfnamefont {X.}~\bibnamefont {Jiang}}, \ and\ \bibinfo {author}
  {\bibfnamefont {Y.}~\bibnamefont {Chen}},\ }\href {\doibase
  10.1609/aaai.v35i14.17493} {\bibfield  {journal} {\bibinfo  {journal}
  {Proceedings of the AAAI Conference on Artificial Intelligence}\ }\textbf
  {\bibinfo {volume} {35}},\ \bibinfo {pages} {12602} (\bibinfo {year}
  {2021})}\BibitemShut {NoStop}%
\bibitem [{\citenamefont {Chai}\ \emph {et~al.}(2024)\citenamefont {Chai},
  \citenamefont {Zhang}, \citenamefont {Zhang}, \citenamefont {Wu},
  \citenamefont {Chen}, \citenamefont {Li}, \citenamefont {Xie}, \citenamefont
  {Shi}, \citenamefont {Liang}, \citenamefont {Zhu},\ and\ \citenamefont
  {Dong}}]{chaiFeasibilityStudyFunctional2024}%
  \BibitemOpen
  \bibfield  {author} {\bibinfo {author} {\bibfnamefont {W.}~\bibnamefont
  {Chai}}, \bibinfo {author} {\bibfnamefont {P.}~\bibnamefont {Zhang}},
  \bibinfo {author} {\bibfnamefont {X.}~\bibnamefont {Zhang}}, \bibinfo
  {author} {\bibfnamefont {J.}~\bibnamefont {Wu}}, \bibinfo {author}
  {\bibfnamefont {C.}~\bibnamefont {Chen}}, \bibinfo {author} {\bibfnamefont
  {F.}~\bibnamefont {Li}}, \bibinfo {author} {\bibfnamefont {X.}~\bibnamefont
  {Xie}}, \bibinfo {author} {\bibfnamefont {G.}~\bibnamefont {Shi}}, \bibinfo
  {author} {\bibfnamefont {J.}~\bibnamefont {Liang}}, \bibinfo {author}
  {\bibfnamefont {C.}~\bibnamefont {Zhu}}, \ and\ \bibinfo {author}
  {\bibfnamefont {M.}~\bibnamefont {Dong}},\ }\href {\doibase
  10.1117/1.NPh.11.1.015002} {\bibfield  {journal} {\bibinfo  {journal}
  {Neurophotonics}\ }\textbf {\bibinfo {volume} {11}},\ \bibinfo {pages}
  {015002} (\bibinfo {year} {2024})}\BibitemShut {NoStop}%
\bibitem [{\citenamefont {Tachtsidis}\ and\ \citenamefont
  {Scholkmann}(2016)}]{tachtsidisFalsePositives2016}%
  \BibitemOpen
  \bibfield  {author} {\bibinfo {author} {\bibfnamefont {I.}~\bibnamefont
  {Tachtsidis}}\ and\ \bibinfo {author} {\bibfnamefont {F.}~\bibnamefont
  {Scholkmann}},\ }\href {\doibase 10.1117/1.NPh.3.3.031405} {\bibfield
  {journal} {\bibinfo  {journal} {Neurophotonics}\ }\textbf {\bibinfo {volume}
  {3}},\ \bibinfo {pages} {031405} (\bibinfo {year} {2016})}\BibitemShut
  {NoStop}%
\bibitem [{\citenamefont {Lin}\ \emph {et~al.}(2014)\citenamefont {Lin},
  \citenamefont {Maire}, \citenamefont {Belongie}, \citenamefont {Hays},
  \citenamefont {Perona}, \citenamefont {Ramanan}, \citenamefont {Doll{\'a}r},\
  and\ \citenamefont {Zitnick}}]{linMicrosoftCOCO2014}%
  \BibitemOpen
  \bibfield  {author} {\bibinfo {author} {\bibfnamefont {T.-Y.}\ \bibnamefont
  {Lin}}, \bibinfo {author} {\bibfnamefont {M.}~\bibnamefont {Maire}}, \bibinfo
  {author} {\bibfnamefont {S.}~\bibnamefont {Belongie}}, \bibinfo {author}
  {\bibfnamefont {J.}~\bibnamefont {Hays}}, \bibinfo {author} {\bibfnamefont
  {P.}~\bibnamefont {Perona}}, \bibinfo {author} {\bibfnamefont
  {D.}~\bibnamefont {Ramanan}}, \bibinfo {author} {\bibfnamefont
  {P.}~\bibnamefont {Doll{\'a}r}}, \ and\ \bibinfo {author} {\bibfnamefont
  {C.~L.}\ \bibnamefont {Zitnick}},\ }in\ \href {\doibase
  10.1007/978-3-319-10602-1_48} {\emph {\bibinfo {booktitle} {Computer Vision
  -- {ECCV} 2014}}},\ \bibinfo {series and number} {Lecture Notes in Computer
  Science}\ (\bibinfo  {publisher} {Springer},\ \bibinfo {year} {2014})\ pp.\
  \bibinfo {pages} {740--755}\BibitemShut {NoStop}%
\bibitem [{\citenamefont {{NVIDIA Holoscan Team}}\ and\ \citenamefont {{Kernel
  Team}}(2026)}]{holohubKernelFlowBCI2026}%
  \BibitemOpen
  \bibfield  {author} {\bibinfo {author} {\bibnamefont {{NVIDIA Holoscan
  Team}}}\ and\ \bibinfo {author} {\bibnamefont {{Kernel Team}}},\ }\href
  {https://nvidia-holoscan.github.io/holohub/applications/bci_visualization/}
  {\enquote {\bibinfo {title} {Kernel {Flow} {BCI} real-time reconstruction and
  visualization},}\ }\bibinfo {howpublished} {HoloHub application
  \texttt{bci\_visualization}, version 1.0.0} (\bibinfo {year} {2026}),\
  \bibinfo {note} {accessed 9 October 2026}\BibitemShut {NoStop}%
\bibitem [{\citenamefont {Varoquaux}\ \emph {et~al.}(2017)\citenamefont
  {Varoquaux}, \citenamefont {Raamana}, \citenamefont {Engemann}, \citenamefont
  {Hoyos-Idrobo}, \citenamefont {Schwartz},\ and\ \citenamefont
  {Thirion}}]{varoquauxAssessingTuning2017}%
  \BibitemOpen
  \bibfield  {author} {\bibinfo {author} {\bibfnamefont {G.}~\bibnamefont
  {Varoquaux}}, \bibinfo {author} {\bibfnamefont {P.~R.}\ \bibnamefont
  {Raamana}}, \bibinfo {author} {\bibfnamefont {D.~A.}\ \bibnamefont
  {Engemann}}, \bibinfo {author} {\bibfnamefont {A.}~\bibnamefont
  {Hoyos-Idrobo}}, \bibinfo {author} {\bibfnamefont {Y.}~\bibnamefont
  {Schwartz}}, \ and\ \bibinfo {author} {\bibfnamefont {B.}~\bibnamefont
  {Thirion}},\ }\href {\doibase 10.1016/j.neuroimage.2016.10.038} {\bibfield
  {journal} {\bibinfo  {journal} {NeuroImage}\ }\textbf {\bibinfo {volume}
  {145}},\ \bibinfo {pages} {166} (\bibinfo {year} {2017})}\BibitemShut
  {NoStop}%
\bibitem [{\citenamefont {Little}\ \emph {et~al.}(2017)\citenamefont {Little},
  \citenamefont {Varoquaux}, \citenamefont {Saeb}, \citenamefont {Lonini},
  \citenamefont {Jayaraman}, \citenamefont {Mohr},\ and\ \citenamefont
  {Kording}}]{littleUsingUnderstanding2017}%
  \BibitemOpen
  \bibfield  {author} {\bibinfo {author} {\bibfnamefont {M.~A.}\ \bibnamefont
  {Little}}, \bibinfo {author} {\bibfnamefont {G.}~\bibnamefont {Varoquaux}},
  \bibinfo {author} {\bibfnamefont {S.}~\bibnamefont {Saeb}}, \bibinfo {author}
  {\bibfnamefont {L.}~\bibnamefont {Lonini}}, \bibinfo {author} {\bibfnamefont
  {A.}~\bibnamefont {Jayaraman}}, \bibinfo {author} {\bibfnamefont {D.~C.}\
  \bibnamefont {Mohr}}, \ and\ \bibinfo {author} {\bibfnamefont {K.~P.}\
  \bibnamefont {Kording}},\ }\href {\doibase 10.1093/gigascience/gix020}
  {\bibfield  {journal} {\bibinfo  {journal} {GigaScience}\ }\textbf {\bibinfo
  {volume} {6}},\ \bibinfo {pages} {gix020} (\bibinfo {year}
  {2017})}\BibitemShut {NoStop}%
\bibitem [{\citenamefont {Varma}\ and\ \citenamefont
  {Simon}(2006)}]{varmaBiasError2006}%
  \BibitemOpen
  \bibfield  {author} {\bibinfo {author} {\bibfnamefont {S.}~\bibnamefont
  {Varma}}\ and\ \bibinfo {author} {\bibfnamefont {R.}~\bibnamefont {Simon}},\
  }\href {\doibase 10.1186/1471-2105-7-91} {\bibfield  {journal} {\bibinfo
  {journal} {BMC Bioinformatics}\ }\textbf {\bibinfo {volume} {7}},\ \bibinfo
  {pages} {91} (\bibinfo {year} {2006})}\BibitemShut {NoStop}%
\bibitem [{\citenamefont {Snoek}\ \emph {et~al.}(2019)\citenamefont {Snoek},
  \citenamefont {Mileti{\'c}},\ and\ \citenamefont
  {Scholte}}]{snoekControlConfounds2019}%
  \BibitemOpen
  \bibfield  {author} {\bibinfo {author} {\bibfnamefont {L.}~\bibnamefont
  {Snoek}}, \bibinfo {author} {\bibfnamefont {S.}~\bibnamefont {Mileti{\'c}}},
  \ and\ \bibinfo {author} {\bibfnamefont {H.~S.}\ \bibnamefont {Scholte}},\
  }\href {\doibase 10.1016/j.neuroimage.2018.09.074} {\bibfield  {journal}
  {\bibinfo  {journal} {NeuroImage}\ }\textbf {\bibinfo {volume} {184}},\
  \bibinfo {pages} {741} (\bibinfo {year} {2019})}\BibitemShut {NoStop}%
\bibitem [{\citenamefont {Li}\ \emph {et~al.}(2021)\citenamefont {Li},
  \citenamefont {Johansen}, \citenamefont {Ahmed}, \citenamefont {Ilyevsky},
  \citenamefont {Wilbur}, \citenamefont {Bharadwaj},\ and\ \citenamefont
  {Siskind}}]{liPerilsBlockDesign2021}%
  \BibitemOpen
  \bibfield  {author} {\bibinfo {author} {\bibfnamefont {R.}~\bibnamefont
  {Li}}, \bibinfo {author} {\bibfnamefont {J.~S.}\ \bibnamefont {Johansen}},
  \bibinfo {author} {\bibfnamefont {H.}~\bibnamefont {Ahmed}}, \bibinfo
  {author} {\bibfnamefont {T.~V.}\ \bibnamefont {Ilyevsky}}, \bibinfo {author}
  {\bibfnamefont {R.~B.}\ \bibnamefont {Wilbur}}, \bibinfo {author}
  {\bibfnamefont {H.~M.}\ \bibnamefont {Bharadwaj}}, \ and\ \bibinfo {author}
  {\bibfnamefont {J.~M.}\ \bibnamefont {Siskind}},\ }\href {\doibase
  10.1109/TPAMI.2020.2973153} {\bibfield  {journal} {\bibinfo  {journal} {IEEE
  Transactions on Pattern Analysis and Machine Intelligence}\ }\textbf
  {\bibinfo {volume} {43}},\ \bibinfo {pages} {316} (\bibinfo {year}
  {2021})}\BibitemShut {NoStop}%
\bibitem [{\citenamefont {Mumford}\ \emph {et~al.}(2014)\citenamefont
  {Mumford}, \citenamefont {Davis},\ and\ \citenamefont
  {Poldrack}}]{mumfordImpactStudyDesign2014}%
  \BibitemOpen
  \bibfield  {author} {\bibinfo {author} {\bibfnamefont {J.~A.}\ \bibnamefont
  {Mumford}}, \bibinfo {author} {\bibfnamefont {T.}~\bibnamefont {Davis}}, \
  and\ \bibinfo {author} {\bibfnamefont {R.~A.}\ \bibnamefont {Poldrack}},\
  }\href {\doibase 10.1016/j.neuroimage.2014.09.026} {\bibfield  {journal}
  {\bibinfo  {journal} {NeuroImage}\ }\textbf {\bibinfo {volume} {103}},\
  \bibinfo {pages} {130} (\bibinfo {year} {2014})}\BibitemShut {NoStop}%
\bibitem [{\citenamefont {Ban}\ \emph {et~al.}(2022)\citenamefont {Ban},
  \citenamefont {Barrett}, \citenamefont {Borisevich}, \citenamefont
  {Chaturvedi}, \citenamefont {Dahle}, \citenamefont {Dehghani}, \citenamefont
  {Dubois}, \citenamefont {Field}, \citenamefont {Gopalakrishnan},
  \citenamefont {Gundran}, \citenamefont {Henninger}, \citenamefont {Ho},
  \citenamefont {Hughes}, \citenamefont {Jin}, \citenamefont {{Kates-Harbeck}},
  \citenamefont {Landy}, \citenamefont {Leggiero}, \citenamefont {Lerner},
  \citenamefont {Aghajan}, \citenamefont {Moon}, \citenamefont {Olvera},
  \citenamefont {Park}, \citenamefont {Patel}, \citenamefont {Perdue},
  \citenamefont {Siepser}, \citenamefont {Sorgenfrei}, \citenamefont {Sun},
  \citenamefont {Szczepanski}, \citenamefont {Zhang},\ and\ \citenamefont
  {Zhu}}]{banKernelFlowHigh2022}%
  \BibitemOpen
  \bibfield  {author} {\bibinfo {author} {\bibfnamefont {H.~Y.}\ \bibnamefont
  {Ban}}, \bibinfo {author} {\bibfnamefont {G.~M.}\ \bibnamefont {Barrett}},
  \bibinfo {author} {\bibfnamefont {A.}~\bibnamefont {Borisevich}}, \bibinfo
  {author} {\bibfnamefont {A.}~\bibnamefont {Chaturvedi}}, \bibinfo {author}
  {\bibfnamefont {J.~L.}\ \bibnamefont {Dahle}}, \bibinfo {author}
  {\bibfnamefont {H.}~\bibnamefont {Dehghani}}, \bibinfo {author}
  {\bibfnamefont {J.}~\bibnamefont {Dubois}}, \bibinfo {author} {\bibfnamefont
  {R.~M.}\ \bibnamefont {Field}}, \bibinfo {author} {\bibfnamefont
  {V.}~\bibnamefont {Gopalakrishnan}}, \bibinfo {author} {\bibfnamefont
  {A.}~\bibnamefont {Gundran}}, \bibinfo {author} {\bibfnamefont
  {M.}~\bibnamefont {Henninger}}, \bibinfo {author} {\bibfnamefont {W.~C.}\
  \bibnamefont {Ho}}, \bibinfo {author} {\bibfnamefont {H.~D.}\ \bibnamefont
  {Hughes}}, \bibinfo {author} {\bibfnamefont {R.}~\bibnamefont {Jin}},
  \bibinfo {author} {\bibfnamefont {J.}~\bibnamefont {{Kates-Harbeck}}},
  \bibinfo {author} {\bibfnamefont {T.}~\bibnamefont {Landy}}, \bibinfo
  {author} {\bibfnamefont {M.}~\bibnamefont {Leggiero}}, \bibinfo {author}
  {\bibfnamefont {G.}~\bibnamefont {Lerner}}, \bibinfo {author} {\bibfnamefont
  {Z.~M.}\ \bibnamefont {Aghajan}}, \bibinfo {author} {\bibfnamefont
  {M.}~\bibnamefont {Moon}}, \bibinfo {author} {\bibfnamefont {I.}~\bibnamefont
  {Olvera}}, \bibinfo {author} {\bibfnamefont {S.}~\bibnamefont {Park}},
  \bibinfo {author} {\bibfnamefont {M.~J.}\ \bibnamefont {Patel}}, \bibinfo
  {author} {\bibfnamefont {K.~L.}\ \bibnamefont {Perdue}}, \bibinfo {author}
  {\bibfnamefont {B.}~\bibnamefont {Siepser}}, \bibinfo {author} {\bibfnamefont
  {S.}~\bibnamefont {Sorgenfrei}}, \bibinfo {author} {\bibfnamefont
  {N.}~\bibnamefont {Sun}}, \bibinfo {author} {\bibfnamefont {V.}~\bibnamefont
  {Szczepanski}}, \bibinfo {author} {\bibfnamefont {M.}~\bibnamefont {Zhang}},
  \ and\ \bibinfo {author} {\bibfnamefont {Z.}~\bibnamefont {Zhu}},\ }\href
  {\doibase 10.1117/1.JBO.27.7.074710} {\bibfield  {journal} {\bibinfo
  {journal} {Journal of Biomedical Optics}\ }\textbf {\bibinfo {volume} {27}},\
  \bibinfo {pages} {074710} (\bibinfo {year} {2022})}\BibitemShut {NoStop}%
\bibitem [{\citenamefont {Dubois}\ \emph {et~al.}(2024)\citenamefont {Dubois},
  \citenamefont {Field}, \citenamefont {Jawhar}, \citenamefont {Koch},
  \citenamefont {Aghajan}, \citenamefont {Miller}, \citenamefont {Perdue},\
  and\ \citenamefont {Taylor}}]{duboisReliabilityBrain2024}%
  \BibitemOpen
  \bibfield  {author} {\bibinfo {author} {\bibfnamefont {J.}~\bibnamefont
  {Dubois}}, \bibinfo {author} {\bibfnamefont {R.~M.}\ \bibnamefont {Field}},
  \bibinfo {author} {\bibfnamefont {S.}~\bibnamefont {Jawhar}}, \bibinfo
  {author} {\bibfnamefont {E.~M.}\ \bibnamefont {Koch}}, \bibinfo {author}
  {\bibfnamefont {Z.~M.}\ \bibnamefont {Aghajan}}, \bibinfo {author}
  {\bibfnamefont {N.}~\bibnamefont {Miller}}, \bibinfo {author} {\bibfnamefont
  {K.~L.}\ \bibnamefont {Perdue}}, \ and\ \bibinfo {author} {\bibfnamefont
  {M.}~\bibnamefont {Taylor}},\ }\href {\doibase 10.1038/s41598-024-68555-9}
  {\bibfield  {journal} {\bibinfo  {journal} {Scientific Reports}\ }\textbf
  {\bibinfo {volume} {14}},\ \bibinfo {pages} {17500} (\bibinfo {year}
  {2024})}\BibitemShut {NoStop}%
\bibitem [{\citenamefont {Shinkareva}\ \emph {et~al.}(2008)\citenamefont
  {Shinkareva}, \citenamefont {Mason}, \citenamefont {Malave}, \citenamefont
  {Wang}, \citenamefont {Mitchell},\ and\ \citenamefont
  {Just}}]{shinkarevaUsingFMRIBrain2008}%
  \BibitemOpen
  \bibfield  {author} {\bibinfo {author} {\bibfnamefont {S.~V.}\ \bibnamefont
  {Shinkareva}}, \bibinfo {author} {\bibfnamefont {R.~A.}\ \bibnamefont
  {Mason}}, \bibinfo {author} {\bibfnamefont {V.~L.}\ \bibnamefont {Malave}},
  \bibinfo {author} {\bibfnamefont {W.}~\bibnamefont {Wang}}, \bibinfo {author}
  {\bibfnamefont {T.~M.}\ \bibnamefont {Mitchell}}, \ and\ \bibinfo {author}
  {\bibfnamefont {M.~A.}\ \bibnamefont {Just}},\ }\href {\doibase
  10.1371/journal.pone.0001394} {\bibfield  {journal} {\bibinfo  {journal}
  {PLoS ONE}\ }\textbf {\bibinfo {volume} {3}},\ \bibinfo {pages} {e1394}
  (\bibinfo {year} {2008})}\BibitemShut {NoStop}%
\bibitem [{\citenamefont {Haxby}\ \emph {et~al.}(2011)\citenamefont {Haxby},
  \citenamefont {Guntupalli}, \citenamefont {Connolly}, \citenamefont
  {Halchenko}, \citenamefont {Conroy}, \citenamefont {Gobbini}, \citenamefont
  {Hanke},\ and\ \citenamefont {Ramadge}}]{haxbyCommonHighDimensional2011}%
  \BibitemOpen
  \bibfield  {author} {\bibinfo {author} {\bibfnamefont {J.~V.}\ \bibnamefont
  {Haxby}}, \bibinfo {author} {\bibfnamefont {J.~S.}\ \bibnamefont
  {Guntupalli}}, \bibinfo {author} {\bibfnamefont {A.~C.}\ \bibnamefont
  {Connolly}}, \bibinfo {author} {\bibfnamefont {Y.~O.}\ \bibnamefont
  {Halchenko}}, \bibinfo {author} {\bibfnamefont {B.~R.}\ \bibnamefont
  {Conroy}}, \bibinfo {author} {\bibfnamefont {M.~I.}\ \bibnamefont {Gobbini}},
  \bibinfo {author} {\bibfnamefont {M.}~\bibnamefont {Hanke}}, \ and\ \bibinfo
  {author} {\bibfnamefont {P.~J.}\ \bibnamefont {Ramadge}},\ }\href {\doibase
  10.1016/j.neuron.2011.08.026} {\bibfield  {journal} {\bibinfo  {journal}
  {Neuron}\ }\textbf {\bibinfo {volume} {72}},\ \bibinfo {pages} {404}
  (\bibinfo {year} {2011})}\BibitemShut {NoStop}%
\bibitem [{\citenamefont {Gagnon}\ \emph {et~al.}(2012)\citenamefont {Gagnon},
  \citenamefont {Cooper}, \citenamefont {Y{\"u}cel}, \citenamefont {Perdue},
  \citenamefont {Greve},\ and\ \citenamefont
  {Boas}}]{gagnonShortSeparation2012}%
  \BibitemOpen
  \bibfield  {author} {\bibinfo {author} {\bibfnamefont {L.}~\bibnamefont
  {Gagnon}}, \bibinfo {author} {\bibfnamefont {R.~J.}\ \bibnamefont {Cooper}},
  \bibinfo {author} {\bibfnamefont {M.~A.}\ \bibnamefont {Y{\"u}cel}}, \bibinfo
  {author} {\bibfnamefont {K.~L.}\ \bibnamefont {Perdue}}, \bibinfo {author}
  {\bibfnamefont {D.~N.}\ \bibnamefont {Greve}}, \ and\ \bibinfo {author}
  {\bibfnamefont {D.~A.}\ \bibnamefont {Boas}},\ }\href {\doibase
  10.1016/j.neuroimage.2011.08.095} {\bibfield  {journal} {\bibinfo  {journal}
  {NeuroImage}\ }\textbf {\bibinfo {volume} {59}},\ \bibinfo {pages} {2518}
  (\bibinfo {year} {2012})}\BibitemShut {NoStop}%
\bibitem [{\citenamefont {M{\"u}ller}\ \emph {et~al.}(2003)\citenamefont
  {M{\"u}ller}, \citenamefont {Anderson},\ and\ \citenamefont
  {Birch}}]{mullerLinearNonlinearMethods2003}%
  \BibitemOpen
  \bibfield  {author} {\bibinfo {author} {\bibfnamefont {K.-R.}\ \bibnamefont
  {M{\"u}ller}}, \bibinfo {author} {\bibfnamefont {C.~W.}\ \bibnamefont
  {Anderson}}, \ and\ \bibinfo {author} {\bibfnamefont {G.~E.}\ \bibnamefont
  {Birch}},\ }\href {\doibase 10.1109/TNSRE.2003.814484} {\bibfield  {journal}
  {\bibinfo  {journal} {IEEE Transactions on Neural Systems and Rehabilitation
  Engineering}\ }\textbf {\bibinfo {volume} {11}},\ \bibinfo {pages} {165}
  (\bibinfo {year} {2003})}\BibitemShut {NoStop}%
\bibitem [{\citenamefont {Schulz}\ and\ \citenamefont
  {Ritter}(2026)}]{schulzMeasurementNoiseLimits2026}%
  \BibitemOpen
  \bibfield  {author} {\bibinfo {author} {\bibfnamefont {M.-A.}\ \bibnamefont
  {Schulz}}\ and\ \bibinfo {author} {\bibfnamefont {K.}~\bibnamefont
  {Ritter}},\ }\href@noop {} {\bibfield  {journal} {\bibinfo  {journal}
  {arXiv:2606.18420}\ } (\bibinfo {year} {2026})}\BibitemShut {NoStop}%
\bibitem [{\citenamefont {St-Laurent}\ \emph {et~al.}(2026)\citenamefont
  {St-Laurent}, \citenamefont {Pinsard}, \citenamefont {Contier}, \citenamefont
  {DuPre}, \citenamefont {Seeliger}, \citenamefont {Borghesani}, \citenamefont
  {Boyle}, \citenamefont {Bellec},\ and\ \citenamefont
  {Hebart}}]{stlaurentCNeuroModTHINGS2026}%
  \BibitemOpen
  \bibfield  {author} {\bibinfo {author} {\bibfnamefont {M.}~\bibnamefont
  {St-Laurent}}, \bibinfo {author} {\bibfnamefont {B.}~\bibnamefont {Pinsard}},
  \bibinfo {author} {\bibfnamefont {O.}~\bibnamefont {Contier}}, \bibinfo
  {author} {\bibfnamefont {E.}~\bibnamefont {DuPre}}, \bibinfo {author}
  {\bibfnamefont {K.}~\bibnamefont {Seeliger}}, \bibinfo {author}
  {\bibfnamefont {V.}~\bibnamefont {Borghesani}}, \bibinfo {author}
  {\bibfnamefont {J.~A.}\ \bibnamefont {Boyle}}, \bibinfo {author}
  {\bibfnamefont {L.}~\bibnamefont {Bellec}}, \ and\ \bibinfo {author}
  {\bibfnamefont {M.~N.}\ \bibnamefont {Hebart}},\ }\href {\doibase
  10.1038/s41597-026-06591-y} {\bibfield  {journal} {\bibinfo  {journal}
  {Scientific Data}\ }\textbf {\bibinfo {volume} {13}},\ \bibinfo {pages} {141}
  (\bibinfo {year} {2026})}\BibitemShut {NoStop}%
\bibitem [{\citenamefont {d'Ascoli}\ \emph {et~al.}(2026)\citenamefont
  {d'Ascoli}, \citenamefont {Rapin}, \citenamefont {Benchetrit}, \citenamefont
  {Brooks}, \citenamefont {Begany}, \citenamefont {Raugel}, \citenamefont
  {Banville},\ and\ \citenamefont {King}}]{dascoliFoundationModelVision2026}%
  \BibitemOpen
  \bibfield  {author} {\bibinfo {author} {\bibfnamefont {S.}~\bibnamefont
  {d'Ascoli}}, \bibinfo {author} {\bibfnamefont {J.}~\bibnamefont {Rapin}},
  \bibinfo {author} {\bibfnamefont {Y.}~\bibnamefont {Benchetrit}}, \bibinfo
  {author} {\bibfnamefont {T.}~\bibnamefont {Brooks}}, \bibinfo {author}
  {\bibfnamefont {K.}~\bibnamefont {Begany}}, \bibinfo {author} {\bibfnamefont
  {J.}~\bibnamefont {Raugel}}, \bibinfo {author} {\bibfnamefont
  {H.}~\bibnamefont {Banville}}, \ and\ \bibinfo {author} {\bibfnamefont
  {J.-R.}\ \bibnamefont {King}},\ }\href@noop {} {\bibfield  {journal}
  {\bibinfo  {journal} {arXiv:2605.04326}\ } (\bibinfo {year}
  {2026})}\BibitemShut {NoStop}%
\bibitem [{\citenamefont {{images.cv}}(2026)}]{imagescvDatasets2026}%
  \BibitemOpen
  \bibfield  {author} {\bibinfo {author} {\bibnamefont {{images.cv}}},\
  }\href@noop {} {\enquote {\bibinfo {title} {Bottle and scissors image
  classification datasets},}\ }\bibinfo {howpublished}
  {\url{https://images.cv/dataset/bottle-image-classification-dataset},
  \url{https://images.cv/dataset/scissors-image-classification-dataset}}
  (\bibinfo {year} {2026}),\ \bibinfo {note} {accessed 11 October
  2026}\BibitemShut {NoStop}%
\bibitem [{\citenamefont {Gupta}(2020)}]{guptaHumanFaces2020}%
  \BibitemOpen
  \bibfield  {author} {\bibinfo {author} {\bibfnamefont {A.}~\bibnamefont
  {Gupta}},\ }\href
  {https://www.kaggle.com/datasets/ashwingupta3012/human-faces} {\enquote
  {\bibinfo {title} {Human faces: a web scraped dataset of human faces
  suggested for image processing models},}\ }\bibinfo {howpublished} {Kaggle
  data set, version 1} (\bibinfo {year} {2020}),\ \bibinfo {note} {accessed 11
  October 2026}\BibitemShut {NoStop}%
\bibitem [{\citenamefont {von L{\"u}hmann}\ \emph {et~al.}(2020)\citenamefont
  {von L{\"u}hmann}, \citenamefont {Ortega-Martinez}, \citenamefont {Boas},\
  and\ \citenamefont {Y{\"u}cel}}]{vonluhmannUsingGeneralLinear2020}%
  \BibitemOpen
  \bibfield  {author} {\bibinfo {author} {\bibfnamefont {A.}~\bibnamefont {von
  L{\"u}hmann}}, \bibinfo {author} {\bibfnamefont {A.}~\bibnamefont
  {Ortega-Martinez}}, \bibinfo {author} {\bibfnamefont {D.~A.}\ \bibnamefont
  {Boas}}, \ and\ \bibinfo {author} {\bibfnamefont {M.~A.}\ \bibnamefont
  {Y{\"u}cel}},\ }\href {\doibase 10.3389/fnhum.2020.00030} {\bibfield
  {journal} {\bibinfo  {journal} {Frontiers in Human Neuroscience}\ }\textbf
  {\bibinfo {volume} {14}},\ \bibinfo {pages} {30} (\bibinfo {year}
  {2020})}\BibitemShut {NoStop}%
\bibitem [{\citenamefont {Shan}\ \emph {et~al.}(2014)\citenamefont {Shan},
  \citenamefont {Wright}, \citenamefont {Thompson}, \citenamefont {McMahon},
  \citenamefont {Blokland}, \citenamefont {de~Zubicaray}, \citenamefont
  {Martin}, \citenamefont {Vinkhuyzen},\ and\ \citenamefont
  {Reutens}}]{shanModelingHemodynamicResponses2014}%
  \BibitemOpen
  \bibfield  {author} {\bibinfo {author} {\bibfnamefont {Z.~Y.}\ \bibnamefont
  {Shan}}, \bibinfo {author} {\bibfnamefont {M.~J.}\ \bibnamefont {Wright}},
  \bibinfo {author} {\bibfnamefont {P.~M.}\ \bibnamefont {Thompson}}, \bibinfo
  {author} {\bibfnamefont {K.~L.}\ \bibnamefont {McMahon}}, \bibinfo {author}
  {\bibfnamefont {G.~G. A.~M.}\ \bibnamefont {Blokland}}, \bibinfo {author}
  {\bibfnamefont {G.~I.}\ \bibnamefont {de~Zubicaray}}, \bibinfo {author}
  {\bibfnamefont {N.~G.}\ \bibnamefont {Martin}}, \bibinfo {author}
  {\bibfnamefont {A.~A.~E.}\ \bibnamefont {Vinkhuyzen}}, \ and\ \bibinfo
  {author} {\bibfnamefont {D.~C.}\ \bibnamefont {Reutens}},\ }\href {\doibase
  10.1038/jcbfm.2013.200} {\bibfield  {journal} {\bibinfo  {journal} {Journal
  of Cerebral Blood Flow \& Metabolism}\ }\textbf {\bibinfo {volume} {34}},\
  \bibinfo {pages} {316} (\bibinfo {year} {2014})}\BibitemShut {NoStop}%
\bibitem [{\citenamefont {Holm}(1979)}]{holmSimpleSequentiallyRejective1979}%
  \BibitemOpen
  \bibfield  {author} {\bibinfo {author} {\bibfnamefont {S.}~\bibnamefont
  {Holm}},\ }\href@noop {} {\bibfield  {journal} {\bibinfo  {journal}
  {Scandinavian Journal of Statistics}\ }\textbf {\bibinfo {volume} {6}},\
  \bibinfo {pages} {65} (\bibinfo {year} {1979})}\BibitemShut {NoStop}%
\bibitem [{\citenamefont {Benjamini}\ and\ \citenamefont
  {Hochberg}(1995)}]{benjaminiControllingFalseDiscovery1995}%
  \BibitemOpen
  \bibfield  {author} {\bibinfo {author} {\bibfnamefont {Y.}~\bibnamefont
  {Benjamini}}\ and\ \bibinfo {author} {\bibfnamefont {Y.}~\bibnamefont
  {Hochberg}},\ }\href {\doibase 10.1111/j.2517-6161.1995.tb02031.x} {\bibfield
   {journal} {\bibinfo  {journal} {Journal of the Royal Statistical Society
  Series B: Statistical Methodology}\ }\textbf {\bibinfo {volume} {57}},\
  \bibinfo {pages} {289} (\bibinfo {year} {1995})}\BibitemShut {NoStop}%
\bibitem [{\citenamefont {Tzourio-Mazoyer}\ \emph {et~al.}(2002)\citenamefont
  {Tzourio-Mazoyer}, \citenamefont {Landeau}, \citenamefont {Papathanassiou},
  \citenamefont {Crivello}, \citenamefont {Etard}, \citenamefont {Delcroix},
  \citenamefont {Mazoyer},\ and\ \citenamefont
  {Joliot}}]{tzourioMazoyerAutomatedAnatomical2002}%
  \BibitemOpen
  \bibfield  {author} {\bibinfo {author} {\bibfnamefont {N.}~\bibnamefont
  {Tzourio-Mazoyer}}, \bibinfo {author} {\bibfnamefont {B.}~\bibnamefont
  {Landeau}}, \bibinfo {author} {\bibfnamefont {D.}~\bibnamefont
  {Papathanassiou}}, \bibinfo {author} {\bibfnamefont {F.}~\bibnamefont
  {Crivello}}, \bibinfo {author} {\bibfnamefont {O.}~\bibnamefont {Etard}},
  \bibinfo {author} {\bibfnamefont {N.}~\bibnamefont {Delcroix}}, \bibinfo
  {author} {\bibfnamefont {B.}~\bibnamefont {Mazoyer}}, \ and\ \bibinfo
  {author} {\bibfnamefont {M.}~\bibnamefont {Joliot}},\ }\href {\doibase
  10.1006/nimg.2001.0978} {\bibfield  {journal} {\bibinfo  {journal}
  {NeuroImage}\ }\textbf {\bibinfo {volume} {15}},\ \bibinfo {pages} {273}
  (\bibinfo {year} {2002})}\BibitemShut {NoStop}%
\end{thebibliography}%

\clearpage
\onecolumngrid
\newcommand{\RR}{\raggedright\let\\\tabularnewline}
\setcounter{secnumdepth}{3}
\setcounter{section}{0}
\setcounter{figure}{0}
\setcounter{table}{0}
\setcounter{equation}{0}
\renewcommand{\thesection}{\arabic{section}}
\renewcommand{\thesubsection}{\arabic{section}.\arabic{subsection}}
\renewcommand{\thefigure}{\arabic{figure}}
\renewcommand{\thetable}{\arabic{table}}
\renewcommand{\theequation}{S\arabic{equation}}
\renewcommand{\figurename}{Supplementary Figure}
\renewcommand{\tablename}{Supplementary Table}
\renewcommand{\theHsection}{SM.\arabic{section}}
\renewcommand{\theHfigure}{SM.\arabic{figure}}
\renewcommand{\theHtable}{SM.\arabic{table}}
\renewcommand{\theHequation}{SM.\arabic{equation}}
\makeatletter
\renewcommand{\p@subsection}{}
\def\@seccntformat#1{\ifnum\pdfstrcmp{#1}{section}=0 Supplementary Note~\fi\csname the#1\endcsname.\quad}
\let\sm@section\section
\renewcommand{\section}{\FloatBarrier\sm@section}
\makeatother

\begin{center}
{\large\bfseries Supplementary Information}\\[2pt]
{\large\bfseries Decoding of visual image categories with time-domain fNIRS}
\end{center}
\bigskip

\noindent\textbf{Contents}\par\smallskip
\noindent\begin{tabular*}{\linewidth}{@{}l@{\quad}l@{\extracolsep{\fill}}r@{}}
Supplementary Note~\ref{sm:scope} & Conventions and status of the analyses & \pageref{sm:scope} \\
Supplementary Note~\ref{sm:methods} & Participants, stimuli and recordings & \pageref{sm:methods} \\
Supplementary Note~\ref{sm:model} & Coefficient model  & \pageref{sm:model} \\
Supplementary Note~\ref{sm:map} & Tomographic reconstruction and the visual response & \pageref{sm:map} \\
Supplementary Note~\ref{sm:haxby} & Split-half pattern analysis & \pageref{sm:haxby} \\
Supplementary Note~\ref{sm:info} & Which channels carry the information & \pageref{sm:info} \\
Supplementary Note~\ref{sm:decoding} & Decoding within a participant and for a new participant & \pageref{sm:decoding} \\
Supplementary Note~\ref{sm:repro} & Register and provenance & \pageref{sm:repro} \\
\end{tabular*}
\bigskip

\section{Conventions and status of the analyses}\label{sm:scope}

The Supplementary Notes follow the order of the main text. Each gives the full
methods of its analyses, including what the main-text Methods summarise, and
their results.

\textbf{Conventions.} Chance is $20\%$ for five-way and $50\%$ for pairwise
measures. Percentages carry two decimals in this document and one in the main text. The participant ($n = 16$) is the unit of
inference~\cite{varoquauxAssessingTuning2017,littleUsingUnderstanding2017}.
Confidence intervals are participant-bootstrap $95\%$ percentile intervals
($5{,}000$ resamples). Permutation $P$ values are one-sided,
$P = (1 + b)/(1 + B)$, where $b$ of $B$ permutations reach at least the
observed value; $B = 1{,}000$ unless stated otherwise. %
HbO and HbR denote
oxygenated and deoxygenated haemoglobin. 

\textbf{Status of each analysis.} No analysis was registered. Every analysis,
with the exceptions listed in Supplementary Note~\ref{sm:methods:stats}, was
frozen in a configuration file. Four protocols,
designated to answer the paper's questions, are labelled as \emph{main}: the split-half
analysis within participants and its extension to held-out participants
(6 October 2026), and the within-participant averaging curve and the three
primary decoding tests (nested selection, held-out sessions and new
participants; 8 October). %
Supplementary Table~\ref{tab:register}
gives the status, role and correction of every result. %

\section{Participants, stimuli and recordings}\label{sm:methods}

\subsection{Stimuli, task and timing}\label{sm:methods:stimuli}

The protocol follows the image timing and one-back task of Haxby
\emph{et al.}~\cite{haxbyDistributedOverlapping2001}, with the departures listed in
Supplementary Table~\ref{tab:departures}. Within a block, six images drawn from
one of five categories (\emph{bottle}, \emph{bus}, \emph{cat}, \emph{person},
\emph{scissors}) are presented for 0.5\,s each, one every 2\,s, followed by
rest. The images, about 17\,cm wide (620 pixels on a $1{,}920 \times 1{,}080$
display of $52.1 \times 29.3$\,cm), were centred on a grey screen viewed from
about 57\,cm, where they spanned about $17^\circ$; a red fixation dot was shown whenever no image was on
screen. The 300 images, 60 per category,
are greyscale photographs of single objects, cropped square on a uniform grey
background; the person images are head-and-shoulder portraits. The selection
records of the experiment code give two sources: 156 images (all 60 buses and 60
cats, 35 bottles and 1 pair of scissors) from the 2017 release of the COCO data
set~\cite{linMicrosoftCOCO2014}, each cut out with its segmentation mask, and 144, cut out by hand: the other 25 bottles and 59 pairs of scissors from
the bottle and scissors collections of images.cv~\cite{imagescvDatasets2026},
and all 60 person images from the Human Faces collection on
Kaggle~\cite{guptaHumanFaces2020} (their file names follow that collection's
numbering, and every number is in its file list, checked on 11 October 2026).
The stimulus images are not deposited, because their sources do not all permit redistribution. The deposit lists the source of every image and includes a script that retrieves the originals; the processed images are available from the corresponding author on request, for research use.
The bottle, bus and cat of main-text Fig.~1a are COCO images 298290, 222513 and 482841, the Flickr photographs ``Huisbrouwerij 't Pakhuis'' by Bernt Rostad (\url{https://www.flickr.com/photos/brostad/6349854558}), ``Special green SEPTA bus on campus yesterday.'' by Steven-L-Johnson (\url{https://www.flickr.com/photos/stevenljohnson/8122613296}) and ``Rory in a
sink'' by RBerteig (\url{https://www.flickr.com/photos/rberteig/1359283622}),
each under CC BY 2.0 (\url{https://creativecommons.org/licenses/by/2.0/};
checked on 11 October 2026) and shown cut out and in greyscale. The person and the scissors of that figure, and the thumbnails of these two categories in the other figures, are not from the stimulus set, because we could not establish a licence that allows the person and scissors stimuli to be reproduced. The person is a fictional portrait generated with an AI image tool from a text description alone (see the Declaration of the use of AI in the main text), and the scissors are a photograph taken by one of the authors; both were cut out, placed on the same grey background and converted to greyscale. The preparation
notebook set the background to 128 of 255 grey levels and scaled the object
pixels to a mean of 128, which equalises mean luminance but not contrast (Supplementary Table~\ref{tab:images}).

\textbf{Duplicates and image size.} Two of the 60 person files, per\_0003 and
per\_0047, are the same image, listed under two numbers in the Kaggle
collection, so the person category has 59 distinct images; across the 252
analysed runs the two files were shown 40 and 62 times, together in 1 of the
2{,}520 blocks and never in succession. No other pair of files is a copy: the
five next most similar pairs by the correlation of $64 \times 64$ grey versions
($r = 0.85$ to $0.90$) are views of the same bottle from different angles (three
views of one bottle and two of another) and portraits of two different people.
Every image is square on a background of 128 grey levels (the median value
along the edge; most portraits reach the lower edge), and each was
shown 33 to 71 times (median 50). Native widths differ by category (medians:
bottles 229, buses 392, cats
413, people 1{,}005 and scissors 238 pixels), and every image was drawn 620
pixels wide, so 243 of the 300
were enlarged: all bottles and scissors, 59 buses, 57 cats and 7 person
images. Enlargement softens an image, so the categories also differed in
sharpness on screen, which the image properties below, computed at
$128 \times 128$ pixels, do not capture.

\textbf{Image properties.} Supplementary Table~\ref{tab:images} gives five
properties of each image, converted to grey values in $[0, 1]$ at
$128 \times 128$ pixels and computed over the whole square including the
background: luminance (mean grey value), root-mean-square (RMS) contrast
(standard deviation of the grey values), edge energy (mean gradient magnitude
per pixel), object area (share of pixels that differ from the background by more
than $0.04$) and the spatial-frequency (SF) centroid (power-weighted mean radial
frequency, in cycles per image).

\begin{table}[t]
\caption{Mean low-level properties of the 60 images of each category (grey
values in $[0, 1]$ at $128 \times 128$ pixels; definitions in Supplementary
Note~\ref{sm:methods:stimuli}). Luminance, RMS contrast and edge energy are in
grey-value units, object area is a share of the image, and the SF centroid is in
cycles per image.}
\label{tab:images}
\begin{ruledtabular}
\begin{tabular}{lccccc}
Category & Luminance & RMS contrast & Edge energy & Object area & SF centroid \\ \colrule
bottle & 0.500 & 0.100 & 0.0159 & 0.231 & 8.23 \\
bus & 0.497 & 0.192 & 0.0533 & 0.521 & 9.76 \\
cat & 0.498 & 0.159 & 0.0298 & 0.394 & 6.28 \\
person & 0.501 & 0.112 & 0.0193 & 0.449 & 5.70 \\
scissors & 0.502 & 0.056 & 0.0110 & 0.138 & 12.07 \\
\end{tabular}
\end{ruledtabular}
\end{table}

\textbf{One-back task.} One image in each block is replaced by an immediate
repeat of the preceding one, and participants pressed a key on detecting it;
the repeat fell at positions 2 to 6 about equally often (492, 518, 476, 514 and
520 of the 2{,}520 blocks). All six presentations, the repeat included, enter
the coefficient estimate as onsets; the press is not modelled, and every block
requires exactly one, so required presses are balanced across categories.

\textbf{Order and timing.} A run contains ten blocks, each category twice and
never in consecutive blocks. The presentation script shuffled the ten blocks of
every run uniformly at random, rejecting orders with adjacent blocks of one
category, so each of the 252 complete runs has its own order and no order recurs across participants;
the last block of a run is always determined by the preceding ones. Each block is
followed by 18\,s of rest, so blocks begin every $30.0$\,s; the rest was 20\,s,
and the interval $32.0$\,s, in six runs. Each run is preceded by at least
30\,s of rest.

\textbf{Exemplars.} Within a run, the images of a category were drawn without
replacement, so each run shows 12 presentations of 10 different images per
category (two blocks of five images and a repeat). Across runs the 60 images of
a category recur: each participant saw 50 to 60 of them (median 56), each
presented between $2.5$ and $6.0$ times on average, depending on the
participant's number of runs. On average $92.82\%$ of the images of a held-out
run ($76.00$ to $100.00\%$) had also been shown in that participant's other
runs, so held-out-run decoding tests new presentations of largely familiar
images rather than new exemplars, and the two halves of the split-half analysis
share most of their images. Of 253 recorded runs, 252 were complete; the
truncated run was excluded, leaving 2{,}520 blocks and 1{,}260 (run, category)
samples.

\subsection{One-back performance}\label{sm:review:attention}

Presses were scored against the repeat of each of the 2{,}520 blocks of the
252 complete runs: a press within $0.1$ to $2.0$\,s of an image onset, the
interval to the next image, belongs to that image. A block's repeat was
detected if it drew a press, the other five images count as false alarms if
they drew one, and the reaction time of a detection is the time to its first
press. The hit rate, false-alarm rate and median reaction time of each
participant and category were compared across the five categories by Friedman
tests, Holm-corrected over the three (Supplementary Table~\ref{tab:oneback}).
Participants detected $97.05\%$ of the repeats ($88.67$ to $100.00\%$ per
participant). The hit rate did not differ detectably between categories, but
false alarms and reaction times did.

\begin{table}[t]
\caption{One-back performance by category, mean $\pm$ s.e.m. over the sixteen
participants; false alarms are presses after non-repeated images, and the
reaction time (RT) is each participant's median.}
\label{tab:oneback}
\begin{ruledtabular}
\begin{tabular}{lccc}
Category & Hit rate (\%) & False alarms (\%) & Median RT (ms) \\ \colrule
bottle & 96.12 $\pm$ 1.24 & 1.00 $\pm$ 0.21 & 552 $\pm$ 29 \\
bus & 96.26 $\pm$ 0.91 & 0.59 $\pm$ 0.13 & 569 $\pm$ 27 \\
cat & 97.94 $\pm$ 0.90 & 0.39 $\pm$ 0.16 & 540 $\pm$ 28 \\
person & 98.57 $\pm$ 0.67 & 0.12 $\pm$ 0.07 & 547 $\pm$ 27 \\
scissors & 96.35 $\pm$ 1.36 & 1.01 $\pm$ 0.23 & 519 $\pm$ 28 \\
All & 97.05 $\pm$ 0.74 & 0.62 $\pm$ 0.10 & 544 $\pm$ 27 \\ \colrule
Friedman $\chi^2_4$ & 6.72 & 18.97 & 12.25 \\
$P$ (Holm $P$) & 0.151 (0.151) & 0.001 (0.002) & 0.016 (0.031) \\
\end{tabular}
\end{ruledtabular}
\end{table}

\subsection{Recordings and channels}\label{sm:channels}

\textbf{Sessions.} The sixteen participants contributed 3 to 8 sessions each, 56
in all (Supplementary Table~\ref{tab:sessions}). A session is one recording file
of the manufacturer's software and holds five complete runs (49 sessions) or
one (7 sessions). Fourteen participants recorded every session on a different
day; one recorded six single-run sessions on one day and another two sessions
on one day, so 16 of the 85 within-participant pairs of sessions come from the
same day. %
Over the 85 pairs, sessions were a median of 3 days apart (0 to 40),
over the 69 pairs on different days 5 days (1 to 40), and a participant's first
and last sessions a median of 5 days (2 to 40).

\textbf{Concentration data.} The channel analyses use the manufacturer's
estimates of HbO and HbR concentration change in micromolar at $3.76$\,Hz,
derived from time-domain measurements at two wavelengths. Which moments of the
photon arrival-time distribution enter these estimates, and with what
pathlength model, is not documented. The files were produced by four versions
of the manufacturer's software, A (2025.09.07; 46 sessions of 13
participants), B (2025.09.27; 7 sessions of 3), C (2025.10.01; 1 session) and D
(2025.10.17; 2 sessions), in the order of the recording dates; the sessions of
two participants span two versions, so 4 of the 85 session pairs cross
versions. %

\begin{figure*}[t]
\centering
\includegraphics[width=\linewidth]{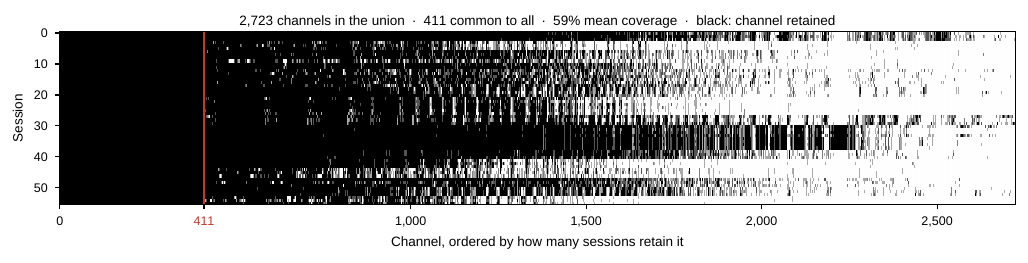}
\caption{\label{fig:channels}\textbf{Channel presence across the 56
sessions.} Channels are ordered by the number of sessions that contain them;
black marks a channel present in a session. Which channels a session contains is
decided by the manufacturer's processing. The red line marks the 411 channels
present in every session. The order of the sessions (rows) is not recorded with
this matrix, so rows cannot be matched to participants or software versions;
Supplementary Table~\ref{tab:sessions} gives these per participant.}
\end{figure*}

\textbf{Channels.} Of the 2{,}723 channels of the union over all sessions, 720
lie within the 40 modules (240 at each of three separations) and 2{,}003
between modules. By source--detector separation, 242 channels are short
($8.1$ to $9.0$\,mm, median $8.6$\,mm; 240 of them within modules), 373 are
middle ($10.7$ to $19.9$\,mm) and 2{,}108 long ($20.0$ to $60.0$\,mm). The comparisons of short and long
channels use the 242 short channels and the 1{,}311 long channels of 20 to 40\,mm. Which channels a session contains is decided by the manufacturer's
processing, by a rule that is not documented (Supplementary
Fig.~\ref{fig:channels}); the analyses add no exclusion of channels. Of the
union, 411 channels are present in every session, and the mean per-session
coverage is $59.31\%$. Channels absent from a session enter the analyses as zero
coefficients.

\textbf{Depth sensitivity.} In the sensitivity matrix used by the
reconstruction (Supplementary Note~\ref{sm:map:recon}), brain tissue (grey and
white matter) holds a median of $0.03\%$ of the absolute absorption sensitivity
of the short channels for the zeroth moment of the photon arrival-time
distribution, $0.35\%$ for the first and $1.42\%$ for the second (largest
values $0.22$, $1.71$ and $5.03\%$), against $1.10$, $5.54$ and $11.40\%$ for the
channels of 20 to 40\,mm. The median short channel has $99.11$, $94.73$ and
$85.72\%$ of its sensitivity in the skin, and the median channel of 20 to
40\,mm $86.51$, $61.37$ and $41.85\%$. %

\subsection{Quality control}\label{sm:qc}

The analysis plan of 19 September 2026 fixed a participant-level criterion on
the concentration data before the first quality-control run: a participant
failed if, taking the median over their sessions, any channel pair (the HbO and
HbR series of one channel) contained non-finite values, fewer than half of the
2{,}723 channels were present, or more than half of the channel pairs
were constant. We flagged four `fails', all on coverage alone (median share of union channels present $41.46$ to $46.86\%$). The failure rate, four of sixteen or $25.00\%$, has a Wilson $95\%$ confidence interval of $[10.18\%,\,49.50\%]$, too wide to characterise the device or the protocol. 
No participant was excluded from the actual data analysis. Supplementary Table~\ref{tab:qc} repeats the
main results without the four fails, and every result keeps $P < 0.05$. Relative to
chance, the largest change is in single-sample decoding of a new participant,
which falls from $25.01\%$ to $22.55\%$ ($P = 0.029$) when the decoder is trained
on eleven rather than fifteen people. This sensitivity analysis did not include
the between-session comparison.

\begin{table}[t]
\caption{Main results (\%) with all 16 participants and without the four that
failed quality control ($n = 12$), with the permutation $P$ for $n = 12$.}
\label{tab:qc}
\begin{ruledtabular}
\begin{tabular}{lccc}
Result & 16 & 12 & $P$ (12) \\ \colrule
Decoding, held-out run, $N = 1$ & 27.65 & 27.64 & 0.001 \\
Decoding, held-out runs, $N = 2$ & 30.82 & 30.05 & 0.001 \\
Decoding, held-out runs, $N = 5$ & 33.68 & 32.22 & 0.001 \\
Decoding, held-out session & 26.04 & 26.06 & 0.001 \\
Decoding, new participant, $N = 1$ & 25.01 & 22.55 & 0.029 \\
Decoding, new participant, $N = 5$ & 29.99 & 27.63 & 0.001 \\
Split-half, odd vs even, pairwise & 62.66 & 65.42 & 0.003 \\
Split-half, odd vs even, five-way & 35.00 & 36.67 & 0.003 \\
Split-half, new participant, pairwise & 66.56 & 64.38 & 0.010 \\
Split-half, new participant, five-way & 38.13 & 35.00 & 0.010 \\
\end{tabular}
\end{ruledtabular}
\end{table}

\section{Coefficient model}\label{sm:model}

\subsection{Response function}\label{sm:methods:earlier}

The haemodynamic response function is taken as~\cite{shanModelingHemodynamicResponses2014},
\begin{equation}
h(t) = \sum_{k=1}^{3} A_k \, \frac{t^{\alpha_k - 1} e^{-t}}{\Gamma(\alpha_k)},
\label{eq:hrf}
\end{equation}
with $t$ in seconds, $\alpha = (1, 9, 16)$, $A = (0, 1, -1/6)$ for HbO and
$\alpha = (1, 6, 16)$, $A = (0, -1, 1/6)$ for HbR; the first term, which could model an initial dip, has zero amplitude.
For category $c$, the twelve images of that category within a run are
represented by unit-area boxcars $b_{cj}(t)$ over their display periods, and
the convolved boxcars are averaged into one regressor,
\begin{equation}
x_c(t) = \frac{1}{12} \sum_{j=1}^{12} (b_{cj} * h)(t),
\label{eq:pooled}
\end{equation}
which is used in Eq.~(1) in the main paper. The main lobe of this response function peaks
about $8$\,s after an impulse for HbO and about $5$\,s for HbR, so the
deoxygenated response peaks first; this timing was not varied, and its effect
on the coefficients was not investigated. The main lobe of the HbR function is negative,
so a positive HbR coefficient marks a decrease. Coefficients scale the
regressors of Eq.~(\ref{eq:pooled}) and are not converted to micromolar: with
unit-area boxcars, a category regressor peaks at a median of $0.0332$ per second for HbO and $-0.0356$ for
HbR, so a coefficient $\beta$ corresponds to a modelled peak change of about
$0.033\beta$ micromolar of HbO; the main-paper figures Fig.~2b,c and Supplementary Fig.~\ref{fig:patternsall} use this factor for their colour scales. 
To check that the regressors of Eq.~(\ref{eq:pooled}) can be estimated independently, we computed the condition number (ratio of the largest to the smallest singular value of the design matrix) of each run’s design matrix (five category regressors and five cosine terms, each column scaled to unit norm). It was 2.20–2.31 for HbO and 2.02–2.17 for HbR, close to the ideal value of 1. The category regressors are therefore only weakly correlated with each other and with the drift terms, so the category coefficients are not confounded with one another.

\subsection{Whole runs are held out}\label{sm:decoding:rows}

During the analysis presented in the main paper, we purposely held out entire runs for the decoder, as opposed to a different choice e.g. including training and test data chosen at random also from within runs as well as across different runs. 
This choice was dictated by the realisation that samples from the same run are not independent, as we explain here. \\
Each run yields five samples, one per category. Each sample is that category’s coefficient from a model fitted to the whole run. Because the five coefficients come from the same fit to the same recording, they are statistically linked: knowing four of them says something about the fifth. All main-paper analyses avoid this by holding out entire runs (or sessions, or participants), so that no sample in the training set shares a run with a test sample.

\emph{Why a random split breaks that separation.} If samples are assigned to training and test without regard to their run, the other samples from a test  run usually end up in training. With two thirds of each category in training (40 random splits, seeds 100 to 139), 98.91\% of test samples had at least one sample from their own run in the training set. This split gives 32.31\% accuracy with the current coefficient model and decoder, against 27.65\% when whole runs are held out. The gain grows with the number $k$ of same-run samples in training: from 24.86\% when there are none to 37.14\% when all four other categories of that run are present. The extra accuracy therefore comes from information shared within a run, not from better decoding of the category patterns.

With a model that fits each category in its own regression, the gain is much larger: a random split gives 45.00\% against 24.38\% for held-out runs, and 84.32\% when all four other samples of the run are in training. These values show what a decoder can achieve by elimination. If it has seen the samples of $k$ categories from a run, it can rule those categories out for the remaining sample and choose among the other $5 - k$. With that model, the random-split decoder did exactly this: only 16.77\% of its decisions fell on a category already seen in that run, against 53.94\% expected for random guessing.

We further verified that the coupling comes from the model and not from the brain data by examining correlations across the data. With that model, coefficients from the same run were negatively correlated ($r = -0.19$, after centring within each participant). Coefficients from different runs were uncorrelated ($r = -0.003$), and an exact zero sum would give $r = -0.25$. Pure noise fitted with the same model and the stimulus timing of all 252 runs gave almost the same coupling: $r = -0.18$ for white noise and $-0.20$ for temporally correlated noise. The coupling therefore arises from how the coefficients are estimated and needs no structure in the data.

Fitting all five categories jointly, with five cosine terms, as in the main analyses, reduces the coupling: white noise becomes only slightly positively coupled ($r = +0.08$), and the real coefficients are only weakly negatively coupled ($r = -0.07$). The decoder still partly avoided categories already seen in the run: 38.91\% of its decisions, against 53.94\% for random guessing. This is why the main analyses hold out whole runs, and why random splits overestimate accuracy.

There is a related caveat for online use. Building a sample requires the run’s block onsets and knowledge of which blocks belong to the same category, though not which category that is. This is acceptable for measuring how much pattern information the signals carry, as shown in this work: block orders differ between runs, and the permutation tests shuffle only training labels. An online decoder, however, would have to classify blocks without knowing that grouping in advance.

\section{Tomographic reconstruction and the visual response}\label{sm:map}

\subsection{Reconstruction and voxel model}\label{sm:map:recon}

The brain pattern reconstruction used the manufacturer's open real-time HoloHub
BCI visualisation pipeline~\cite{holohubKernelFlowBCI2026} %
with its processing steps unchanged, applied to the
time-domain histogram moment files of each session. For each frame, the change from the previous
frame in the logarithm of the photon count and in the mean and variance of the
photon arrival times of every channel at both wavelengths is reconstructed with
the manufacturer's precomputed sensitivity matrix of the headset, which belongs
to one template head segmented into skin, skull, cerebrospinal fluid, grey
matter, white matter and air on a 4-mm grid; the frame changes are summed, so a
voxel series is the change from the session's first frame. The solver is
Tikhonov-regularised without depth weighting, at the pipeline's default
regularisation of $0.1$ (a multiple of the square root of the Frobenius norm of
the normal matrix). The three measurements, each divided by a fixed constant
per moment and wavelength, enter one least-squares problem per wavelength whose
unknowns are the relative changes of absorption and reduced scattering in every
voxel, and the absorption changes at the two wavelengths are converted to HbO
and HbR.%

In every grey-matter voxel, each chromophore's series was frequency-band high-passed below
$1/128$\,Hz, resampled to a 1-s grid, standardised over time and fitted by
least squares with the five category regressors of Eq.~(\ref{eq:pooled}), from
which the same cosine basis was removed. %
The task map
reverses the sign of the HbR coefficient, i.e. a
positive value means a higher HbR concentration. The task map is the mean of the five category coefficients, averaged over each
participant's runs. One-sample $t$ tests across the sixteen participants in
each of the 7{,}116 grey-matter voxels were corrected by the
Benjamini--Hochberg procedure~\cite{benjaminiControllingFalseDiscovery1995},
separately for each map. For display, each vertex of the fsaverage5 template
took the mean of the grey-matter voxels within 4\,mm of its mid-cortical
position (grey where there was none), and the map was drawn on the pial surface.

\subsection{Localisation of simulated targets}\label{sm:map:local}

To test how accurately the reconstruction locates activity, we simulated 1,600 small activations (Gaussian blobs, $\sigma = 8$\,mm) at known positions in reachable grey matter, added realistic noise and reconstructed them with the same software and settings as Fig. 2a. The reconstructed peak lay a median of 16 mm from the true position and 13 mm closer to the scalp, usually outside the brain; the error was the same without noise, so it reflects a bias of the default solver rather than noise. Restricting the peak to grey matter reduced the error to 8 mm (6 mm for posterior targets). Fig. 2a should therefore be read only at the scale of lobes. A solver tuned on these simulations reduced the error to 2–4 mm, but this is an in-sample estimate, and the main text keeps the manufacturer’s default settings, fixed before any map was computed.\\
We note that these reconstruction errors are only relevant for Fig.~2a in the main paper. All classification tasks were performed directly on the channel space data and not on the brain voxel reconstructions, therefore bypassing any issues that might arise from errors in source localisation. However, we did run the same pipelines on the reconstructed voxel time series: with the same processing, decoding with five test runs averaged reached $25.89\%$ from grey-matter voxels against $31.29\%$ from channels processed the same way, and pairwise split-half identification $52.81\%$ against $60.47\%$.

\begin{figure*}[t]
\centering
\includegraphics[width=\linewidth]{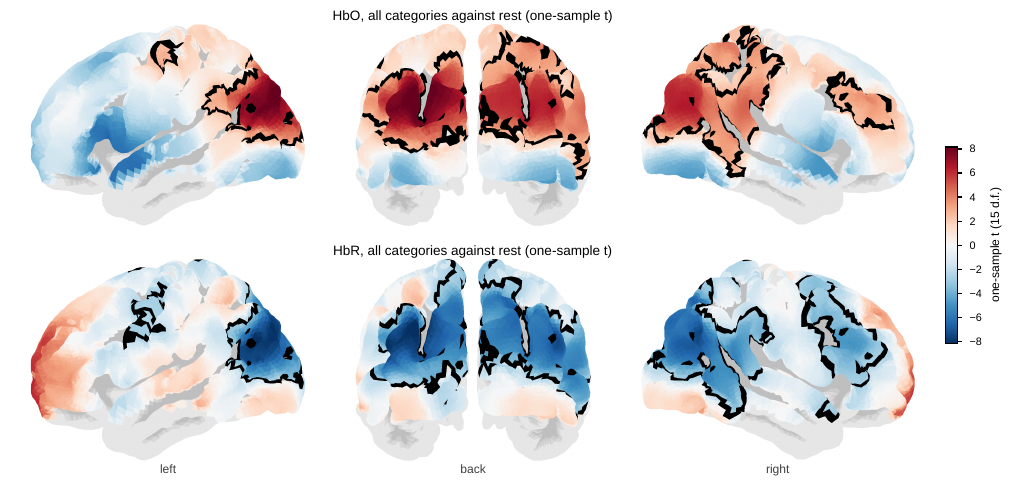}
\caption{\label{fig:taskmaps}\textbf{Task maps of the reconstruction for both
chromophores.} One-sample $t$-test map (16 participants, 15 degrees of freedom) of the mean response to all categories
against rest, for HbO (top) and HbR (bottom), seen from the left, the back and
the right on one colour scale (saturating at $|t| = 8.2$); HbR keeps its
natural sign, so its usual decrease is blue. Outlines enclose vertices where at
least half of the voxels have $q < 0.05$ in the usual direction. The HbO panel
is main-text Fig.~2a.}
\end{figure*}

\section{Split-half pattern analysis}\label{sm:haxby}

\subsection{Method and departures from the original}\label{sm:methods:haxby}

For each participant the complete runs, ordered by session identifier (not by
date) and by run within each session, are assigned alternately to two halves;
100 random divisions gave nearly the same result (Supplementary
Note~\ref{sm:haxby:secondary}). A category's pattern in a half is the mean
of its coefficients over that half's runs, on both chromophores of every
channel with data in all of that participant's runs, without scaling. Every
feature is then centred on its mean over the five categories within the half,
and patterns are compared by Pearson correlation. Pairwise identification, named as
the primary measure when the analysis was fixed, makes four comparisons for each pair of
categories $A$ and $B$: $r(A_1, A_2) > r(A_1, B_2)$, $r(A_1, A_2) > r(A_2, B_1)$
and the two corresponding comparisons for $B$, with ties counting one half
(chance $50\%$), so each participant contributes 40 comparisons. Five-way
identification assigns each category in one half to the most strongly
correlated category in the other, in both directions, ten decisions per
participant (chance $20\%$). The null permutes the five category labels within
every run, with the same permutation for both chromophores and independently
across runs and participants, and recomputes every downstream step,
$1{,}000$ times. The scoring of pairwise identification follows the original
study, which does not state a rule for ties. Supplementary
Table~\ref{tab:departures} lists where the analysis and the stimuli depart from
those of Haxby and colleagues, why, and where the effect is examined.

\begin{table*}[t]
\caption{Departures from the analysis and stimuli of Haxby \emph{et
al.}~\cite{haxbyDistributedOverlapping2001}, with the reason and where their
effect is examined.}
\label{tab:departures}
\begin{ruledtabular}
\footnotesize
\begin{tabular}{p{0.25\linewidth}p{0.25\linewidth}p{0.24\linewidth}p{0.17\linewidth}}
\RR Haxby \emph{et al.} & \RR This study & \RR Reason & \RR Effect examined \\ \colrule
\RR One model with separate regressors for the even and the odd runs & \RR A half's pattern is the mean of per-run coefficients & \RR Per-run coefficients are the samples of every analysis here, decoding included & \RR Not examined \\
\RR Voxels selected by an omnibus category test ($P < 10^{-6}$) within anatomical volumes & \RR All channels with data in every run & \RR No participant had ten channels at that threshold & \RR Omnibus selection, Note~\ref{sm:haxby:secondary}; lobes, Note~\ref{sm:haxby:lobes} \\
\RR One signal; a voxel's largest response is its largest coefficient & \RR HbO and HbR concatenated; the largest response defined on both together & \RR The headset measures both chromophores & \RR Each chromophore alone, Note~\ref{sm:haxby:secondary} \\
\RR Even and odd runs & \RR Alternate runs ordered by session identifier and run, so the halves interleave sessions & \RR Participants recorded 3 to 8 sessions & \RR Between sessions, Note~\ref{sm:haxby:sessions} \\
\RR Each category identified against all seven others; the direction is not stated & \RR Against all four others, counted in both directions (five-way identification) & \RR Both halves serve as reference, as in pairwise identification & \RR Not examined \\
\RR The exclusion test also removed the voxels adjacent to those excluded & \RR No neighbourhood exclusion & \RR Not part of the frozen protocol & \RR Not examined \\
\RR Eight categories, among them phase-scrambled images & \RR Five categories, no scrambled control & \RR Fixed by the recording protocol & \RR Not examined \\
\RR Four views of each of 12 exemplars per category & \RR 60 images per category, mostly one view each (Note~\ref{sm:methods:stimuli}) & \RR As above & \RR Not examined \\
\RR One 24-s block per category and run & \RR Two 12-s blocks per category and run & \RR As above & \RR Not examined \\
\RR The repeat is another view of the same object & \RR The repeat is an identical image & \RR As above & \RR Not examined \\
\end{tabular}
\end{ruledtabular}
\end{table*}

\subsection{Within participants}\label{sm:haxby:participants}

\begin{figure}[htbp]
\centering
\includegraphics{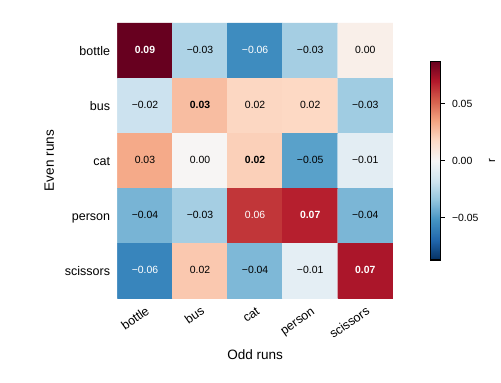}
\caption{\label{fig:haxbymatrix}\textbf{Group split-half correlation matrix.}
Correlation between the category patterns of the even-numbered runs (rows) and
the odd-numbered runs (columns), computed in each participant on all channels
with data in every run (both chromophores) and averaged over the sixteen
participants. The diagonal (bold) holds the same-category correlations, the red
bars of main-text Fig.~3a; the dark blue bars of Fig.~3a average the two
directions of each different-category pair shown here.}
\end{figure}

\begin{figure*}[t]
\centering
\includegraphics[width=\linewidth]{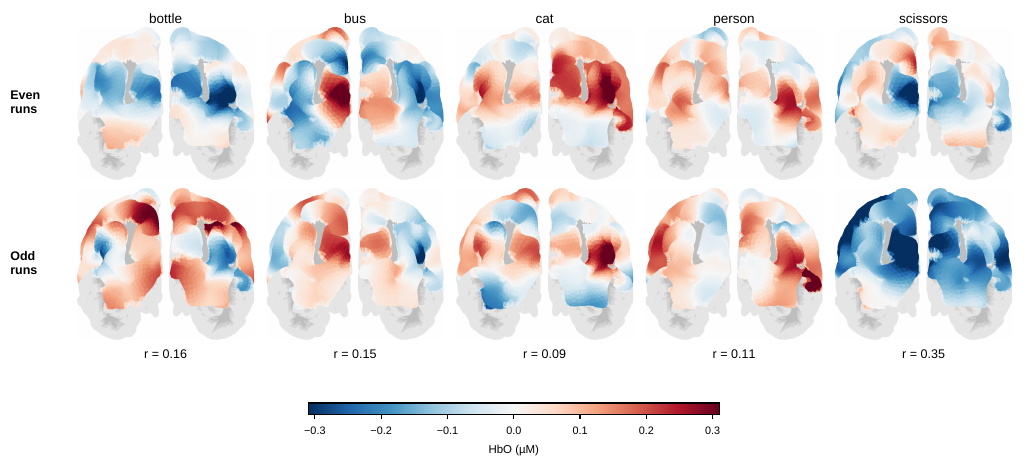}
\caption{\label{fig:patternsall}\textbf{Group-mean patterns of all five
categories.} As main-text Fig.~2b,c: HbO patterns of the even (top) and odd
runs (bottom), centred on the mean over categories and averaged over
participants on the 1{,}444 channels with data in every run of at least eight
participants, smoothed for display ($\sigma = 8$\,mm). Under each column, the
correlation between its even- and odd-run patterns; with labels permuted
within runs (500 permutations), the central $95\%$ of these
correlations spans about $-0.17$ to $+0.16$.}
\end{figure*}

Over the sixteen participants, pairwise identification between odd and even
runs exceeded $50\%$ on average ($t_{15} = 3.07$, $P = 0.008$). Five-way identification reached $35.00\%$ ($95\%$ CI $27.50$--$43.13\%$; $P = 0.002$). Tested against
their own permutation nulls, three of the sixteen participants were significant
at $P < 0.05$ and none after Holm correction over the sixteen. Each half holds
about eight runs and each participant contributes 40 comparisons, so a single
participant's test has little power, and a non-significant result is not
evidence that the participant lacks a signal. By category, only person was identified above
chance after Holm correction across the five categories (Holm $P$: bottle $0.252$, bus
$0.312$, cat $0.312$, person $0.040$, scissors $0.252$). Between the two small
man-made objects, bottle and scissors, pairwise identification was $68.75\%$
($P = 0.016$, uncorrected). Supplementary Fig.~\ref{fig:haxbymatrix} shows the
group correlation matrix behind main-text Fig.~3a, and Supplementary
Fig.~\ref{fig:patternsall} the group-mean patterns of all five categories.
Correlations between group-mean patterns are larger than the per-participant
correlations averaged in Supplementary Fig.~\ref{fig:haxbymatrix}.

\subsection{Between sessions}\label{sm:haxby:sessions}

For the comparison between sessions, every pair of a participant's sessions
provides two halves, each the mean pattern over the runs of one session, on the
same channels as within participants (data in every complete run of every
session of that participant). A participant contributes all pairs of their
sessions, 3 for fourteen participants, 15 for one and 28 for another (85 pairs;
Supplementary Table~\ref{tab:sessions}), and their value is the unweighted mean
over pairs. The null permutes the category labels within every run as above and
recomputes the statistic.
Pairwise identification between sessions was $55.12\%$ ($P = 0.016$; 95th
percentile of the null $53.58\%$) and five-way identification $22.37\%$
($P = 0.146$). A session holds one to five complete runs, against about eight
runs in a half of the within-participant analysis, so the drop from $62.66\%$
combines the change of session with less data per pattern. The 16 session pairs
recorded on the same day come from two participants; without them (69 pairs,
all sixteen participants), pairwise identification was $55.04\%$ ($P = 0.021$)
and five-way $22.63\%$ ($P = 0.130$).

\begin{table*}[t]
\caption{Sessions per participant. Days, distinct recording days; pairs,
session pairs entering the between-session comparison, with those recorded on
the same day in brackets; version, manufacturer's software of the concentration
files (A 2025.09.07, B 2025.09.27, C 2025.10.01, D 2025.10.17). Between
sessions, split-half pairwise identification averaged over the participant's
session pairs (Supplementary Note~\ref{sm:haxby:sessions}); held-out session,
single-sample decoding accuracy with each session held out in turn
(Supplementary Note~\ref{sm:decoding:sessions}).}
\label{tab:sessions}
\begin{ruledtabular}
\begin{tabular}{lccccccc}
Participant & Sessions & Days & Runs per session & Pairs & Version & Between sessions (\%) & Held-out session (\%) \\ \colrule
sub01 & 3 & 3 & 5/5/5 & 3 (0) & A & 60.83 & 32.00 \\
sub02 & 3 & 3 & 5/5/5 & 3 (0) & A & 44.17 & 21.33 \\
sub03 & 3 & 3 & 5/5/5 & 3 (0) & A & 60.00 & 26.67 \\
sub04 & 3 & 3 & 5/5/5 & 3 (0) & A & 60.00 & 26.67 \\
sub05 & 3 & 3 & 5/5/5 & 3 (0) & BD & 59.17 & 29.33 \\
sub06 & 3 & 3 & 5/5/5 & 3 (0) & A & 71.67 & 34.67 \\
sub07 & 3 & 3 & 5/5/5 & 3 (0) & A & 58.33 & 30.67 \\
sub08 & 6 & 6 & 5/5/5/5/5/5 & 15 (0) & A & 58.67 & 29.33 \\
sub09 & 3 & 3 & 5/5/5 & 3 (0) & B & 61.67 & 22.67 \\
sub10 & 8 & 3 & 5/5/1/1/1/1/1/1 & 28 (15) & A & 47.41 & 15.00 \\
sub11 & 3 & 2 & 5/5/1 & 3 (1) & A & 50.83 & 16.36 \\
sub12 & 3 & 3 & 5/5/5 & 3 (0) & A & 53.33 & 21.33 \\
sub13 & 3 & 3 & 5/5/5 & 3 (0) & B & 42.50 & 25.33 \\
sub14 & 3 & 3 & 5/5/5 & 3 (0) & AC & 48.33 & 33.33 \\
sub15 & 3 & 3 & 5/5/5 & 3 (0) & A & 47.50 & 16.00 \\
sub16 & 3 & 3 & 5/5/5 & 3 (0) & A & 57.50 & 36.00 \\
\end{tabular}
\end{ruledtabular}
\end{table*}

\subsection{Held-out participant}\label{sm:haxby:cross}

For a held-out participant, the patterns averaged over all of their runs replace
one half and a template from the other fifteen replaces the other. On each
channel the template is the unweighted mean of the patterns of the other
participants with data in all of their runs on that channel, and a channel
enters if the held-out participant and at least eight others have data in every
run (847 to 1{,}350 channels per participant, median 1{,}186). A template
channel therefore averages 8 to 15 participants (median 14; all fifteen for
$35.28\%$ of channel instances), each counting equally whatever their number of
runs. The null permutes the category labels within every run of every
participant, held out and template alike, and rebuilds all patterns and
templates in every permutation. Pairwise identification was $66.56\%$
($P = 0.001$; $t_{15} = 4.12$ against $50\%$) and five-way $38.13\%$ ($P = 0.001$). On the same
channels, each participant's own split-half identification averaged $62.50\%$
($P = 0.003$). The per-participant difference, held out against own split-half,
was $+4.06$ percentage points ($95\%$ CI $-7.81$ to $+15.63$, from $5{,}000$
bootstrap resamples of the sixteen paired differences), with 8 of 16
participants higher across than within. With the shared-response component
removed from every pattern, the two were $62.97\%$ and $63.59\%$ (Supplementary
Note~\ref{sm:review:strength}; changes not tested). The two sides differ in data per
pattern: all of a participant's runs against a mean of 8 to 15 participants on
one side, about half of the runs on the other. Supplementary
Table~\ref{tab:heldout} gives the comparison on every channel set used in this
paper; the short and long channels are compared in Supplementary
Note~\ref{sm:review:scalp}.

\begin{table*}[t]
\caption{Identification of a held-out participant's categories on every channel set
(\%, permutation $P$; Supplementary Note~\ref{sm:haxby:cross}). Template rule,
the held-out participant's channels with data in every run that at least eight of
the others also have; channels, physical channels per participant, median
(range). Status and role as in Supplementary Table~\ref{tab:register}; all values
except the primary one are uncorrected. The last two rows compare each participant's
own odd and even runs on the same channels.}
\label{tab:heldout}
\begin{ruledtabular}
\begin{tabular}{lccccccc}
Channel set & Channels & Pairwise & $P$ & Five-way & $P$ & Status & Role \\ \colrule
Template rule & 1{,}186 (847--1{,}350) & 66.56 & 0.001 & 38.13 & 0.001 & Main & Primary \\
Present in every session & 411 & 59.84 & 0.058 & 25.63 & 0.162 & Main & Secondary \\
Template rule, long channels (20 to 40\,mm) & 553.5 (355--685) & 62.50 & 0.008 & 41.25 & 0.002 & Main & Secondary \\
Template rule, short channels & 242 (200--242) & 55.31 & 0.166 & 23.13 & 0.276 & Main & Secondary \\
Template rule, non-short channels & 948.5 (647--1{,}108) & 72.50 & 0.001 & 48.13 & 0.001 & Post hoc & Secondary \\
The same with short-channel regression & 948.5 (647--1{,}108) & 72.81 & 0.001 & 49.38 & 0.001 & Post hoc & Secondary \\
Own split-half, template-rule channels & 1{,}186 (847--1{,}350) & 62.50 & 0.003 & 35.63 & 0.002 & Main & Secondary \\
Own split-half, channels present in every session & 411 & 62.34 & 0.001 & 29.38 & 0.019 & Main & Secondary \\
\end{tabular}
\end{ruledtabular}
\end{table*}

\subsection{Variants of the split-half analysis}\label{sm:haxby:secondary}

Each of the following is a secondary result of the frozen split-half protocol,
except standardisation, the primary result of its first amendment (frozen on
6 October after the protocol's results had been seen, so post hoc). Each uses
the same null as the primary analysis and is uncorrected. The task response of
a channel is the absolute one-sample $t$ over runs of the run's mean
coefficient over the five categories, taken as the larger of its HbO and HbR
values; it uses no labels. Restricting the channels to the quarter with the
largest task response over all runs gave $69.69\%$ pairwise and $41.25\%$ five-way
(both $P = 0.001$); because the selection used the runs of both halves, these
values are not confined to training data. Standardising every feature before
the analysis gave $60.63\%$ pairwise ($P = 0.004$) and lowered five-way
identification to $28.13\%$ ($P = 0.042$). HbO alone gave $62.19\%$ pairwise ($P = 0.007$) and
deoxygenated haemoglobin alone $59.53\%$ ($P = 0.012$). Averaged over 100 random
divisions of the runs into halves, pairwise identification was $62.50\%$ and
five-way $31.94\%$ (descriptive). Fitting each category separately, with a
$128$-s high-pass, gave $61.72\%$ ($P = 0.004$). 
Selecting channels by an omnibus category test over all runs (here the
tenth of channels with the strongest effect, because no participant had ten
channels at the threshold of the original study) gave $96.25\%$, against a
permutation null of $92.66\%$ that repeats the selection ($P = 0.029$). The
selection itself, which uses the labels of both halves, carries most of that
value; this bias belongs to these data and does not estimate any bias in the
original study.

\subsection{Response strength}\label{sm:review:strength}

Centring every feature on its mean over the five categories turns a category
difference in the strength of a shared response map into a recurring copy of
that map, positive for a category that drives the response more strongly than
the others and negative for one that drives it less (Supplementary
Note~\ref{sm:univariate}). This control removes such copies. For every set of
five patterns that the split-half measure compares (one half of a participant's
runs, a held-out participant, or the template of the others), the mean of the
five uncentred patterns defines the shared response; it needs no labels. Each
centred pattern was replaced by its residual after least-squares projection on
a constant and on this mean pattern, over both chromophores of every channel;
the part removed is the shared-response component. A stricter variant projected
on the HbO and the HbR parts of the mean pattern separately. Channels, halves,
measures and null were those of the main analyses, and the null permuted the
labels within every run of every participant and recomputed the mean patterns
and projections ($1{,}000$ permutations). The control was specified on
11 October, after every other result, and frozen before any of its numbers was
computed. Its primary tests are pairwise identification within participants and
of a held-out participant, Holm-corrected over the two; the stricter variant
forms a second family of two, and all other values are secondary and
uncorrected. Without the projection, the code reproduces the main values
exactly, and the projected patterns are orthogonal to the removed directions
(largest cosine $7.4 \times 10^{-16}$). Neither the lobes nor the decoding were
controlled in this way.

Pairwise identification changed little within participants ($62.66$ to
$63.13\%$) and fell across participants ($66.56$ to $62.97\%$); both stayed above
chance (Supplementary Table~\ref{tab:strength}). On the template-rule channels,
identification across participants was $62.97\%$ and each participant's own
split-half identification $63.59\%$, against $66.56\%$ and $62.50\%$ without the
projection; these changes were not tested. Scissors remained the best
identified category across participants ($78.13\%$, against $80.47\%$ without the
projection; secondary).

\begin{table}[t]
\caption{Split-half identification (\%, permutation $P$) without and with
removal of the shared-response component (post hoc; Supplementary
Note~\ref{sm:review:strength}). Within, each participant's odd and even runs on
all of their channels; held-out, a participant against the template of the
others; own split-half, each participant's odd and even runs on the
template-rule channels. Mean pattern, the primary projection; per chromophore,
the stricter variant. Holm $P$ over the two tests of each family in brackets;
other values uncorrected.}
\label{tab:strength}
\begin{ruledtabular}
\begin{tabular}{llcccc}
Comparison & Removed & Pairwise & $P$ & Five-way & $P$ \\ \colrule
Within & None & 62.66 & 0.003 & 35.00 & 0.002 \\
 & Mean pattern & 63.13 & 0.002 [0.004] & 35.00 & 0.001 \\
 & Per chromophore & 63.13 & 0.002 [0.004] & 36.88 & 0.001 \\
Held-out & None & 66.56 & 0.001 & 38.13 & 0.001 \\
 & Mean pattern & 62.97 & 0.008 [0.008] & 35.00 & 0.007 \\
 & Per chromophore & 63.75 & 0.005 [0.005] & 34.38 & 0.007 \\
Own split-half & None & 62.50 & 0.003 & 35.63 & 0.002 \\
 & Mean pattern & 63.59 & 0.001 & 37.50 & 0.001 \\
 & Per chromophore & 62.97 & 0.002 & 38.13 & 0.001 \\
\end{tabular}
\end{ruledtabular}
\end{table}

The shared-response component is small. Over all of a participant's runs, the
correlation between each category's centred pattern and the participant's mean
pattern averaged $-0.11$ for bottles, $-0.02$ for scissors and $0.03$ to $0.06$
for the other three categories over the sixteen participants. The square of
this correlation, averaged over categories and participants, was $0.021$,
against a permutation mean of $0.016$ ($P = 0.039$, uncorrected). The bottle
pattern comes closest to an inverted mean response, as a weaker response to
bottles would produce. The projection removes one direction from each set of
patterns, two in the stricter variant, so differences in strength whose spatial
profile differs between categories remain, and the control leaves category
confounded with low-level image properties (Supplementary
Note~\ref{sm:review:images}).

\subsection{Image properties}\label{sm:review:images}

For every (run, category) sample, the RMS contrast and object area of its
twelve images were averaged and centred within the run; the coefficients were
regressed on them and replaced by the residuals. Two covariates were used so
that they cannot absorb all four dimensions of category difference. As first
frozen, the regression was fitted on all of a participant's runs at once.
Because the covariates follow the category, subtracting the same fitted
component from both halves coupled the halves and drove pairwise identification
to $17.19\%$, far below chance; with random covariates the same procedure gave
$61.1\%$. An amendment, frozen after this diagnosis, in which its own observed
value had already been seen, fits the regression separately in each half:
pairwise identification was then $60.78\%$ ($P = 0.006$) and five-way $31.25\%$
($P = 0.005$). Across participants, where the two sides of the comparison are
different people, the frozen procedure applies unchanged: pairwise $60.78\%$
($P = 0.037$) and five-way $27.50\%$ ($P = 0.091$). The covariates were applied
to the all-channel split-half analyses within and across participants only;
neither the lobe rows of Supplementary Table~\ref{tab:regions} nor any decoding result was
controlled for them.

\subsection{Image similarity}\label{sm:haxby:rsa}

For each participant, the dissimilarity of two categories is one minus their
split-half correlation, averaged over the two directions. It was correlated by
Spearman's $\rho$ over the ten category pairs with three model dissimilarities
computed from the 60 images of each category: one minus the Pearson correlation
of the categories' mean images (at $64 \times 64$ pixels); the Euclidean
distance between the category means of the five properties of Supplementary
Table~\ref{tab:images}, each standardised over the 300 images; and animacy (cat
and person animate; a pair scores 1 if it crosses the two groups). The tests are
one-sided against the within-run permutation null, with the model
dissimilarities fixed, and Holm-corrected over the three models.
The dissimilarity structure of the patterns was not detectably related to these
differences. Its mean Spearman correlation over participants was
$+0.08$ with pixel-wise dissimilarity ($P = 0.18$), $-0.08$ with distance in
the five low-level features ($P = 0.85$) and $-0.01$ with animacy
($P = 0.59$), none significant after Holm correction. The pixel and low-level
models are themselves negatively correlated ($\rho = -0.61$). With only ten
category pairs, these tests have little power.

\section{Which channels carry the information}\label{sm:info}

\subsection{Lobes}\label{sm:haxby:lobes}

\begin{figure}[t]
\centering
\includegraphics{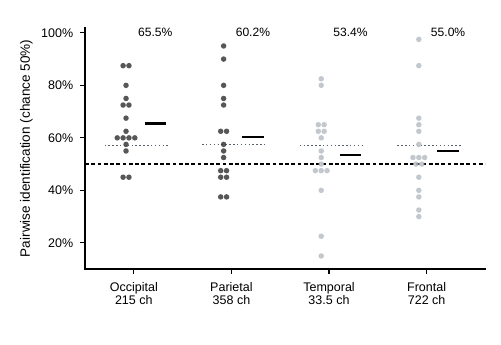}
\caption{\label{fig:lobes}\textbf{Split-half identification by lobe.} Pairwise
identification between odd and even runs within the channels of each lobe
($n = 16$ in every lobe). Dots are participants; black dots mark lobes with
Holm-corrected $P < 0.05$ and grey dots the others; black bars give the group
mean and dotted lines the 95th percentile of the permutation null. Numbers
under the labels give the median number of channels per participant. The
dashed line marks chance ($50\%$).}
\end{figure}

Channel midpoints were taken from the template optode coordinates, in the MNI152
frame that the manufacturer's moment files declare, and assigned the label of
the nearest voxel of the automated anatomical labelling (AAL)
atlas~\cite{tzourioMazoyerAutomatedAnatomical2002} on its 2-mm grid; that
voxel lay $6.8$ to $25.7$\,mm from the midpoint (median $17.6$\,mm) over the
channels used. A criterion fixed in advance required at least $90\%$ of the
channels used to lie within 35\,mm of a labelled voxel; all of them did. Labels
were grouped into lobes by their prefixes: occipital (calcarine, cuneus,
lingual and the superior, middle and inferior occipital gyri), parietal
(superior and inferior parietal, supramarginal, angular, precuneus, postcentral
and paracentral), temporal (superior, middle and inferior temporal, temporal
poles, fusiform, Heschl, parahippocampal, hippocampus and amygdala) and frontal
(frontal labels, precentral, Rolandic operculum, supplementary motor area,
olfactory, rectus, insula and cingulum). Of the 2{,}723 union channels, 2{,}422
have data in every complete run of at least one participant. Three of these map
to the cerebellum and belong to no lobe; of the other 2{,}419, 1{,}347 fell in
frontal, 682 in parietal, 348 in occipital and 42 in temporal regions. No
occipital channel maps to calcarine cortex: 290 map to the superior and middle
occipital gyri, 29 to the inferior occipital gyrus, 28 to the cuneus and 1 to
the lingual gyrus. Of the parietal channels, 244 map to the postcentral gyrus.
Every participant has at least ten channels in every lobe (median per
participant: occipital 215, parietal 358, temporal $33.5$, frontal 722), so all
sixteen enter each lobe (Supplementary Fig.~\ref{fig:lobes} and Supplementary
Table~\ref{tab:regions}).

\begin{table*}[t]
\caption{\label{tab:regions}\textbf{Pairwise identification by category and
channel set}, between odd and even runs (\%, mean $\pm$ s.e.m. over
participants; chance $50\%$), the counterpart of Table~1 of Haxby \emph{et
al.}~\cite{haxbyDistributedOverlapping2001}. Category entries average the
comparisons that test that category's same-category correlation; ``All'' is
the overall value. Channels, median per participant (exclusion row, varies by
pair). $P$, permutation test with 1{,}000 permutations of the overall value; $^{*}$secondary analysis,
uncorrected; $^{\dagger}$Holm-corrected over the four lobes. Per-category tests, on all
channels only: Holm $P$ $0.040$ for person, $\ge 0.25$ for the others.}
\begin{ruledtabular}
\begin{tabular}{lcccccccc}
Channel set & Channels & bottle & bus & cat & person & scissors & All & $P$ \\ \colrule
All channels & 1{,}346 & 63.28 $\pm$ 9.44 & 57.81 $\pm$ 8.76 & 58.59 $\pm$ 7.37 & 71.09 $\pm$ 6.63 & 62.50 $\pm$ 10.46 & 62.66 & 0.003 \\
Excluding maximal & by pair & 60.94 $\pm$ 7.81 & 57.03 $\pm$ 8.76 & 56.25 $\pm$ 6.75 & 52.34 $\pm$ 7.05 & 56.25 $\pm$ 9.88 & 56.56 & 0.048$^{*}$ \\
Occipital & 215 & 69.53 $\pm$ 7.99 & 62.50 $\pm$ 7.65 & 54.69 $\pm$ 8.45 & 79.69 $\pm$ 6.02 & 60.94 $\pm$ 8.98 & 65.47 & 0.004$^{\dagger}$ \\
Parietal & 358 & 66.41 $\pm$ 8.82 & 54.69 $\pm$ 7.30 & 57.03 $\pm$ 7.57 & 60.94 $\pm$ 8.45 & 61.72 $\pm$ 10.11 & 60.16 & 0.036$^{\dagger}$ \\
Temporal & 33.5 & 69.53 $\pm$ 7.90 & 57.81 $\pm$ 8.98 & 53.12 $\pm$ 8.35 & 50.00 $\pm$ 9.41 & 36.72 $\pm$ 7.08 & 53.44 & 0.274$^{\dagger}$ \\
Frontal & 722 & 44.53 $\pm$ 9.27 & 57.03 $\pm$ 9.81 & 64.06 $\pm$ 7.98 & 57.81 $\pm$ 7.30 & 51.56 $\pm$ 10.51 & 55.00 & 0.274$^{\dagger}$ \\
\end{tabular}
\end{ruledtabular}
\end{table*}

\subsection{Scalp signal}\label{sm:review:scalp}

\textbf{Short and long channels.} The 242 short channels sample almost only the
scalp (Supplementary Note~\ref{sm:channels}). Identifying a held-out
participant's categories (Supplementary Note~\ref{sm:haxby:cross}) from the
channels of 20 to 40\,mm gave $62.50\%$ pairwise ($P = 0.008$) and $41.25\%$
five-way ($P = 0.002$), and from the short channels $55.31\%$ ($P = 0.166$) and
$23.13\%$ ($P = 0.276$), with medians of $553.5$ long and 242 short channels per
participant (Supplementary Table~\ref{tab:heldout}). The protocol named these two channel sets descriptive, and their
$P$ values are uncorrected. The
per-participant difference between long and short channels, specified with the
controls, was $+18.13$ percentage points five-way ($95\%$ CI $7.50$ to $28.13$;
Wilcoxon $P = 0.008$) and $+7.19$ pairwise ($-1.72$ to $15.78$; $P = 0.099$).

\textbf{Short-channel regression.} The model of main-text Eq.~(1) was refitted
for every run, channel and chromophore with one more regressor, the time series
of the nearest short channel present in the session; short channels were then
dropped as features. The short channel chosen for a channel lay a median of
$8.00$\,mm from it (0.40 to 24.89\,mm) and was the same in every session for
$95.89\%$ of channels. Without the added regressor the refit reproduces the
original coefficients exactly. To separate the effect of the regression from the
change of channel set, the same analyses were run on the original coefficients
of the same non-short channels (Supplementary Table~\ref{tab:r2}): within
participants, each participant's non-short channels with data in every run
(median 1{,}104, 676 to 1{,}776); across participants, those of the template
rule (median 948.5, 647 to 1{,}108).

\begin{table*}[t]
\caption{Split-half identification and decoding (\%, permutation $P$) on the
non-short channels, without and with short-channel regression.}
\label{tab:r2}
\begin{ruledtabular}
\begin{tabular}{lcccc}
Split-half & within, pairwise & within, five-way & across, pairwise & across, five-way \\ \colrule
Non-short channels & 60.94 (0.007) & 28.75 (0.023) & 72.50 (0.001) & 48.13 (0.001) \\
With short-channel regression & 62.03 (0.004) & 28.13 (0.040) & 72.81 (0.001) & 49.38 (0.001) \\
\colrule
Decoding & within, $N = 1$ & within, $N = 2$ & across, $N = 1$ & across, $N = 5$ \\ \colrule
Non-short channels & 26.90 (0.001) & 30.16 (0.001) & 22.05 (0.037) & 28.41 (0.001) \\
With short-channel regression & 26.24 (0.001) & 29.39 (0.001) & 23.26 (0.003) & 28.60 (0.001) \\
\end{tabular}
\end{ruledtabular}
\end{table*}

\subsection{Exclusion test}\label{sm:haxby:table}

The exclusion row of Supplementary Table~\ref{tab:regions} rests on a channel's largest response,
defined on both chromophores together as the sum of its HbO and HbR
coefficients, each divided by the standard deviation of its chromophore over
all channels and categories; because a positive HbR coefficient marks a
decrease, both terms grow with the usual response.

For each pair of categories, the channels whose largest
response in either half is to either category of the pair are removed before
that pair is compared, with the standard deviations computed within each half,
and the permutation null repeats the removal. This removed 419 to 1{,}577
channels per participant and pair (median $858.5$; $45.09$ to $80.25\%$ of the
participant's channels, median $63.66\%$). Excluding them lowers every category,
most of all person, which falls to chance, but leaves the overall pairwise
accuracy at $56.56\%$ ($P = 0.048$; $t_{15} = 1.48$, $P = 0.161$). Because the permutation null repeats the
exclusion, its mean, $50.06\%$, shows that the exclusion itself does not bias the
measure. After the exclusion the different-category correlations become
positive for every category (main-text Fig.~3a), so the same-category advantage
that remains is smaller than the orange bars alone suggest. Haxby and
colleagues also excluded voxels adjacent to the removed ones; no equivalent
neighbourhood exclusion was applied here. Five-way identification is not
defined when the excluded channels differ between pairs, so the exclusion test
reports only pairwise identification.
The original table also gave identification within the voxels that responded
maximally to each category. The counterpart specified here, within each
category's maximally responsive channels, is not reported: those channels are
chosen with the labels of both halves, so its values can be compared only with
their own null, and they do not show which categories are identified within a
region.

\subsection{Univariate tests}\label{sm:univariate}

\textbf{Lobe averages.} For each participant, lobe and chromophore, the
coefficients of each category were averaged over the lobe's channels and over
runs, and a repeated-measures analysis of variance tested the five categories,
with its $P$ value taken from the within-run permutation null and corrected by
Holm across the eight tests. None survived; the smallest uncorrected permutation $P$ was
$0.026$, for HbR over occipital cortex.

\textbf{Channel-wise tests.} For every union channel with data in every run of
at least eight participants, a repeated-measures analysis of variance tested
the five category means of each chromophore across participants. These are
parametric $F$ tests, with $P$ from the $F$ distribution with 4 and $4(n-1)$
degrees of freedom for $n$ participants, corrected by the Benjamini--Hochberg
procedure over all 2{,}888 tests. Of these, 4 survived, all for HbO; three of
them are channels that share one source, and in all three cats evoked the
largest HbO response. The control for category differences in the strength of
the shared response is in Supplementary Note~\ref{sm:review:strength}.

\section{Decoding within a participant and for a new participant}\label{sm:decoding}

\subsection{Decoders}\label{sm:methods:decoding}

\textbf{Within participants.} For each participant and each number $N$ of
averaged runs, the test set is $N$ complete runs and the training set is all of
that participant's other runs. The test sample of category $c$ is the mean of
the $N$ category-$c$ samples of the test runs, and accuracy is computed over the
five test samples. For $N = 1$ every run is tested once; for $N \ge 2$ the test
sets are all $N$-run subsets when there are at most 100 of them and otherwise
100 subsets drawn at random with a fixed seed. A participant's accuracy is the
mean over their test sets. Only participants with at least $2N$ runs enter a
given $N$, so all sixteen enter $N \le 5$ and fifteen enter $N = 6$ and $7$.
Each feature is standardised with the mean and population standard deviation
of all training samples, the zeros of absent channels included (features
constant in training are centred only); a channel absent from a test run but
present in training therefore takes the value $-\mu/\sigma$. The decoder is the
closed-form least-squares operator $W = X^{\top} (X X^{\top})^{+} Y$, with
one-hot labels $Y$, no intercept and the class of maximal output as the
decision. The pseudo-inverse discards the singular values of $X X^{\top}$ below
a threshold relative to the largest, $0.001$ here (the \texttt{rcond} of
NumPy). The training set shrinks as $N$ grows, which works against a rise of
accuracy with $N$.

\textbf{Across participants.} For each held-out participant, the same operator
is fitted once to every single-run sample of the other fifteen, on
unstandardised features and with a threshold of $0.00398$, and tested on
samples of the held-out participant averaged over $N$ runs as above.
Participants enter every $N$ up to their number of runs, so fifteen enter
$N \ge 12$; with all runs averaged (Supplementary Table~\ref{tab:ncurves}),
each participant contributes five test samples. Absent channels enter as zeros,
which add nothing to a score. No sample of the held-out participant enters any
stage of fitting.

\subsection{Held-out sessions}\label{sm:decoding:sessions}

Each session of a participant was held out in turn. The within-participant
decoder (standardised features, threshold $0.001$) was trained on all runs of
the participant's other sessions, 6 to 25 runs (median 10), and tested on every
single sample of the held-out session; a participant's accuracy pools all of
their test samples. Channels are handled as within participants, so a channel
absent from the held-out session but present in training enters as
$-\mu/\sigma$. Single-sample accuracy was $26.04\%$
($22.80$--$29.17\%$; $P = 0.001$, Holm $P = 0.003$), with 13 of 16
participants above chance; the Holm family is the three primary decoding tests
(Supplementary Note~\ref{sm:methods:stats}), and the values of each participant
are in Supplementary Table~\ref{tab:sessions}. The decoder also had fewer
training runs than in the held-out-run test (median 10 against 14); with 10
randomly drawn training runs, held-out-run accuracy was $25.81\%$
(Supplementary Table~\ref{tab:lcurves}). The training sessions include
later sessions and, for two participants, sessions recorded on the same day as
the held-out one.

\subsection{Decoder settings and nested selection}\label{sm:decoding:nested}

\begin{figure*}[htbp]
\centering
\includegraphics[width=\linewidth]{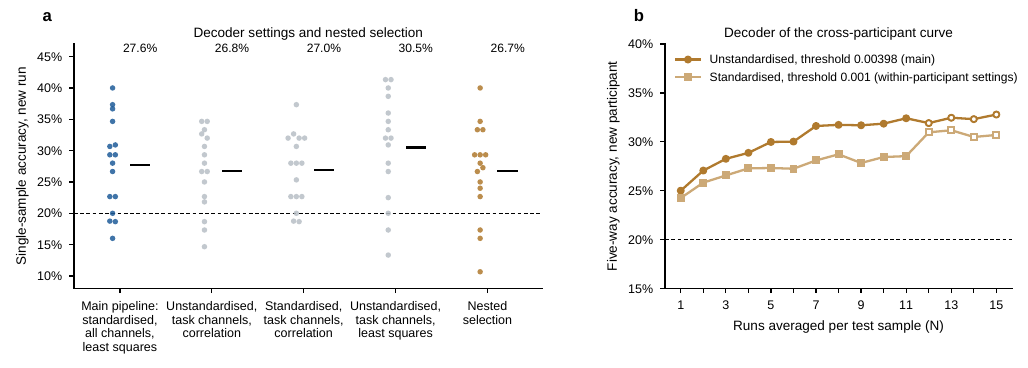}
\caption{\label{fig:sdecoding}\textbf{Decoder settings.}
\textbf{a}, Single-sample accuracy for a held-out run with the main pipeline
(blue), three other candidate settings (grey) and nested selection among all
eight (ochre); dots, participants; black bars, group means. The other four
candidates are given in Supplementary Note~\ref{sm:decoding:nested}.
\textbf{b}, The cross-participant curve of main-text Fig.~4d (dark) and the
same analysis with the within-participant settings (light); open markers,
fifteen participants. Dashed lines, chance.}
\end{figure*}

Eight fixed settings were compared at $N = 1$ (Supplementary
Fig.~\ref{fig:sdecoding}a): standardised or unstandardised features, all union
channels or the quarter of the participant's channels with the largest task
response in the training runs (the statistic of Supplementary
Note~\ref{sm:haxby:secondary}, computed without labels), and the least-squares
decoder or the correlation decoder, which assigns the category whose training
mean correlates most with the test sample after both are centred on the mean of
all training samples. Their single-sample accuracies ranged from $24.55\%$ to
$31.14\%$; the four not shown in Supplementary Fig.~\ref{fig:sdecoding}a gave
$24.55\%$ (standardised, all channels, correlation), $24.98\%$ (unstandardised,
all channels, correlation), $26.89\%$ (unstandardised, all channels,
least-squares) and $31.14\%$ (standardised, task channels, least-squares). Picking the best of eight after the fact is optimistic, so the
whole procedure of choosing a setting was itself evaluated. For each outer
held-out run, an inner leave-one-run-out loop over the outer training runs
scored every setting by its number of correct inner decisions, with
standardisation and the task-responsive quarter recomputed inside every inner
training set (the pool of eligible channels, those with data in every run of
the participant, is fixed over all runs). The best setting, the first in a
fixed order on ties, was refitted on all outer training runs and tested on the
outer run; the null permutes the labels within every outer training run and
repeats the inner selection. Nested selection reached $26.68\%$ ($P = 0.001$,
Holm $P = 0.003$ over the three primary decoding tests), with 13 of 16
participants above chance, below the main pipeline.

The run as first computed summed the inner accuracies as floating-point
numbers, so in 19 of the 252 outer runs an exact tie was broken by rounding
rather than by the frozen rule; it gave $25.93\%$. A correction run reproduces
that run exactly with the floating-point sums and gives the value above with
the frozen rule (Supplementary Table~\ref{tab:provenance}). Settings with
task-responsive channels and the least-squares decoder, which look best when
picked after the fact, did not keep their advantage once the choice was made
inside the training data. Nested selection is a primary within-participant
test of its protocol and measures the cost of choosing a setting; it is not a
fixed decoder.

\subsection{The decoder of the cross-participant curve}\label{sm:decoding:classifier}

The cross-participant curve uses unstandardised features and the least-squares
decoder with a threshold of $0.00398$.
Applying the within-participant settings instead lowers the curve by about 1 to
4 percentage points (Supplementary Fig.~\ref{fig:sdecoding}b, Supplementary
Table~\ref{tab:ncurves}); with those settings the curve stays below $30\%$ up to
$N = 11$ and lies between $30.50$ and $31.19\%$ for $N = 12$ to $15$. Every point
of both versions exceeds its permutation null after Holm correction. The main
text uses the cross-participant settings; the comparison was specified after the
main curve had been seen.

Restricting all participants to the 411 channels present in every session, the
alternative to zero-filling, discards most of the montage. The protocol behind
the single-sample cross-participant result fixed four settings,
the union or the 411 shared channels, each with thresholds of
$0.00398$ and $0.0631$, and named the union at $0.00398$ as primary. For a
single sample of a new participant, the primary setting gave $25.01\%$
($P = 0.001$; Holm $P = 0.003$ over the three primary tests and $0.007$ within
the averaging curve of main-text Fig.~4d; 12 of 16 participants above chance), the union at $0.0631$ gave
$21.01\%$ ($P = 0.178$), and the 411 shared channels gave $20.96\%$ at $0.00398$
($P = 0.204$) and $23.25\%$ at $0.0631$ ($P = 0.004$); only the primary setting
is in a corrected family. The single-sample result for new participants
therefore depends on how channels are aligned and how strongly the decoder is
regularised; the averaging curve of main-text Fig.~4d was computed with the
primary of the four settings only.

\subsection{Averaging curves}\label{sm:decoding:curves}

Supplementary Table~\ref{tab:ncurves} lists every point of main-text Fig.~4a,d
with its confidence interval and the number of participants above, at and below
chance. Within participants, the reported curve uses the main pipeline
(standardised features, union of channels, least-squares decoder), a secondary
setting of its protocol. The protocol named unstandardised task-responsive
channels with a correlation decoder as primary; that setting gives a curve
within about 2 percentage points of the reported one at every $N$ and also
reaches $30\%$ at $N = 2$. The single-sample accuracies of the two settings
are $26.80\%$ (primary) and $27.65\%$ (main pipeline). On the first grid, every within-participant point has Holm
$P = 0.042$ (the attainable minimum over 42 secondary tests) for the main
pipeline and $0.006$ for the primary setting, and every cross-participant point
has Holm $P = 0.007$ (seven tests). Points added by the grid amendment are
corrected over the added points of each curve: Holm $P = 0.001$ at $N = 6$
within participants for both settings, $0.009$ across participants and at most
$0.018$ for the cross-participant curve with the within-participant settings.
\begin{table*}[t]
\caption{Five-way accuracy (\%) when each test sample is the mean of $N$
held-out runs: every point of main-text Fig.~4a,d. $n$, participants with
enough runs ($2N$ within participants, $N$ across). Above/at/below,
participants above, at and below chance. Primary, the setting that the
within-participant protocol named as primary; within settings, the
cross-participant curve with the within-participant decoder settings.
$^{\dagger}$Added by the grid amendment. All, every run of the held-out
participant averaged (11 to 30 runs).}
\label{tab:ncurves}
\begin{ruledtabular}
\begin{tabular}{lcccccccccc}
 & \multicolumn{5}{c}{Within participants} & \multicolumn{5}{c}{Across participants} \\
$N$ & $n$ & Main & 95\% CI & Above/at/below & Primary & $n$ & Main & 95\% CI & Above/at/below & Within settings \\ \colrule
1 & 16 & 27.65 & 24.21--31.12 & 12/1/3 & 26.80 & 16 & 25.01 & 22.63--27.22 & 12/2/2 & 24.26 \\
2 & 16 & 30.82 & 26.65--34.97 & 14/0/2 & 30.84 & 16 & 27.06 & 24.19--30.04 & 13/1/2 & 25.83 \\
3 & 16 & 33.04 & 27.95--38.04 & 14/0/2 & 32.41 & 16 & 28.26 & 24.58--31.94 & 13/1/2 & 26.56 \\
4 & 16 & 33.65 & 28.41--38.83 & 14/0/2 & 34.13 & 16 & 28.88 & 24.96--32.84 & 14/0/2 & 27.29 \\
5 & 16 & 33.68 & 28.17--39.40 & 14/0/2 & 34.23 & 16 & 29.99 & 25.85--34.31 & 13/1/2 & 27.33 \\
6$^{\dagger}$ & 15 & 33.73 & 28.11--39.11 & 14/0/1 & 35.87 & 16 & 30.03 & 25.64--34.49 & 14/0/2 & 27.25 \\
7 & 15 & 32.88 & 26.53--39.11 & 13/0/2 & 34.04 & 16 & 31.63 & 27.15--36.21 & 15/0/1 & 28.10 \\
8$^{\dagger}$ &  & -- & -- & -- & -- & 16 & 31.74 & 26.67--37.00 & 15/0/1 & 28.73 \\
9$^{\dagger}$ &  & -- & -- & -- & -- & 16 & 31.70 & 26.68--36.94 & 15/0/1 & 27.84 \\
10$^{\dagger}$ &  & -- & -- & -- & -- & 16 & 31.86 & 26.34--37.32 & 14/0/2 & 28.45 \\
11$^{\dagger}$ &  & -- & -- & -- & -- & 16 & 32.41 & 26.61--38.29 & 15/0/1 & 28.54 \\
12$^{\dagger}$ &  & -- & -- & -- & -- & 15 & 31.92 & 25.27--38.61 & 13/0/2 & 30.97 \\
13$^{\dagger}$ &  & -- & -- & -- & -- & 15 & 32.47 & 25.29--39.63 & 12/0/3 & 31.19 \\
14$^{\dagger}$ &  & -- & -- & -- & -- & 15 & 32.32 & 24.44--40.15 & 11/2/2 & 30.50 \\
15$^{\dagger}$ &  & -- & -- & -- & -- & 15 & 32.79 & 24.00--41.17 & 8/6/1 & 30.71 \\
all &  & -- & -- & -- & -- & 16 & 33.75 & 25.00--42.50 & 9/6/1 & 30.00 \\
\end{tabular}
\end{ruledtabular}
\end{table*}

At $N = 15$ and with all runs averaged, most participants contribute a single
set of five test samples, so their accuracy moves in steps of $20\%$ and six
sit exactly at chance; these are the noisiest points of the curve.

\subsection{Learning curves}\label{sm:decoding:logfit}

For the learning curves (scaling of accuracy versus dataset size), each run of a participant was held out in turn and the
within-participant decoder was trained on $K = 1$ to $14$ of the participant's
other runs, drawn at random ten times per held-out run (fifteen participants
have enough runs for $K \ge 11$). Across participants, the decoder was trained
on all runs of $M = 1$ to $14$ other participants, drawn ten times per held-out
participant, or of all fifteen, and tested on single runs and on the mean of
five. The nulls permute the training labels of every fitted training set. Holm
families follow Supplementary Table~\ref{tab:register}: the first, coarser grid
($K = 2, 4, 6, 8, 10$; $M = 1, 2, 4, 8, 12$ for both test sizes), and the
remaining points (nine values of $K$; eighteen of $M$), added by an amendment
that was frozen before they were computed and reproduces every point of the first grid. The
amendment's run corrected the added values of $M$ for each test size separately
(nine tests each, Holm $P = 0.009$); Supplementary Table~\ref{tab:lcurves} gives
Holm $P$ under the frozen family of eighteen. The point with all fifteen
training participants is that of the averaging curve (Holm over its seven values
of $N$). Every point exceeded its permutation null after correction (Holm
$P \le 0.018$), but with one training run the participant-bootstrap interval of
the within-participant curve includes chance.

\begin{table*}[t]
\caption{Five-way accuracy (\%) of a single test run when the decoder is trained
on $K$ of a participant's other runs (within participants) or on all runs of $M$
other participants (across participants, single test runs and the mean of five
test runs): every point of main-text Fig.~4b,e. $n$, participants entering
within participants (all sixteen across participants). Holm $P$ under the frozen
families (Supplementary Note~\ref{sm:decoding:logfit}). $^{\ddagger}$The
participant-bootstrap interval, which describes the group mean, includes chance
although the point exceeds its permutation null, which tests whether the data
of any participant carry category information.}
\label{tab:lcurves}
\begin{ruledtabular}
\begin{tabular}{lcccccccccc}
 & \multicolumn{4}{c}{Within participants} & \multicolumn{3}{c}{Across, single run} & \multicolumn{3}{c}{Across, mean of five} \\
$K$ or $M$ & $n$ & Accuracy & 95\% CI & Holm $P$ & Accuracy & 95\% CI & Holm $P$ & Accuracy & 95\% CI & Holm $P$ \\ \colrule
1 & 16 & 20.79 & 19.84--21.86$^{\ddagger}$ & 0.016 & 21.07 & 20.19--22.00 & 0.010 & 22.23 & 20.87--23.58 & 0.010 \\
2 & 16 & 21.84 & 20.97--22.66 & 0.005 & 21.98 & 21.03--22.92 & 0.010 & 24.01 & 22.00--25.90 & 0.010 \\
3 & 16 & 22.54 & 21.44--23.74 & 0.009 & 22.86 & 22.10--23.62 & 0.018 & 25.14 & 23.38--27.00 & 0.018 \\
4 & 16 & 23.66 & 22.26--24.99 & 0.005 & 22.38 & 20.92--23.73 & 0.010 & 25.24 & 22.41--28.01 & 0.010 \\
5 & 16 & 23.45 & 22.06--24.87 & 0.009 & 23.38 & 22.19--24.56 & 0.018 & 26.10 & 23.59--28.56 & 0.018 \\
6 & 16 & 25.10 & 23.48--26.79 & 0.005 & 22.60 & 21.18--24.01 & 0.018 & 25.54 & 23.06--27.98 & 0.018 \\
7 & 16 & 25.74 & 23.52--27.90 & 0.009 & 23.42 & 21.90--24.92 & 0.018 & 26.14 & 23.32--28.95 & 0.018 \\
8 & 16 & 25.18 & 23.34--27.06 & 0.005 & 23.39 & 22.02--24.74 & 0.010 & 27.20 & 23.85--30.23 & 0.010 \\
9 & 16 & 26.13 & 24.00--28.35 & 0.009 & 24.03 & 22.40--25.62 & 0.018 & 27.60 & 24.27--30.83 & 0.018 \\
10 & 16 & 25.81 & 23.46--28.12 & 0.005 & 23.78 & 22.19--25.37 & 0.018 & 27.55 & 23.82--31.25 & 0.018 \\
11 & 15 & 26.33 & 23.63--28.97 & 0.009 & 23.98 & 22.23--25.68 & 0.018 & 27.80 & 23.78--31.81 & 0.018 \\
12 & 15 & 26.25 & 23.51--29.05 & 0.009 & 24.57 & 22.62--26.40 & 0.010 & 28.30 & 24.13--32.55 & 0.010 \\
13 & 15 & 26.87 & 23.98--29.69 & 0.009 & 24.13 & 22.00--26.23 & 0.018 & 28.64 & 24.41--33.06 & 0.018 \\
14 & 15 & 26.94 & 23.54--30.41 & 0.009 & 24.31 & 22.39--26.17 & 0.018 & 29.10 & 25.08--33.11 & 0.018 \\
15 &  & -- & -- & -- & 25.01 & 22.63--27.22 & 0.007 & 29.99 & 25.85--34.31 & 0.007 \\
\end{tabular}
\end{ruledtabular}
\end{table*}

Main-text Fig.~4b,e fits a straight line by least squares to the group means
against $\log_2$ of the number of training runs or participants. The slope is
the gain per doubling of the training runs (within participants) or of the
training participants (across participants); because participants contribute 11
to 30 runs, a doubling of participants doubles the training data only on
average. Its $95\%$ interval comes from $5{,}000$ participant-bootstrap
resamples, each refitting the line to recomputed group means. Within
participants the slope was $1.72$
percentage points per doubling ($95\%$ CI $1.03$ to $2.46$; $R^2 = 0.958$ over
the 14 group means); across participants it was $0.89$ ($0.41$ to $1.34$;
$R^2 = 0.898$) for single test runs and $1.77$ ($0.82$ to $2.75$;
$R^2 = 0.940$) for the mean of five. The fit was specified after the curves had
been seen and frozen before it was computed; its protocol limited it to the
range of the data, so the extrapolation to $50\%$ in the main-text Discussion is
illustrative only.

The cross-participant curve was repeated with every training participant
contributing 11 of its runs, the smallest number any participant has, drawn at
random in each of the ten draws (the participants of the main curve;
1{,}000 permutations; Holm over the 15 values of $M$). With single test runs,
accuracy rose from
$20.45\%$ with one training participant to $23.34\%$ with fifteen, and with five
test runs averaged from $21.34\%$ to $26.81\%$; every point except one training
participant with single test runs exceeded its permutation null after
correction (Holm $P \le 0.015$). The slopes were $0.56$ percentage points per
doubling of participants ($95\%$ CI $0.15$ to $0.95$) and $1.12$ ($0.27$ to
$2.01$), $62.74$ and $63.31\%$ of those of the main curve. Adding participants
therefore helps at equal data per participant; whether the rest of the main
curve's gain comes from the additional runs cannot be decided from these
overlapping intervals.

\begin{figure*}[htbp]
\centering
\includegraphics[width=\linewidth]{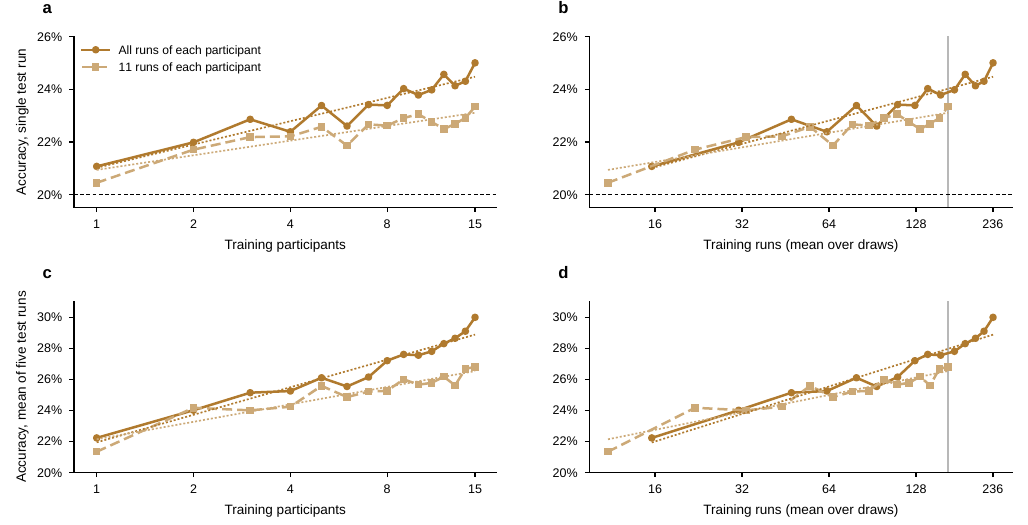}
\caption{\label{fig:runsaxis}\textbf{Cross-participant learning curves against
training participants and training runs.} Accuracy for a new participant
against the number of training participants (\textbf{a}, \textbf{c}) or
training runs (\textbf{b}, \textbf{d}), for single test runs (\textbf{a},
\textbf{b}) and the mean of five (\textbf{c}, \textbf{d}). Solid, every run of
each training participant (main-text Fig.~4e); dashed, 11 runs each; dotted,
straight-line fits on logarithmic axes; grey vertical line, 165 training runs;
dashed horizontal line, chance.}
\end{figure*}

Both curves are also drawn against the number of training runs (Supplementary
Fig.~\ref{fig:runsaxis}). For the main curve, training runs grew in proportion
to participants, from $15.6$ runs on average with one participant to $236.2$ with
fifteen, so its slope per doubling of runs equals that per doubling of
participants ($0.89$ and $1.77$ percentage points). Against training runs, the
two curves overlap at small amounts of data. At 165 training runs, the most the
curve with 11 runs per participant reaches, its fitted line lay below that of
the main curve by $0.91$ percentage points
with single test runs ($95\%$ CI $0.37$ to $1.43$) and by $1.43$ with five
test runs averaged ($0.57$ to $2.30$): at equal training data, fewer
participants with more runs each gave slightly higher accuracy. This comparison
was specified after the curves had been seen and frozen before it was computed;
its intervals reflect the sampling of participants, not the random draws of
training participants.

\subsection{Per participant, by category, and against the split-half analysis}\label{sm:decoding:detail}

\begin{figure*}[htbp]
\centering
\includegraphics[width=\linewidth]{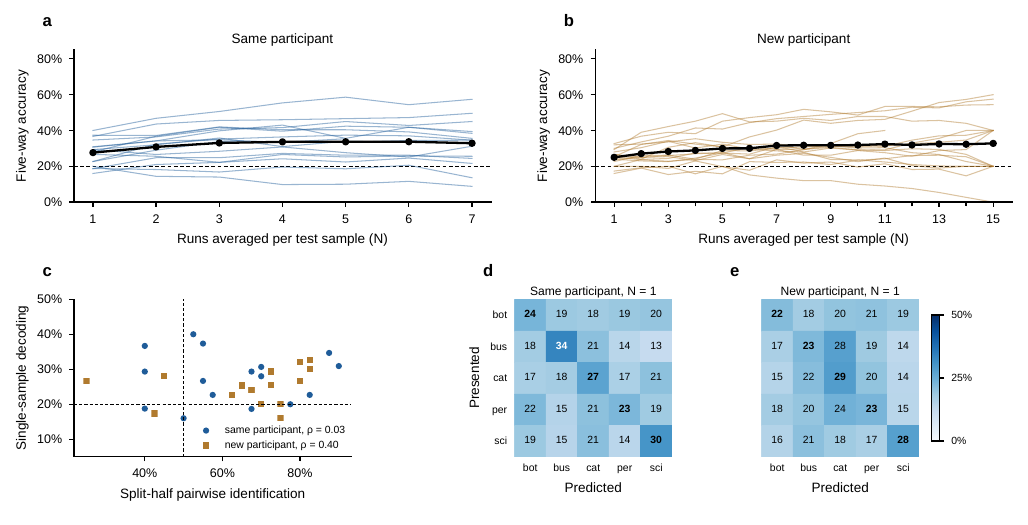}
\caption{\label{fig:sdetail}\textbf{Decoding per participant and by category.}
\textbf{a}, \textbf{b}, Five-way accuracy of every participant (thin lines) and
the group mean (black) against the number of runs averaged per test sample,
within participants (\textbf{a}) and for new participants (\textbf{b}).
\textbf{c}, Each participant's split-half pairwise identification against
their single-sample decoding accuracy. \textbf{d}, \textbf{e}, Group confusion
matrices for single samples, within participants (\textbf{d}) and for new
participants (\textbf{e}); rows, presented category; columns, predicted; the
bold diagonal is the recall. Dashed lines, chance.}
\end{figure*}

Supplementary Fig.~\ref{fig:sdetail} shows the averaging curves of every
participant (a, b), each participant's split-half identification against their
single-sample decoding accuracy (c), and the group confusion matrices of the
decoders of main-text Fig.~4 for single samples (d, e; those for five test runs averaged are
main-text Fig.~4c,f). These analyses were specified after the main results had
been seen (Supplementary Table~\ref{tab:register}). The confusion matrices count
the decisions of these decoders and reproduce their accuracies exactly; each
row is the mean of the participants' row-normalised counts.
Split-half identification did not predict decoding accuracy within participants
(Spearman $\rho = 0.03$, $P = 0.92$) and only weakly across participants
($\rho = 0.40$, $P = 0.12$; asymptotic $P$, uncorrected). The cross-participant
decoder predicted cat in $26.75\%$ of decisions with five test runs averaged and
in $23.96\%$ for single samples, more often than any other category, whereas
within participants every category took $17.55$ to $21.72\%$ of decisions; part of the
recall of cats across participants (main-text Fig.~4f) reflects this preference,
which a stronger shared response to cats would produce (Supplementary
Note~\ref{sm:univariate}). Each participant's split-half value rests on 40
comparisons and each decoding value on about fifteen test runs, so both are
noisy, and the absence of a correlation says little about whether the two
analyses draw on the same signal.

\section{Register and provenance}\label{sm:repro}

\subsection{Register and multiple comparisons}\label{sm:methods:stats}

Multiple comparisons were corrected by Holm's
procedure~\cite{holmSimpleSequentiallyRejective1979} within each family a
protocol declared before its numbers were computed, or by the
Benjamini--Hochberg procedure where stated. Supplementary
Table~\ref{tab:register} lists every reported result in the order its protocol
was frozen. The status is \emph{preparatory} for the quality-control criterion
and the simulation of targets, frozen before the first split-half protocol
(6 October 2026), \emph{main} for the four protocols named
in Supplementary Note~\ref{sm:scope} and \emph{post hoc} otherwise. The role is
\emph{primary} for a result its protocol named as primary (a post hoc protocol
can name one), \emph{secondary} for any other specified test, corrected within
its declared family or else uncorrected, and \emph{descriptive} for a value
without a test; a tested value that a protocol called descriptive is listed as
secondary and uncorrected. An \emph{amendment} (A1, A2 and so on) changes a
frozen protocol and is itself frozen before its numbers are computed.

\textbf{What was known.} Each configuration file records what was known when it
was frozen. The first split-half protocol was frozen before any
split-half number had been seen; every later protocol was specified after the
results of that protocol had been seen, and most protocols from 8 October
onwards were frozen with every result above them in Supplementary
Table~\ref{tab:register} in view.

\textbf{Exceptions.} Two families differ from the first declaration: the
cross-participant averaging curve was declared with four values of $N$ and
corrected over seven after the missing values had been added, and the run of
the grid amendment corrected the added cross-participant learning-curve points
in two families of nine instead of the frozen family of eighteen
(Supplementary Note~\ref{sm:decoding:logfit}). Three groups of analyses were frozen after
their values had been seen: the within-half amendment of the image covariates,
after its own observed value (Supplementary Note~\ref{sm:review:images});
the nested-selection correction and most descriptive counts of 10 October,
which reproduce values first seen in exploratory read-only scripts; and the
coupling analysis of Supplementary Note~\ref{sm:decoding:rows}, frozen after an
exploratory script had computed the coupling of the model that fits each
category in its own regression. The
permutation ranges of the pattern figures come from display scripts that were
not frozen; they are descriptive. With the original coefficients as input, the
code of the controls specified after the main results reproduces the audited
main numbers (largest difference $1.1 \times 10^{-16}$).

\begin{table*}[t]
\caption{Register of the reported results, in the order in which their
protocols were frozen (dates in 2026; a hyphen continues the protocol name
above). Status and role as defined in Supplementary
Note~\ref{sm:methods:stats}; within-run, labels permuted within every run;
training labels, training labels permuted with test labels fixed; Holm, Holm
correction over the stated number of tests; BH, Benjamini--Hochberg. Runs in
Supplementary Table~\ref{tab:provenance}.}
\label{tab:register}
\begin{ruledtabular}
\scriptsize
\begin{tabular}{p{0.225\linewidth}p{0.11\linewidth}p{0.085\linewidth}p{0.20\linewidth}p{0.11\linewidth}p{0.17\linewidth}}
\RR Result & \RR Where & \RR Status & \RR Role; correction & \RR Null & \RR Protocol (frozen) \\ \colrule
\RR Quality-control failures & \RR Note~\ref{sm:qc} & \RR Preparatory & \RR Descriptive & \RR None & \RR quality-control cohort (19 Sep) \\
\RR Localisation of simulated targets & \RR Note~\ref{sm:map:local} & \RR Preparatory & \RR Descriptive & \RR None & \RR solver-phantom-v1 (25 Sep) \\
\RR Split-half within participants, pairwise & \RR Main; Note~\ref{sm:haxby:participants} & \RR Main & \RR Primary & \RR Within-run & \RR haxby-splithalf-v1 (6 Oct) \\
\RR Five-way; exclusion test; variants & \RR Main; Table~\ref{tab:regions}; Notes~\ref{sm:haxby:secondary}, \ref{sm:haxby:table} & \RR Main & \RR Secondary, uncorrected; random divisions descriptive & \RR Within-run, repeating any selection & \RR haxby-splithalf-v1 \\
\RR Standardised features & \RR Note~\ref{sm:haxby:secondary} & \RR Post hoc & \RR Primary of an amendment, uncorrected & \RR Within-run & \RR -A1 (6 Oct) \\
\RR Held-out participant, pairwise & \RR Main; Note~\ref{sm:haxby:cross} & \RR Main & \RR Primary & \RR Within-run in every participant & \RR -A2 (6 Oct) \\
\RR Held-out participant: five-way, 411 channels, long and short channels, own split-half & \RR Main; Supplementary Table~\ref{tab:heldout} & \RR Main & \RR Secondary, uncorrected & \RR Within-run in every participant & \RR -A2 \\
\RR Brain-space split-half & \RR Note~\ref{sm:map:local} & \RR Post hoc & \RR Secondary, uncorrected & \RR 120 orderings of one half & \RR haxby-tribe-v1-A1 (7 Oct) \\
\RR Averaging curve within participants & \RR Main; Note~\ref{sm:decoding:curves} & \RR Main & \RR One setting primary, Holm over 6; main pipeline secondary, Holm over 42 & \RR Training labels & \RR aline-avg-runs-v1-A3 (8 Oct) \\
\RR Brain-space decoding & \RR Note~\ref{sm:map:local} & \RR Post hoc & \RR Task features primary, all features secondary; Holm over 18 each & \RR Training labels & \RR brainspace-decode-v1 (8 Oct) \\
\RR Lobes; bottle and scissors & \RR Main; Table~\ref{tab:regions}; Notes~\ref{sm:haxby:lobes}, \ref{sm:haxby:participants} & \RR Post hoc & \RR Lobes primary, Holm over 4; pair secondary, uncorrected & \RR Within-run & \RR haxby-splithalf-v1-A3 (8 Oct) \\
\RR Eight fixed decoder settings at $N = 1$ & \RR Note~\ref{sm:decoding:nested} & \RR Main & \RR Descriptive & \RR None & \RR aline-avg-runs-v1-A3; joint-main-v1 (8 Oct) \\
\RR Nested selection, held-out session, new participant at $N = 1$ & \RR Main; Notes~\ref{sm:decoding:sessions}--\ref{sm:decoding:classifier} & \RR Main & \RR Primary; Holm over 3 & \RR Training labels & \RR joint-main-v1; nested selection -A1 (10 Oct) \\
\RR Other settings for a new participant at $N = 1$ & \RR Note~\ref{sm:decoding:classifier} & \RR Main & \RR Secondary, uncorrected & \RR Training labels & \RR joint-main-v1 \\
\RR Random split against held-out runs & \RR Note~\ref{sm:decoding:rows} & \RR Main; post hoc & \RR Descriptive & \RR None & \RR joint-main-v1; sibling-coupling-v1 (9 Oct) \\
\RR Averaging curve across participants & \RR Main; Note~\ref{sm:decoding:curves} & \RR Post hoc & \RR Primary; Holm over 7 (declared over 4) & \RR Training labels & \RR loso-avg-runs-v1, -A1 (8 Oct) \\
\RR Across, with the within-participant settings & \RR Note~\ref{sm:decoding:classifier} & \RR Post hoc & \RR Secondary; Holm over 7 & \RR Training labels & \RR loso-avg-runs-v1-A2 (8 Oct) \\
\RR Between sessions & \RR Main; Note~\ref{sm:haxby:sessions} & \RR Post hoc & \RR Pairwise primary; five-way secondary; uncorrected & \RR Within-run & \RR haxby-splithalf-v1-A4 (8 Oct) \\
\end{tabular}
\end{ruledtabular}
\end{table*}

\begin{table*}[t]
\addtocounter{table}{-1}
\caption{Register of the reported results (continued).}
\begin{ruledtabular}
\scriptsize
\begin{tabular}{p{0.225\linewidth}p{0.11\linewidth}p{0.085\linewidth}p{0.20\linewidth}p{0.11\linewidth}p{0.17\linewidth}}
\RR Result & \RR Where & \RR Status & \RR Role; correction & \RR Null & \RR Protocol (frozen) \\ \colrule
\RR Per participant; per category & \RR Note~\ref{sm:haxby:participants} & \RR Post hoc & \RR Secondary; Holm over 16; over 5 & \RR Within-run & \RR -A4 \\
\RR Image similarity & \RR Note~\ref{sm:haxby:rsa} & \RR Post hoc & \RR Secondary; Holm over 3 & \RR Within-run, models fixed & \RR -A4 \\
\RR Task maps & \RR Main; Note~\ref{sm:map:recon} & \RR Post hoc & \RR Secondary; BH within each map, uncorrected across maps & \RR One-sample $t$ & \RR task-map-conventional-v1 (8 Oct) \\
\RR Lobe-averaged contrasts & \RR Note~\ref{sm:univariate} & \RR Post hoc & \RR Secondary; Holm over 8 & \RR Within-run & \RR lobe-univariate-v1 (8 Oct) \\
\RR Confidence intervals; quality-control sensitivity & \RR Main; Note~\ref{sm:qc} & \RR Post hoc & \RR Descriptive; tests as repeated & \RR Bootstrap; as repeated & \RR qc-uncertainty-v1 (8 Oct) \\
\RR Learning curves, first grid & \RR Main; Note~\ref{sm:decoding:logfit} & \RR Post hoc & \RR Secondary; Holm over 5 and 10 & \RR Training labels & \RR decoding-extras-v1 (8 Oct) \\
\RR Per participant and category; confusion; split-half against decoding & \RR Main; Note~\ref{sm:decoding:detail} & \RR Post hoc & \RR Descriptive; Spearman secondary, uncorrected & \RR None; asymptotic & \RR decoding-extras-v1 \\
\RR Channel-wise contrasts & \RR Note~\ref{sm:univariate} & \RR Post hoc & \RR Secondary; BH over 2{,}888 & \RR Parametric $F$ & \RR controls-v1 (8 Oct) \\
\RR Short-channel regression and non-short channels; image covariates; long against short channels & \RR Main; Notes~\ref{sm:review:scalp}, \ref{sm:review:images} & \RR Post hoc & \RR Secondary, uncorrected & \RR As the analysis repeated; bootstrap, Wilcoxon & \RR controls-v1, -A1 (8 Oct) \\
\RR Added points of all curves & \RR Main; Notes~\ref{sm:decoding:curves}, \ref{sm:decoding:logfit} & \RR Post hoc & \RR Secondary; Holm over the added points of each curve & \RR Training labels & \RR decoding-extras-v1-A1 (8 Oct) \\
\RR Coupling within runs & \RR Note~\ref{sm:decoding:rows} & \RR Post hoc & \RR Descriptive & \RR None & \RR sibling-coupling-v1 (9 Oct) \\
\RR Line fits; 11 runs per participant; training-runs axis & \RR Main; Note~\ref{sm:decoding:logfit} & \RR Post hoc & \RR Fits descriptive; capped curve secondary, Holm over 15 & \RR Training labels & \RR lc-logfit-v1, lc-capped-v1, lc-runs-axis-v1 (9 Oct) \\
\RR One-back performance & \RR Main; Note~\ref{sm:review:attention} & \RR Post hoc & \RR Secondary; Holm over 3 & \RR Friedman & \RR oneback-behaviour-v1 (10 Oct) \\
\RR Descriptive counts & \RR Notes~\ref{sm:methods}--\ref{sm:info} & \RR Post hoc & \RR Descriptive & \RR None & \RR sm-descriptives-v1, -A1, -cbs-v1, -cbs-v1-A1, -A2 (10 Oct) \\
\RR Between sessions without same-day pairs & \RR Note~\ref{sm:haxby:sessions} & \RR Post hoc & \RR Secondary, uncorrected & \RR Within-run & \RR sm-descriptives-v1-A1 (10 Oct) \\
\RR Shared-response component removed: within and held-out participant, pairwise & \RR Note~\ref{sm:review:strength} & \RR Post hoc & \RR Primary; Holm over 2 & \RR Within-run in every participant & \RR haxby-splithalf-v1-A5 (11 Oct) \\
\RR Removal per chromophore; five-way; own split-half; correlation with the mean pattern & \RR Notes~\ref{sm:haxby:cross}, \ref{sm:review:strength} & \RR Post hoc & \RR Per chromophore secondary, Holm over 2; others secondary, uncorrected & \RR Within-run in every participant & \RR -A5 \\
\RR Group-mean patterns and their permutation ranges & \RR Main; Note~\ref{sm:haxby:participants} & \RR Post hoc & \RR Descriptive & \RR Within-run (500) & \RR Display scripts, not frozen \\
\end{tabular}
\end{ruledtabular}
\end{table*}

\subsection{Artifact paths and environment}\label{sm:repro:runs}

Most analyses write their results, an audit record and a completion marker
under a run identifier derived from their frozen configuration. The split-half
analysis with its amendments A1 to A4 and the lobe-averaged contrasts write
their results under the protocol name instead. So do the task maps, the
brain-space decoding and split-half analyses and the localisation simulation.
Many audits first reproduce, with the new code, a previously computed value
before new numbers are accepted. Supplementary
Table~\ref{tab:provenance} lists the runs behind this paper, and the
reproduction guide of the analysis code gives the identifier and command of
each run. A script kept with
the manuscript sources, not yet public, checks a listed subset of the numbers
in the main text and in this document against the outputs of these runs.
Analyses ran with BLAS and
OpenMP restricted to one thread, so that results do not depend on the level of
parallelism, in three environments: the analysis environment
(Python 3.11.16, NumPy 2.4.6,
SciPy 1.17.1, pandas 3.0.5, h5py 3.16.0, statsmodels 0.15.0, matplotlib 3.11.1,
Pillow 12.3.0), the reconstruction environment (NumPy 2.3.3, SciPy 1.16.3, CuPy
13.6.0, nibabel 5.3.2) and the surface-rendering environment (NumPy 2.2.6,
nilearn 0.14.1, nibabel 5.4.2, matplotlib 3.11.2). These versions were read on
10 October 2026; the code includes, for each environment, a lock file that
lists every package with its version. The environment file of the analysis
code pins only the Python version, so runs before that date may have used
other versions.

\begin{table*}[t]
\caption{Provenance of the analyses reported in the main text and this
document. Each path is relative to the artifact directory of the repository in
the third column (Data and Code Availability): C, the analysis code; B, the
reconstruction and brain-space code. Protocol names are internal: aline,
decoding within participants; loso, decoding of a held-out participant; tribe,
the brain-space analyses; controls-v1, internally reviewer-analyses-v1, the controls specified after the main results.}
\label{tab:provenance}
\begin{ruledtabular}
\footnotesize
\begin{tabular}{p{0.26\linewidth}p{0.22\linewidth}p{0.03\linewidth}p{0.41\linewidth}}
Analysis & Protocol & & Location \\
\colrule
Conventional-model coefficients & \texttt{haxby-splithalf-v1} & C & \texttt{joint.npz} (cache) \\
Split-half, within & \texttt{haxby-splithalf-v1} & C & \texttt{haxby\_splithalf/results.json} \\
Standardised features & \texttt{haxby-splithalf-v1-A1} & C & \texttt{haxby\_splithalf/a1.json} \\
Split-half, held-out participant & \texttt{haxby-splithalf-v1-A2} & C & \texttt{haxby\_splithalf/a2.json} \\
Split-half by lobe & \texttt{haxby-splithalf-v1-A3} & C & \texttt{haxby\_splithalf/a3.json}, \texttt{region\_map.csv} \\
Sessions, participants, categories, images & \texttt{haxby-splithalf-v1-A4} & C & \texttt{haxby\_splithalf/a4.json} \\
Shared-response component removed & \texttt{haxby-splithalf-v1-A5} & C & \texttt{haxby\_splithalf\_a5/} \\
Pattern figures and channel diagnostics & descriptive & C & \texttt{haxby\_splithalf/main\_figs/} \\
Lobe-averaged contrasts & \texttt{lobe-univariate-v1} & C & \texttt{haxby\_splithalf/lobe\_univariate.json} \\
Averaging curve, within & \texttt{aline-avg-runs-v1-A3} & C & \texttt{aline\_avg\_runs\_a3/} \\
First cross-participant curve (four values of $N$) & \texttt{loso-avg-runs-v1} & C & \texttt{loso\_avg\_runs/} \\
Averaging curve, across & \texttt{loso-avg-runs-v1-A1} & C & \texttt{loso\_avg\_runs/} \\
Across, within settings & \texttt{loso-avg-runs-v1-A2} & C & \texttt{loso\_avg\_runs/} \\
Nested selection, sessions, single-sample across, random split & \texttt{joint-main-v1} & C & \texttt{joint\_main/} \\
Nested selection with exact ties & \texttt{joint-main-v1-A1} & C & \texttt{joint\_main\_a1/} \\
Confidence intervals, quality control & \texttt{qc-uncertainty-v1} & C & \texttt{qc\_uncertainty/} \\
Quality-control criterion & quality-control cohort & C & \texttt{qc\_ranked\_cohort\_analysis/} \\
Learning curves, confusion, split-half vs decoding & \texttt{decoding-extras-v1} & C & \texttt{decoding\_extras/} \\
Full grids of the averaging and learning curves & \texttt{decoding-extras-v1-A1} & C & \texttt{decoding\_extras\_a1/} \\
Straight-line fits to the learning curves & \texttt{lc-logfit-v1} & C & \texttt{lc\_logfit/} \\
Learning curve at 11 runs per participant & \texttt{lc-capped-v1} & C & \texttt{lc\_capped/} \\
Learning curves against training runs & \texttt{lc-runs-axis-v1} & C & \texttt{lc\_runs\_axis/} \\
Coupling within runs, three coefficient models & \texttt{sibling-coupling-v1} & C & \texttt{sibling\_coupling/} \\
Controls (after main results) & \texttt{controls-v1}, \texttt{-A1} & C & \texttt{reviewer\_analyses/} \\
One-back performance & \texttt{oneback-behaviour-v1} & C & \texttt{oneback\_behaviour/} \\
Descriptive counts & \texttt{sm-descriptives-v1} & C & \texttt{sm\_descriptives/} \\
Descriptive counts, amendment & \texttt{sm-descriptives-v1-A1} & C & \texttt{sm\_descriptives\_a1/} \\
Task maps & \texttt{task-map-conventional-v1} & B & \texttt{tribe/task\_map\_conventional\_v1} \\
Brain-space decoding & \texttt{brainspace-decode-v1} & B & \texttt{tribe/brainspace\_decode\_v1} \\
Brain-space split-half & \texttt{haxby-tribe-v1-A1} & B & \texttt{tribe/haxby\_tribe\_v1\_a1} \\
Localisation simulation & \texttt{solver-phantom-v1} & B & \texttt{solver/selected.json}, \texttt{solver/phantom/} \\
Reconstruction descriptives & \texttt{sm-descriptives-cbs-v1} & B & \texttt{sm\_descriptives/} \\
Reconstruction descriptives, amendments & \texttt{sm-descriptives-cbs-v1-A1}, \texttt{-A2} & B & \texttt{sm\_descriptives/} \\
\end{tabular}
\end{ruledtabular}
\end{table*}

\FloatBarrier
\end{document}